\PassOptionsToPackage{frozencache}{minted}
  \documentclass[acmsmall,nonacm]{acmart}

\newif\ifarxiv
  \arxivtrue
  \newcommand{\dcRepo}{\url{https://github.com/PierreSenellart/descriptive-complexity}}
  \newcommand{\dcDocs}{\url{https://pierresenellart.github.io/descriptive-complexity/}}
  \newcommand{\studyRepo}{\url{https://github.com/PierreSenellart/dbtheory-complexity-lean}}

\PassOptionsToPackage{bibliography=common}{apxproof}
\usepackage{array}
\newcolumntype{P}[1]{>{\raggedright\arraybackslash}p{#1\textwidth}}

\usepackage{tikz}
\usetikzlibrary{shapes,arrows.meta}

\usepackage{apxproof}
\usepackage{booktabs}
\usepackage{enumitem}
\usepackage{minted}
\usepackage{newunicodechar}
\usepackage{stmaryrd}
\usepackage{xspace}
\xspaceaddexceptions{(}

\setminted{
  fontsize=\small,
  breaklines=true,
  breakanywhere=false,
  autogobble=true,
  xleftmargin=1em,
  numbersep=0.5em,
  style=tango
}
\setminted[lean4]{escapeinside=@@, ignorelexererrors=true}

\newminted[leancode]{lean4}{}
\newmintedfile[leanfile]{lean4}{}
\newmintinline[lean]{lean4}{}

\makeatletter
\begingroup
\catcode`\_=12\relax
\gdef\decl@us{_}
\endgroup
\begingroup
\gdef\decl@dot{.}
\gdef\decl@usplit#1_#2\@nil{%
  \decl@dsplit#1.\@nil
  \def\decl@urest{#2}%
  \ifx\decl@urest\@empty\else
    \decl@us\discretionary{}{}{}%
    \decl@usplit#2\@nil
  \fi}
\gdef\decl@dsplit#1.#2\@nil{%
  #1%
  \def\decl@drest{#2}%
  \ifx\decl@drest\@empty\else
    \decl@dot\discretionary{}{}{}%
    \decl@dsplit#2\@nil
  \fi}
\gdef\decl@arm#1{\decl@usplit#1_\@nil}
\endgroup
\DeclareRobustCommand{\decl}[1]{\texttt{\decl@arm{#1}}}
\makeatother

\newcommand{\nb}[1]{\hbox to 0pt{\textcolor{red}{!}\hss}\marginpar{\raggedright\footnotesize\textcolor{red}{#1}}}
\newcommand{\na}[1]{\hbox to 0pt{\textcolor{blue}{!}\hss}\marginpar{\raggedright\footnotesize\textcolor{blue}{A: #1}}}

\newunicodechar{≤}{\ensuremath{\leq}}
\newunicodechar{≃}{\ensuremath{\simeq}}
\newunicodechar{≡}{\ensuremath{\equiv}}
\newunicodechar{≐}{\ensuremath{\doteq}}
\newunicodechar{⋯}{\ensuremath{\cdots}}
\newunicodechar{ᶜ}{\ensuremath{^{\mathrm{c}}}}
\newunicodechar{⟨}{\ensuremath{\langle}}
\newunicodechar{⟩}{\ensuremath{\rangle}}
\newunicodechar{∘}{\ensuremath{\circ}}
\newunicodechar{ι}{\ensuremath{\iota}}
\newunicodechar{ᶠ}{\ensuremath{^{\mathrm{f}}}}
\newunicodechar{ʳ}{\ensuremath{^{\mathrm{r}}}}
\newunicodechar{≥}{\ensuremath{\geq}}
\newunicodechar{≠}{\ensuremath{\neq}}
\newunicodechar{∈}{\ensuremath{\in}}
\newunicodechar{∉}{\ensuremath{\notin}}
\newunicodechar{⊆}{\ensuremath{\subseteq}}
\newunicodechar{∀}{\ensuremath{\forall}}
\newunicodechar{∃}{\ensuremath{\exists}}
\newunicodechar{¬}{\ensuremath{\lnot}}
\newunicodechar{∧}{\ensuremath{\land}}
\newunicodechar{∨}{\ensuremath{\lor}}
\newunicodechar{→}{\ensuremath{\rightarrow}}
\newunicodechar{↔}{\ensuremath{\leftrightarrow}}
\newunicodechar{⇒}{\ensuremath{\Rightarrow}}
\newunicodechar{↦}{\ensuremath{\mapsto}}
\newunicodechar{α}{\ensuremath{\alpha}}
\newunicodechar{β}{\ensuremath{\beta}}
\newunicodechar{γ}{\ensuremath{\gamma}}
\newunicodechar{σ}{\ensuremath{\sigma}}
\newunicodechar{φ}{\ensuremath{\varphi}}
\newunicodechar{ψ}{\ensuremath{\psi}}
\newunicodechar{Σ}{\ensuremath{\Sigma}}
\newunicodechar{Π}{\ensuremath{\Pi}}
\newunicodechar{ℕ}{\ensuremath{\mathbb{N}}}
\newunicodechar{ᵒ}{\ensuremath{^{\mathrm{o}}}}
\newunicodechar{ᵖ}{\ensuremath{^{\mathrm{p}}}}
\newunicodechar{ₖ}{\ensuremath{_{k}}}
\newunicodechar{₀}{\ensuremath{_{0}}}
\newunicodechar{₁}{\ensuremath{_{1}}}
\newunicodechar{₂}{\ensuremath{_{2}}}
\newunicodechar{₃}{\ensuremath{_{3}}}
\newunicodechar{₄}{\ensuremath{_{4}}}
\newunicodechar{⊓}{\ensuremath{\sqcap}}
\newunicodechar{⊔}{\ensuremath{\sqcup}}
\newunicodechar{⊥}{\ensuremath{\bot}}
\newunicodechar{⊤}{\ensuremath{\top}}
\newunicodechar{∼}{\ensuremath{\sim}}
\newunicodechar{×}{\ensuremath{\times}}
\newunicodechar{⊕}{\ensuremath{\oplus}}

\newcommand{\class}[1]{\ensuremath{\mathsf{#1}}\xspace}
\newcommand{\Ptime}{\class{PTIME}}
\newcommand{\NP}{\class{NP}}
\newcommand{\coNP}{\class{coNP}}
\newcommand{\Logspace}{\class{LOGSPACE}}
\newcommand{\NL}{\class{NL}}
\newcommand{\coNL}{\class{coNL}}
\newcommand{\ACz}{\ensuremath{\class{AC}^{0}}}
\newcommand{\PSPACE}{\class{PSPACE}}
\newcommand{\EXPTIME}{\class{EXPTIME}}
\newcommand{\NEXPTIME}{\class{NEXPTIME}}
\newcommand{\EXPSPACE}{\class{EXPSPACE}}

\newcommand{\SigmaP}[1]{\ensuremath{\Sigma^{\mathrm{p}}_{#1}}}
\newcommand{\PiP}[1]{\ensuremath{\Pi^{\mathrm{p}}_{#1}}}

\newcommand{\RE}{\class{RE}}
\newcommand{\DP}{\class{DP}}

\newcommand{\FO}{\ensuremath{\mathrm{FO}}\xspace}
\newcommand{\SO}{\ensuremath{\mathrm{SO}}\xspace}
\newcommand{\ESO}{\ensuremath{\exists\SO}\xspace}

\newcommand{\ASO}{\ensuremath{\forall\SO}\xspace}
\newcommand{\TC}{\ensuremath{\mathrm{TC}}\xspace}
\newcommand{\DTC}{\ensuremath{\mathrm{DTC}}\xspace}
\newcommand{\LFP}{\ensuremath{\mathrm{LFP}}\xspace}

\newcommand{\PFP}{\ensuremath{\mathrm{PFP}}\xspace}

\newcommand{\fored}{\ensuremath{\preccurlyeq_{\mathrm{fo}}}\xspace}
\newcommand{\foredord}{\ensuremath{\preccurlyeq_{\mathrm{fo}}^{\leq}}\xspace}
\newcommand{\foredrel}{\ensuremath{\preccurlyeq_{\mathrm{rfo}}^{\leq}}\xspace}

\newcommand{\prob}[1]{\textsc{#1}}

\newcommand{\Lmc}{\ensuremath{\mathcal{L}}\xspace}

\newcommand{\Att}{\ensuremath{\mathtt{A}}\xspace}

\newcommand{\Ltt}{\ensuremath{\mathtt{L}}\xspace}

\newcommand{\SharpP}{\class{\#P}}
\newcommand{\FP}{\class{FP}}
\newcommand{\parsred}{\leq^{\mathrm{par}}_{\FO}}
\newcommand{\onecallred}{\leq^{\mathrm{1}}_{\FO}}

  \newcommand{\ourlib}{DescriptiveComplexity\xspace}
  \newcommand{\Ourlib}{DescriptiveComplexity\xspace}
  \newcommand{\OurlibTitle}{The DescriptiveComplexity Library}
  \newcommand{\suppkey}{studyrepo}
  \newcommand{\suppmat}{the repository of the study~\cite{studyrepo}}
\newcommand{\machlib}{the machine library\xspace}
\newcommand{\Machlib}{The machine library\xspace}

\newcommand{\arxivPapers}{4\,795}

\newcommand{\arxivProvesPct}{9.9}

\newcommand{\clFiles}{987}
\newcommand{\clLines}{265\,709}

\newcommand{\resTotal}{134}
\newcommand{\resAloneInPaper}{12}
\newcommand{\resEitherProved}{115}
\newcommand{\resEitherError}{10}
\newcommand{\resEitherOut}{9}

\newcommand{\resEitherRefuted}{5}
\newcommand{\resEitherProofRefuted}{5}
\newcommand{\resEitherCorrected}{11}

\newcommand{\resLogicProved}{99}
\newcommand{\resLogicCorrected}{10}
\newcommand{\resLogicError}{10}
\newcommand{\resLogicNotStated}{2}
\newcommand{\resLogicOut}{25}
\newcommand{\resLogicMedianCost}{21.42}
\newcommand{\resLogicMaxCost}{76.40}
\newcommand{\resLogicMedianMin}{69}
\newcommand{\resLogicMedianProofLines}{2\,647}
\newcommand{\resLogicMedianStatementLines}{1\,211}

\newcommand{\resLogicMedianTokensM}{37}
\newcommand{\resLogicStatementShare}{33}
\newcommand{\resLogicMedianClosureLibrary}{5\,311}
\newcommand{\resLogicTotalCost}{2\,876}

\newcommand{\resLogicTotalTokensM}{5\,765}
\newcommand{\resLogicMedianCostNotProved}{10.47}

\newcommand{\resMachineProved}{108}
\newcommand{\resMachineCorrected}{11}
\newcommand{\resMachineError}{8}
\newcommand{\resMachineNotStated}{2}
\newcommand{\resMachineOut}{18}
\newcommand{\resMachineMedianCost}{9.43}
\newcommand{\resMachineMaxCost}{45.83}
\newcommand{\resMachineMedianMin}{32}
\newcommand{\resMachineMedianProofLines}{1\,486}
\newcommand{\resMachineMedianStatementLines}{172}

\newcommand{\resMachineMedianTokensM}{15}
\newcommand{\resMachineStatementShare}{11}
\newcommand{\resMachineMedianClosureLibrary}{9\,780}
\newcommand{\resMachineTotalCost}{1\,475}

\newcommand{\resMachineTotalTokensM}{2\,842}
\newcommand{\resMachineMedianCostNotProved}{3.45}

\newcommand{\resPairedCount}{92}
\newcommand{\resPairedLogicMedianCost}{19.88}
\newcommand{\resPairedMachineMedianCost}{8.36}
\newcommand{\resPairedLogicCheaper}{6}

\newcommand{\resLintSecond}{51}

\newcommand{\resLintMedianCost}{1.21}
\newcommand{\resEncLintChecked}{122}
\newcommand{\resEncLintFlagged}{23}
\newcommand{\resEncLintSecond}{22}

\newcommand{\resEncLintMedianCost}{1.46}

\newcommand{\resEncLintNoEncoding}{10}
\newcommand{\resBothDone}{130}
\newcommand{\resBothAgree}{109}
\newcommand{\resOnlyLogic}{7}
\newcommand{\resOnlyMachine}{16}
\newcommand{\censusPapersPODS}{86}
\newcommand{\censusRetainedPODS}{19}
\newcommand{\censusPapersICDT}{49}
\newcommand{\censusRetainedICDT}{17}
\newcommand{\censusPapers}{135}
\newcommand{\censusRetained}{36}
\newcommand{\censusPerPaperMin}{1}
\newcommand{\censusPerPaperMax}{18}
\newcommand{\resClassNP}{57}
\newcommand{\resClassSharpP}{21}
\newcommand{\resClassUndecidable}{10}
\newcommand{\resClassOther}{46}
\newcommand{\resUpperBound}{55}

\newcommand{\resRepeatDone}{39}
\newcommand{\resRepeatProved}{6}
\newcommand{\resRepeatSame}{32}

\newcommand{\resRepeatLogicDone}{23}
\newcommand{\resRepeatLogicProved}{2}
\newcommand{\resRepeatMachineDone}{16}
\newcommand{\resRepeatMachineProved}{4}
\newcommand{\resRepeatBothOut}{7}

\newcommand{\resRepeatOtherProvedProved}{4}

\newcommand{\resMaxCostNoProof}{6.59}

\usepackage{longtable}
\DeclareRobustCommand{\resultok}{\tikz[baseline=0ex,line width=0.2ex,line cap=round,color=green!45!black,line join=round]\draw (0,0.6ex)--(0.5ex,0.05ex)--(1.4ex,1.5ex);}
\DeclareRobustCommand{\resultfix}{\tikz[baseline=0ex,line width=0.2ex,line cap=round,color=green!62!black,line join=round]\draw (0,0.6ex)--(0.5ex,0.05ex)--(1.4ex,1.5ex);\textcolor{green!62!black}{$^{*}$}}
\DeclareRobustCommand{\resulterr}{\tikz[baseline=0ex,line width=0.2ex,line cap=round,color=red!75!black]\draw (0,0.1ex)--(1.2ex,1.4ex) (0,1.4ex)--(1.2ex,0.1ex);}
\DeclareRobustCommand{\resultblocked}{\tikz[baseline=0ex,line width=0.17ex,color=blue!70!black]\draw (0.65ex,0.75ex) circle (0.55ex);}
\newunicodechar{↪}{\ensuremath{\hookrightarrow}}
\fvset{backgroundcolorboxoverlap=0pt}

\begin{document}

\title{Machine-Checking Two Years of Database Theory Complexity
  Results, with~Logic and with~Machines}

\author{Pierre Senellart}
\orcid{0000-0002-7909-5369}
\affiliation{%
  \institution{DI ENS, ENS, PSL University, CNRS, Inria}
  \city{Paris}
  \country{France}
}
\email{pierre@senellart.com}
\author{Anton Gnatenko}
\orcid{0000-0003-1499-2090}
\affiliation{%
  \institution{DI ENS, ENS, PSL University, CNRS, Inria}
  \city{Paris}
  \country{France}
}
\email{anton.gnatenko@ens.psl.eu}

\begin{abstract}
  Hardness and completeness results are among the most common contributions
  of database theory papers, and their proofs are almost never
  machine-checked. We report an experimental study of these foundations of
  the field: whether such results can be machine-checked, and at what cost,
  for every result of two years of PODS and ICDT stated for a class that
  both libraries of the study define, \resTotal~results from 36~papers. A language model
  formalizes each result in Lean from the published text, on its own, with
  no statement assumed and no human help with the proofs, in two settings:
  one based on descriptive complexity, where complexity classes are defined by logics and hardness by
  first-order reductions, and one based on Turing machines.
  Of these,~\resEitherProved~are proved in at least one setting, at a median
  cost of \$\resLogicMedianCost{} with logic and \$\resMachineMedianCost{}
  with machines; only~\resEitherOut~are out of reach in both, and
  \resRepeatBothOut~after a second attempt. For \resEitherError~results,
  the claim or its proof does not hold as published, one of them because the main
  theorem of its paper fails in one direction;
  among proved results, \resEitherCorrected{} require a correction to
  the published proof. Each of the \resLogicProved~results proved with
  logic is obtained through first-order reductions, which strengthens most
  of the published results, stated with polynomial-time or
  logarithmic-space reductions. Two contributions make the study possible. The first is a
  Lean library for descriptive complexity, with a catalog of problems
  complete under first-order reductions that covers Karp's 21~problems and,
  for \SharpP{}, counting problems under parsimonious and one-call
  reductions. The second is a protocol under which the formal statement
  remains trustworthy: a problem definition common to both settings and
  reviewed against the paper, a claim fixed in advance,
  and a proof, each checked mechanically.
\end{abstract}


\maketitle

\section{Introduction}
\label{sec:intro}

Of the \censusPapers~papers of the 2025 and 2026 editions of PODS and ICDT, \censusRetained~state a
hardness or completeness result of their own: a query evaluation problem that
is \NP-complete, a Shapley value that is \SharpP-hard, a containment problem
that is undecidable (Section~\ref{sec:census}).
The same holds of \arxivProvesPct\% of the \arxivPapers~papers submitted in
2025 to the theoretical computer science categories of
arXiv~\cite[Appendix~A]{senellart2026descriptive}.
Such results are established by reduction from a known hard problem, the
reduction is checked by the referees, and the resource bound under which it
must run is argued informally if at all. They are essentially never
formalized in a proof assistant, and they are not always right: of the \resTotal~results that we study,
\resEitherError~have a claim or a proof that does not hold as published,
and \resEitherCorrected~more need a correction to the proof. This paper is
an experimental study of the foundations of database theory in the most
literal sense, the proofs of its published results, carried out in part with the
logical tools that the field has itself contributed to complexity theory.

Until very recently, proof assistants had little support for computational complexity.
The obstacle was the Turing machine model, which
\citet{forster2020turing} judged ``inherently infeasible for the
formalisation of any computability or complexity theoretic result'' after
nineteen thousand lines of verified Turing machines.
\emph{Descriptive complexity}~\cite{immerman1999descriptive} offers another
route. By Fagin's theorem~\cite{fagin1974generalized}, \NP{} \emph{is} the
class of problems definable in existential second-order logic; membership in
a class is then a sentence of its logic, and hardness a reduction given by
first-order formulas, with no resource bound to verify: hardness under such a
reduction implies hardness under the classical reductions that
papers use. To the best of our knowledge, hardness by such reductions had not
been implemented in any proof assistant.

Neither the Turing machine nor the logic route had been taken far, for the same reason, the labor involved, an obstacle that large
language models have now removed. Run in agentic mode in a loop with the proof assistant, whose error messages are fed back to them, they produce in hours, for
a few tens of dollars, a Lean proof that would have taken an expert weeks. The two
libraries that we compare were largely written that way: ours,
DescriptiveComplexity~\cite{senellart2026descriptive}, based on
logic, and cslib-frontier~\cite{cslibfrontier}, based on Turing machines
(Section~\ref{sec:frontier}). In mathematics, recent results obtained this way
include a Lean proof
of the Riemann hypothesis, written with a language
model~\cite{alpoge2026remark}, whose statement and proof the maintainers of
Lean and of Mathlib, its community library of formalized
mathematics~\cite{mathlib2020}, certified within a
day~\cite{leanfro2026riemann}.

What remains is trusting the statement. Machine checking guarantees that a proof proves its
statement, not that the statement is the intended one, and the formalization that a model produces can be that of an easier result. For the
Riemann hypothesis, a trusted formal statement existed to compare with, that
of Mathlib. For a result published last year, there is no such statement. This is the obstacle to checking published
proofs at the scale of a research community, by either route.

This paper addresses it on real results, and asks: \emph{can a published
hardness or completeness proof from database theory be machine-checked, and
what does it take, when complexity is formalized via either logic or
machines?} We use a language model for the formalization,
under a protocol designed so that what is trusted is small and read by a
human, and what is generated is checked by Lean.

Our contributions are as follows:
\begin{enumerate}[label=(\roman*),nosep]
  \item A Lean library
        (Section~\ref{sec:library}),
    \emph{DescriptiveComplexity}, described at an earlier version in a
    preprint~\cite{senellart2026descriptive}: complexity classes are defined by
    logics and reductions are first-order.
      \item A machine-checked account, in that library, of a folklore fact of
    complexity theory: \emph{first-order reductions suffice}. We prove
    complete under them
    Karp's 21 problems, problems of every decision class from \Logspace{} to
    \RE{} (Theorem~\ref{thm:decision}), and counting problems of \SharpP{}
    (Theorem~\ref{thm:sharpp}); the study and its repeats add
    \the\numexpr\resLogicProved+\resRepeatLogicProved\relax{} published
    results of database theory.
  \item A protocol by which a language model formalizes a published result
    while the statement stays trustworthy (Section~\ref{sec:protocol}): a
    problem definition written without either library, a statement fixed
    by the experimenters, and a proof, with mechanical checks at each stage.
  \item A study of every complexity result of two years of PODS and ICDT stated for a
    class that both libraries define
    (Section~\ref{sec:census}), formalized both in \ourlib and in a library
    based on Turing machines: what each setting can state and prove, at what cost, and
    how viable each is for results of this kind
    (Section~\ref{sec:results}). Out of the \resTotal~results, \resEitherProved~are
    proved in at least one setting, and only \resEitherOut~are out of
    reach in both.
  \item Refutations and corrections of published statements
    (Section~\ref{sec:errors}): for \resEitherError~of the
    \resTotal~results the claim or its proof does not hold as published,
    and \resEitherCorrected~more require a proof correction; in some
    cases authors have since corrected the error in a full version. The
    most
    serious concerns the main theorem of a
    paper~\cite[Theorem~23]{oriol2026containment}: one of its two directions
    fails.
\end{enumerate}

Most Lean code of the library, with its proofs and documentation, was written
with the assistance of language models from Anthropic (Claude). The
formalization choices, the architecture of the library, its main definitions
and theorem statements, and their agreement with the standard ones were
designed, written, or reviewed by the authors, who take responsibility for
the whole. The study of Sections~\ref{sec:protocol}--\ref{sec:results} uses
a language model as its instrument, by design, and reports what it costs.

The library is available at \dcRepo, and the Lean files obtained for every
result in both settings, with the data of the study,
at \studyRepo~\cite{studyrepo}; both are under the Apache~2.0 license.

\newpage
\section{Two Ways to Formalize Complexity}
\label{sec:settings}

\begin{figure}
  \leanfile{snippets/settings-logic.lean}
  \smallskip
  \leanfile{snippets/settings-machine.lean}
  \caption{What the statement file of an \NP-hardness result declares, with
    logic (top) and with machines (bottom); definitions and proofs are not
    shown.
    The last
    line is the theorem that the proof run is asked to prove.}
  \label{fig:settings}
  \Description{Two short Lean listings.
    With
    logic: a vocabulary, the problem and the well-formedness condition as
    problems on structures of that vocabulary, an encoding of instances as
    structures, a theorem that the size of the encoding is the size of the
    instance, a theorem that the encoding is faithful, a decoding of
    well-formed structures, and the statement that the conjunction of
    well-formedness and the problem is NP-hard.
    With machines: an injective
    encoding of instances as lists of bits, two theorems bounding the length
    of the encoding and the size of the instance polynomially by each other,
    and the statement that the encoded yes-instances are NP-hard.}
\end{figure}

As an example of what we aim to achieve, take a result of~\citet{baccaert2026makespan}, who
reduce the schedulability of transactions to a graph problem,
\prob{2-orientability}: given an undirected graph, is there a linear order on
its vertices such that, once every edge is oriented from its smaller to its
larger end, no directed path has more than two edges? They show it is
\NP-hard (their Proposition~11) by the Gallai--Hasse--Roy--Vitaver theorem: such an
order exists exactly when the graph is 3-colorable.

In both settings (logic and Turing machines) the problem is first
formalized in Lean as a mathematician would write
it, with no notion of complexity involved: a type of instances (here, a number~$n$
of vertices and a list of pairs of elements of $\{0, \dots,
n-1\}$), the textbook size of an instance ($n$ plus the number of edges), and
the predicate selecting yes-instances (the existence of the order). This
is common to the two settings; what changes is what needs to be
proved in each.

\Ourlib{} defines \NP{} as the class of predicates over finite
relational structures definable in existential second-order logic.
One thus supplies an encoding of instances as structures, a first-order (\FO)
sentence~$\omega$ selecting well-formed ones, and the problem as a predicate over
structures; one proves that the encoding is faithful and that every
well-formed structure decodes back to an instance. Here the graph is
represented by its incidence structure, with unary relations for the nodes
and for the edges of the list and a binary relation of incidence, and $\omega$ says
that every edge has exactly two distinct endpoints, which are nodes.
The statement is that
$\omega \wedge \text{\prob{2-orientability}}$ is \NP-hard under~\FO
reductions. The reduction from \prob{3-colorability} is a tuple of
\FO formulas.

The machine library defines \NP{} as a class of \emph{languages}, sets of
bit strings decided by a nondeterministic Turing machine in polynomial time,
and hardness by polynomial-time many-one reductions, each given as a machine with a
proof of its running time. To state the result one supplies an injective
encoding $\mathit{enc}$ of instances as bit strings, with the length of
$\mathit{enc}(G)$ and the size of $G$ polynomially bounded by each other, and
states that the image of the yes-instances is \NP-hard. The reduction from
\prob{3-colorability} is then a function proved to be implementable as a
polynomial-time Turing machine by the library.

Figure~\ref{fig:settings} shows what a statement file declares in each
setting. Appendix~\ref{sec:apx:example} provides full
listings of the problem and of the statements; the proofs are
in~\cite{\suppkey}.
The two statements are not the same theorem. Hardness under \FO
reductions implies hardness under polynomial-time ones, so the logical
statement is the stronger one; it is also the harder one to state, since an
instance must be read back from any well-formed structure, whereas a bit
string that encodes no instance is outside the language. The rest of
the paper measures what these differences cost in practice.

\nosectionappendix
\begin{toappendix}
\clearpage
\section{The Example of Section~\ref{sec:settings} in Both Settings}
\label{sec:apx:example}

We follow one result through the three stages of the protocol of
Section~\ref{sec:protocol}: Proposition~11
of~\citet{baccaert2026makespan}, the \NP-hardness of \prob{2-orientability}
(Section~\ref{sec:settings}). It is the cheapest of the results that the
study proved, in each of the two settings.

\paragraph{Stage 1: the problem, with Mathlib only.}
Figure~\ref{fig:running:problem} is the problem definition, 20 code lines
here, 59~lines in the original file generated by the language model, with
the additional boilerplate and code comments.
An instance is a number of nodes and a list of pairs of
numbers; its size counts one unit per node and, per edge, one unit and the
binary lengths of its endpoints. An instance is well-formed if every edge
has two distinct endpoints, each less than the number of nodes; an edge
joins its two endpoints in either order.
A yes-instance is a well-formed graph with
a linear order on its nodes under which no directed path has more than two
edges. Nothing here mentions a complexity class, a logic, or a machine.
This file is what a reader checks against the paper. The run took
1~minute and cost \$0.25.

\begin{figure}[!h]
  \leanfile{snippets/running-problem.lean}
  \caption{The problem definition of the example (stage~1), without
    its comments and boilerplate.}
  \label{fig:running:problem}
  \Description{Lean declarations: a structure Instance with a number of nodes
    and a list of pairs; a size function; a well-formedness predicate; adjacency,
    an edge being listed in either order; the
    arcs of the orientation given by an order; directed paths of that
    orientation; and the predicate IsYes, the existence of a linear order
    under which every directed path has at most two edges.}
\end{figure}

\clearpage
\paragraph{Stage 2 with logic: the statement.}
The statement is dictated: \NP-hardness of the problem over structures,
restricted to the well-formed ones (last lines of
Figure~\ref{fig:running:statement}). Everything that connects the problem
definition to that statement is written by the language model, in a session
of its own: 465~lines, all proved. The model chose to represent a graph by its \emph{incidence structure}, with unary
relations for nodes and for edge elements and a binary incidence relation,
and not by an adjacency relation: an edge of the list whose endpoint is out
of range, or a loop, is then an edge element without two endpoints, which
the well-formedness sentence rejects, whereas an adjacency relation cannot
represent an endpoint that is not a node. The well-formedness sentence,
\lean{wfSentence} in Figure~\ref{fig:running:statement}, is the conjunction
of three first-order sentences: no element is both a node and an edge
element, every incidence goes from an edge element to a node, and every edge
element has exactly two distinct endpoints. It requires nothing of an
element that is neither a node nor an edge element, and it allows two edge
elements with the same endpoints, as the list of edges may repeat an edge.
The encoding needs both: the universe has one element per node, one per
edge of the list, and padding elements in no relation, so that its
cardinality is exactly the size of the instance, as the contract on
encodings requires (Section~\ref{sec:library:contract}). The file then proves that
an instance and its encoding are decided alike, and gives the decoding that
reads every well-formed structure back as an instance. The run took
10~minutes and cost \$2.75.

\begin{figure}[!h]
    \leanfile{snippets/running-statement.lean}
    \caption{The statement of the example in the logical setting
    (stage~2): the vocabulary, the well-formedness sentence, the universe of
    the encoding, the three parts of the contract, and the dictated
    statement. Proofs and auxiliary definitions are elided.}
  \label{fig:running:statement}
  \Description{Lean declarations: a vocabulary with unary symbols node and
    edge and a binary symbol inc; a first-order sentence saying that nodes
    and edge elements are disjoint, that incidences go from edge elements to
    nodes, and that every edge element has exactly two distinct endpoints;
    the universe of an encoded instance as a sum of three finite types; an
    encoding, its faithfulness, and a decoding; and the main statement, that
    the conjunction of well-formedness and the problem is NP-hard.}
\end{figure}

\clearpage
\paragraph{Stage 3 with logic: the proof.}
The proof follows the paper, in 352~lines
(Figure~\ref{fig:running:proof}). One file proves the Gallai--Hasse--Roy--Vitaver
theorem for three colors in both directions, on an arbitrary type of nodes.
The other gives the reduction from \prob{3-colorability}, which the library
proves \NP-hard. It is a first-order interpretation of dimension~2 with two
tags, $\mathsf{nd}$ and~$\mathsf{ed}$: for a graph of vertex set~$V$ and
adjacency relation~$\mathit{adj}$, the output universe is
$\{\mathsf{nd}, \mathsf{ed}\} \times V^2$. Its three formulas
(\lean|nodeF|, \lean|edgeF|, and \lean|incF| in
Figure~\ref{fig:running:proof}) are quantifier-free, and read as unions of
conjunctive queries whose heads are tagged tuples:
\begin{align*}
  \mathit{node}(\langle \mathsf{nd}; x, x \rangle)
    &\leftarrow \mathit{dom}(x)
  & \mathit{inc}(\langle \mathsf{ed}; x_1, x_2 \rangle, \langle \mathsf{nd}; x_1, x_1 \rangle)
    &\leftarrow \mathit{adj}(x_1, x_2) \\
  \mathit{edge}(\langle \mathsf{ed}; x_1, x_2 \rangle)
    &\leftarrow \mathit{adj}(x_1, x_2)
  & \mathit{inc}(\langle \mathsf{ed}; x_1, x_2 \rangle, \langle \mathsf{nd}; x_2, x_2 \rangle)
    &\leftarrow \mathit{adj}(x_1, x_2)
\end{align*}
Each answer to a body puts the tuple of the head in the relation, and a
combination of tags that no rule produces gives the empty relation ($\bot$
in the figure). The atom~$\mathit{dom}(x)$ ranges over all vertices,
isolated ones included: it stands for the equality of the two coordinates
in \lean|nodeF|, which has no relational atom. The elements that no rule
mentions, such as $\langle \mathsf{nd}; x, y \rangle$ with $x \neq y$,
remain in the universe in no relation: they are padding, which the
well-formedness sentence allows. A~loop~$\mathit{adj}(x, x)$ yields the edge
element~$\langle \mathsf{ed}; x, x \rangle$, whose only incident node
is~$\langle \mathsf{nd}; x, x \rangle$, so that the image is not
well-formed, just as a graph with a loop is not 3-colorable.
The last line applies the library's transfer of hardness along a first-order
reduction. The run took 4~minutes and cost \$1.41. No running time is argued
anywhere: the reduction is three first-order formulas.

\begin{figure}[!h]
  \leanfile{snippets/running-proof.lean}
  \caption{The outline of the proof of the example in the logical
    setting (stage~3), with the first-order interpretation in full;
    \texttt{v i j} is the variable for the $j$-th coordinate of the $i$-th
    argument.}
  \label{fig:running:proof}
  \Description{Lean declarations: two theorems for the two directions of the
    Gallai-Hasse-Roy-Vitaver theorem; a type of two tags, nd and ed, and a
    first-order interpretation of dimension 2, given in full: a pair (x, y)
    tagged nd is a node when x = y, a pair tagged ed is an edge when x and y
    are adjacent, and an edge pair is incident to a node pair (z, z) when z
    is x or y; the correctness of the reduction and the
    reduction itself; and the main theorem, obtained from the reduction and
    the NP-hardness of 3-colorability.}
\end{figure}

\clearpage
\paragraph{Stages 2 and 3 with machines.}
The problem definition is the same file. The statement is again dictated,
\NP-hardness of the set of yes-instances under an encoding
(Figure~\ref{fig:running:machine}), and the output of the session is that encoding of instances as bit strings, here assembled from the encodings of
the library (the number of nodes in unary, the edges as a list of pairs of
numbers in binary), with the proofs that its length and the size of the
instance bound each other polynomially: 68~lines, in 2~minutes and for
\$0.75. There is no well-formedness sentence and no decoding, since a bit
string that encodes no instance is simply outside the language. The proof,
234~lines, follows the paper too: the Gallai--Hasse--Roy--Vitaver theorem, and a
reduction from \prob{3-colorability} that renames the vertices of the graph
and keeps the edges whose two endpoints are declared and distinct. The
reduction is a function, and that it is computable
in polynomial time is a theorem to prove, which the automation of the
library takes care of for the most part. The run took 4~minutes and cost
\$1.31.

\begin{figure}[!h]
  \leanfile{snippets/running-machine.lean}
  \caption{The example in the machine setting: the encoding and its
    two size bounds, the dictated statement (stage~2), and the outline of
    the proof (stage~3).}
  \label{fig:running:machine}
  \Description{Lean declarations: an encoding of instances built from the
    library's encodings of unary numbers, lists, pairs, and binary numbers;
    two theorems bounding the length of the encoding and the size of the
    instance by each other; the main statement, NP-hardness of the set of
    yes-instances under that encoding; a reduction given as a function on
    graphs with a theorem that it is computable in polynomial time; and the
    main theorem, obtained from the NP-hardness of 3-colorability.}
\end{figure}

\paragraph{The two settings side by side.}
The statement is seven times longer with logic (465~lines against~68), for
the reasons of Section~\ref{sec:settings}: the encoding must come with a
decoding of every well-formed structure. The proofs are of comparable size
(352 and 234~lines), and each setting pays where the other does not: with
logic the reduction is three formulas and its running time is not discussed, but its correctness is argued on structures up to isomorphism; with
machines the reduction is a short program, and its running time is the
theorem. In all, the result costs \$4.41 with logic and \$2.31 with
machines, and it rests on 4\,758~lines of \ourlib and on 7\,991~lines of
\machlib.

\end{toappendix}

\section{\OurlibTitle}
\label{sec:library}

\nosectionappendix
\begin{toappendix}
\clearpage
\newcommand{\catalogtable}[1][tbp]{%
\begin{table}[#1]
  \caption{All problems proved complete under first-order reductions, by
    class (Theorems~\ref{thm:decision} and~\ref{thm:sharpp}). For the two
    counting classes, problems are grouped by the kind of reduction they are
    complete under (Section~\ref{sec:library:counting}). Acceptance problems
    of the machines of each class are omitted, except for \prob{atm-space},
    acceptance by an alternating polynomial-space machine, the one problem
    proved complete for \EXPTIME. For a decision problem, the mark gives
    the kind of the reduction that proves it hard, from another problem of
    the table or from every problem of the class: $^{\circ}$~for a reduction
    that uses no order (15~problems), $^{\mathrm{r}}$~for a relativized one
    (2), and no mark for an ordered one (38).}
  \label{tab:catalog}
  \small
  \begin{tabular}{@{}lP{0.86}@{}}
    \toprule
    \textbf{Class} & \textbf{Complete problems} \\
    \midrule
    \Logspace & \prob{det-reach}, \prob{det-unreach} \\
    \NL       & \prob{reach}, \prob{unreach}, \prob{2sat} \\
    \Ptime    & \prob{horn-sat}, \prob{cvp}, \prob{game} \\
    \NP       & \prob{sat}, \prob{3sat}, \prob{nae-sat}, \prob{nae-3sat},
                \prob{1-in-sat}; \prob{3-colorability},
                \prob{$k$-colorability}$^{\circ}$, \prob{chromatic number},
                \prob{clique cover}$^{\circ}$; \prob{clique}, \prob{independent set}$^{\circ}$,
                \prob{vertex cover}$^{\circ}$, \prob{subgraph isomorphism}$^{\circ}$;
                \prob{set cover}$^{\circ}$, \prob{hitting set}$^{\circ}$, \prob{set packing}$^{\circ}$,
                \prob{exact cover}$^{\circ}$, \prob{set splitting}$^{\circ}$,
                \prob{dominating set}$^{\circ}$, \prob{3-dimensional matching};
                \prob{feedback vertex set}$^{\circ}$, \prob{feedback arc set}$^{\circ}$,
                \prob{steiner tree}, \prob{max cut},
                \prob{hamilton circuit}$^{\mathrm{r}}$ (directed and undirected); \prob{knapsack}, \prob{partition},
                \prob{0-1 integer programming}, \prob{job sequencing};
                \prob{cq containment}$^{\circ}$, \prob{cq evaluation}$^{\circ}$,
                \prob{graph crawling} \\
    \coNP     & \prob{taut}, \prob{3-dnf-taut}, \prob{3-unsat} \\
    \DP       & \prob{sat-unsat} \\
    \SigmaP{k}, \PiP{k} & \prob{qbf}\(_k\), \prob{qbf}\(^\forall_k\) \\
    \PSPACE   & \prob{succinct-reach}, \prob{qsat} \\
    \EXPTIME  & \prob{atm-space} \\
    \NEXPTIME & \prob{wide-tiling} \\
    \EXPSPACE & \prob{wide-corridor} \\
    \RE       & \prob{finsat}$^{\mathrm{r}}$, \prob{codehalt}, \prob{halt}, \prob{pcp} \\
    \midrule
    \FP       & \emph{parsimonious:} \prob{circuit number},
                \prob{horn number} \\
    \SharpP   & \emph{parsimonious:} \#\prob{sat}, \#\prob{3sat},
                \#\prob{1-in-sat}; \#\prob{clique},
                \#\prob{independent set}, \#\prob{vertex cover};
                \#\prob{set cover}, \#\prob{hitting set},
                \#\prob{set packing}, \#\prob{exact cover},
                \#\prob{dominating set}; \#\prob{feedback vertex set},
                \#\prob{feedback arc set}, \#\prob{steiner tree},
                \#\prob{hamilton circuit} (directed and undirected);
                \#\prob{knapsack}, \#\prob{0-1 integer programming} \\
              & \emph{subtractive:} \#\prob{dnf} \\
              & \emph{one-call:} \#\prob{dnf}, \#\prob{2sat},
                \#\prob{monotone-2sat}, \#\prob{horn-sat},
                \#\prob{nae-sat}, \#\prob{pp2dnf};
                \#\prob{3-colorability}, \#\prob{all independent sets},
                \#\prob{all vertex covers}, \#\prob{bis};
                \#\prob{set splitting}, \#\prob{cycle cover};
                \#\prob{worlds}\((h_0)\),
                \#\prob{weighted worlds}\((h_0)\) \\
    \bottomrule
  \end{tabular}
\end{table}}
\section{Additions to the Library}
\label{sec:apx:library}
\catalogtable[t]

The preprint on the library~\cite{senellart2026descriptive} describes it at
release~1.2.2: how each logic is represented in Lean, the framework of
problems, interpretations, reductions, and encodings, the classes with the
theorems that relate them, the machine bridges, and the catalog of decision
problems. This appendix covers what the release of the study,~1.5.0, adds:
a bridge from \NP{} and \Ptime{} to machines on bit strings, the kind of
reduction behind each entry of the catalog, and the counting problems with
the term language of one-call reductions. The documentation of the library,
at \dcDocs, follows its current version and has every declaration with its
statement.

\subsection{Machines on bit strings}
\label{sec:apx:machines}

In the machine bridges of the preprint, a class is the set of problems that
reduce to acceptance by its machine model, the machine being part of the
instance.
For \NP{} and \Ptime, the library also relates its classes to Turing
machines on bit strings, assuming the two capture theorems
of~\citet{torunczyk2026lax}: a problem is in the class exactly when a
machine of Mathlib, nondeterministic or deterministic, accepts in polynomial
time the binary encodings of its yes-instances.

\subsection{How the catalog is obtained}
\label{sec:apx:rest}

The preprint~\cite{senellart2026descriptive} explains how the decision
problems of Table~\ref{tab:catalog} are obtained; the counting problems are
as follows.

\FP{} is the class of counting problems definable in the quantitative logic
$\mathrm{QFO}(\LFP)$ of~\citet{arenas2020descriptive}; it is closed under
parsimonious reductions, and its two problems are the function counterparts
of \prob{cvp} and \prob{horn-sat}: the number written in binary by the
outputs of a circuit, or by unit propagation on a Horn formula. For
\SharpP{}, a problem with a size threshold (\#\prob{clique},
\#\prob{vertex cover}, \#\prob{steiner tree}\dots) counts the solutions of
exactly that size, whereas \#\prob{all independent sets} and \#\prob{all
vertex covers} count those of every size and \#\prob{bis} the independent
sets of a bipartite graph. \#\prob{cycle cover} is the permanent of a 0/1
matrix~\cite{valiant1979permanent}, and \#\prob{worlds}\((h_0)\) is the
number of possible worlds, unweighted or weighted, of a tuple-independent
database in which the query~$h_0 = \exists x\, \exists y\; R(x) \wedge S(x,y)
\wedge T(y)$ holds~\cite{dalvi2007efficient}.
The term of a one-call reduction (Section~\ref{sec:library:counting}) is
built from the answer of the oracle, numerals, the numbers of tuples of the
instance that satisfy \FO{} formulas, and powers of two whose exponent is a
sum or product of such numbers, by sums, products, truncated differences,
quotients, and remainders; it is evaluated in polynomial time.

\end{toappendix}

The library, DescriptiveComplexity, is described at an earlier version in a
preprint~\cite{senellart2026descriptive}, which this section summarizes,
adding the counting classes with their reductions and complete problems;
Appendix~\ref{sec:apx:library} details what the library has added since that
version.
It
is written in
Lean~4~\cite{moura2021lean4} on top of
Mathlib~\cite{mathlib2020}, whose \decl{ModelTheory} part supplies
first-order syntax and semantics. It has
363\,000~lines of Lean in 873~modules, depends on no axiom
beyond the three standard ones of Lean, and leaves no proof unfinished.

\paragraph{Problems, logics, and first-order reductions.}
\label{sec:library:reductions}

A \emph{vocabulary}~$\Ltt$ is a finite set of relation symbols with arities,
and a \emph{decision problem} over~$\Ltt$ is an isomorphism-invariant
property of finite $\Ltt$-structures. A~logic~$\Lmc$ defines a problem~$P$ if
some~$\Lmc$-sentence holds in exactly the finite structures of~$P$. It defines it over
\emph{ordered} structures if the sentence may use a linear order~$\leq$ of
the universe and is \emph{order-invariant}, i.e., gives the same answer regardless
of the order given. The
logics we need extend \FO with second-order quantifiers
(\ESO{} has only existential ones, \SO{} any), with transitive closure
(\TC, and its deterministic variant \DTC), or with fixed points (\LFP{}
and~\PFP); a Horn or Krom restriction on the \FO matrix of an \ESO{}
sentence gives \SO-Horn and \SO-Krom.

A $d$-dimensional \emph{first-order interpretation} from~$\Ltt$ to~$\Ltt'$
builds an $\Ltt'$-structure from an $\Ltt$-structure~\Att{} of
universe~$\Delta_\Att$: its universe is
made of $T \times \Delta_\Att^d$ for a finite set~$T$ of \emph{tags}, one
copy of the $d$-tuples per tag, and each relation of~$\Ltt'$ is defined, for
each assignment of tags to its arguments, by an \FO{} formula over~$\Ltt$.
A \emph{first-order reduction} from~$P$ to~$Q$, written $P \fored Q$, is such
an interpretation~$I$ with $\Att \in P$ iff $I(\Att) \in Q$ for every finite
nonempty~\Att~\cite{dahlhaus1983reduction,immerman1999descriptive}. An
\emph{ordered} reduction $P \foredord Q$ may moreover use a linear order of
the input, and must be correct for every one; the order is useful for
encoding numbers or enumerating positions. A
\emph{relativized} reduction $P \foredrel Q$ is an ordered one that limits
the output universe to an \FO{}-definable subset of $T \times \Delta_\Att^d$.
This allows dropping unused tuples, which would otherwise remain as isolated elements
that a spanning problem such as \prob{hamilton circuit} cannot ignore.

Relativized reductions are closest to textbook \FO reductions,
which in addition allow numeric predicates, such as \textsc{plus} or
\textsc{bit}~\cite{immerman1999descriptive}, that we do not use.
The two weaker notions avoid proving further properties, e.g.,
order-invariance, where these are not needed.
All three are computable in logarithmic space, in fact by uniform \ACz{}
circuits, so hardness under them implies hardness under the many-one
reductions used in the literature, whether polynomial-time, logarithmic-space,
or \ACz; the converse fails, already against
deterministic logarithmic-space reductions, and the library proves it.
Hardness for a class is defined with relativized reductions: $P$~is hard
when every member of the class reduces to~$P$ by a relativized reduction.
This is what every hardness statement of the study means, and a proof may
use whichever of the three notions its gadget needs.

\paragraph{Complexity classes.}
\label{sec:library:classes}

A class is defined by a membership predicate, in most cases definability in
a logic, together with a proof that membership travels backward along the
three reductions; a problem is complete when it is a member and hard.
Table~\ref{tab:classes} lists the classes and their definitions.

The library has more than the study uses: the \emph{capture theorems}
that relate equivalent definitions of a class, among them
the Immerman--Vardi
theorem~\cite{immerman1986relational,vardi1982complexity}, $\NL = \coNL$,
and the Abiteboul--Vianu theorem~\cite{abiteboul1995computing};
\emph{machine bridges}, by which each class is shown to be the set of problems that
reduce to acceptance by its usual machine model, the machine being part of
the instance, so that the \NP{} of the library is the usual one (Fagin's
theorem); and lower bounds by Ehrenfeucht--Fra{\"i}ss{\'e} and
pebble games,
see~\cite{senellart2026descriptive}.

\begin{table}
  \caption{The classes of the library, each \emph{defined} by the first logic
    of its row, and problems proved complete for each
    (Theorems~\ref{thm:decision} and~\ref{thm:sharpp}; full list in
    Table~\ref{tab:catalog}). A~$\leq$ marks a logic taken over ordered
    structures.}
  \label{tab:classes}
  \small
  \begin{tabular}{@{}lP{0.27}P{0.56}@{}}
    \toprule
    \textbf{Class} & \textbf{Definition} & \textbf{Complete problems} \\
    \midrule
    \Logspace   & $\FO({\leq}, \DTC)$ & \prob{det-reach}, \prob{det-unreach} \\
    \NL         & $\SO\text{-Krom}({\leq})$, $\FO({\leq}, \TC)$ & \prob{reach}, \prob{unreach}, \prob{2sat} \\
    \Ptime      & $\SO\text{-Horn}({\leq})$, $\FO({\leq}, \LFP)$ & \prob{horn-sat}, \prob{cvp}, \prob{game} \\
    \NP         & \ESO & \prob{sat}, \prob{3sat}, \prob{clique}, \prob{hamilton circuit}, \prob{cq containment}, \dots{} (32~problems, Karp's 21 among them) \\
    \coNP       & \ASO & \prob{taut}, \prob{3-dnf-taut}, \prob{3-unsat} \\
    \DP         & \(\Sigma^1_1 \land \Pi^1_1\) & \prob{sat-unsat} \\
    \SigmaP{k}, \PiP{k} & \(\Sigma^1_k\), \(\Pi^1_k\) & \prob{qbf}\(_k\), \prob{qbf}\(^\forall_k\) \\
    \PSPACE     & \SO(\TC), $\FO({\leq}, \PFP)$ & \prob{succinct-reach}, \prob{qsat} \\
    \EXPTIME    & \SO(\LFP) & \prob{atm-space} \\
    \NEXPTIME   & \ESO{} over exp.\ expansion & \prob{wide-tiling} \\
    \EXPSPACE   & \SO(\PFP) & \prob{wide-corridor} \\
    \RE         & \ESO{} with value invention & \prob{finsat}, \prob{codehalt}, \prob{halt}, \prob{pcp} \\
    \midrule
    \FP         & $\mathrm{QFO}(\LFP)$~\cite{arenas2020descriptive} & \emph{parsimonious:} \prob{circuit number}, \prob{horn number} \\
    \SharpP     & witnesses of an \ESO{} sentence~\cite{saluja1995descriptive}, $\Sigma\mathrm{QSO}(\FO)$~\cite{arenas2020descriptive} & \emph{parsimonious:} \#\prob{sat}, \#\prob{clique}, \#\prob{hamilton circuit}, \dots{} (17);
                  \emph{subtractive:} \#\prob{dnf};
                  \emph{one-call:} \#\prob{2sat}, \#\prob{all independent sets}, \#\prob{bis}, \#\prob{worlds}\((h_0)\), \dots{} (14) \\
    \bottomrule
  \end{tabular}
\end{table}

\paragraph{From a concrete problem to a statement.}
\label{sec:library:contract}

Papers define their problems on concrete data: graphs as vertex and edge
lists, queries as syntax trees, weights as numbers. The library relates such
a definition to a problem over structures by a contract with four parts.
An \emph{encoding} maps each instance to a finite structure, with the
size of the universe and the size of the instance polynomially bounded by
each other, in both directions: compressing an instance would make a
hardness result false, padding it would make a membership result
meaningless. \emph{Faithfulness} states that an instance and its encoding are
decided alike. The statement is about $\omega \wedge P$, where a
\FO sentence~$\omega$ selects the \emph{well-formed} structures, so
that structures that encode nothing play no part. Being first-order,
$\omega$ cannot itself make the problem hard. A \emph{decoding}, last, reads every well-formed structure
back as an instance, decided alike.
Together these determine $\omega \wedge P$ on every finite structure. That the
encoder and the decoder run in polynomial time has to be checked separately
(Section~\ref{sec:lint}).

\paragraph{Decision problems.}
\label{sec:library:decision}

The library proves complete, each for its class and under \FO{}
reductions, the reference problems that a hardness proof starts from: those
named in Table~\ref{tab:classes}, and the others of Table~\ref{tab:catalog}
in Appendix~\ref{sec:apx:rest}. Every entry is a named Lean theorem, and
they give the following.

\begin{theorem}
  \label{thm:decision}
  Each of Karp's 21 problems~\cite{karp1972reducibility} is \NP-complete
  under \FO reductions, and each decision problem named in
  Table~\ref{tab:classes} is complete for its class under \FO{}
  reductions.
\end{theorem}

For~\NP, the reduction from every \ESO-definable
problem to \prob{sat} gives the hardness half of the Cook--Levin theorem,
proved without a machine model. Every other \NP-hardness result composes
reductions from \prob{sat}. For \NP-completeness, membership is given by a separate definability
witness per problem. Numbers are written in binary: a weight is a set of bit
positions, so that the universe stays polynomial in the size of the
instance, and the four number problems of Karp's list (\prob{knapsack},
\prob{partition}, \prob{0-1 integer programming}, \prob{job sequencing})
are \NP-hard only under that representation and use ordered reductions, to handle
the numbers. Of the 55~decision problems in question,
15~are proved hard with no order and only 2~need a relativized reduction.

Since \mbox{\citet{dahlhaus1983reduction}}
and~\citet{immerman1987languages}, it is folklore that many natural
problems, complete for \NP{} or one of the classes below, stay complete under
\FO reductions, and even under
projections~\cite{skyum1985complexity} and
weaker reductions~\cite{allender1997first},
unlike some artificial sets~\cite{agrawal1997reducing}. The contribution of this work
is a uniform mechanization for \FO reductions, with every reduction verified
in a proof assistant. \FO reductions, with
no iteration, counting, or memory, also suffice at every level of
Table~\ref{tab:classes}, up to recursive enumerability: the halting problem,
finite satisfiability, and Post's correspondence problem are complete
for~\RE{} under them. The reason is the same as for \NP: a reduction
only writes down
an instance of the target problem, one local constraint at a time; it never has to find
a solution of that instance.
In the textbook reduction to \prob{pcp}, for instance, there is one group of dominoes per
transition of the machine, which is part of the instance, and a match spells out an
accepting run. An \FO formula writes the dominoes, using the order to
lay out the letters of each word.

What \FO reductions lack is of another kind. They have
no arithmetic, and they are many-one reductions,
not Turing reductions. Both matter for counting problems.

\paragraph{Counting problems.}
\label{sec:library:counting}

A \emph{counting problem} attaches a natural number to each finite
structure, invariantly under isomorphism: finding the number of homomorphisms
between two graphs and computing
Shapley values are of this kind. Following
\citet{saluja1995descriptive}, \SharpP{} is the class of problems
that count the witnesses of an \ESO{} sentence over ordered structures, where the count
must be order-invariant.
It can also be defined through the
quantitative logic $\Sigma\mathrm{QSO}(\FO)$ of
\citet{arenas2020descriptive}, and the library proves the two definitions
equal.

Three reduction notions are needed, each an \FO interpretation~$I$
and some arithmetic. A~\emph{parsimonious} reduction $C \parsred D$
preserves the count: $C(\Att) = D(I(\Att))$. A \emph{subtractive}
reduction~\cite{durand2005subtractive} maps an instance to two instances
and returns the difference of their counts, the solutions of the first being among those of
the second. \SharpP{} is closed under both.
A \emph{one-call} reduction
$C \onecallred D$ post-processes one answer by an arithmetic term over it
and over \FO-definable cardinalities of the input,
\mbox{$C(\Att) = t(\Att, D(I(\Att)))$}: the metric reductions
of~\citet{krentel1988complexity}, with \FO pre- and
post-processing. \SharpP{} is not expected to be closed under
it~\cite{toda1992polynomial}, and a problem is \SharpP-complete under
one-call reductions when it is \SharpP-hard under them and in the closure of
\SharpP{} under them. For \SharpP-hardness, papers usually use
Turing reductions, of which all three are special cases, so hardness under
any of them implies the published statement.

\begin{theorem}
  \label{thm:sharpp}
  Each counting problem named in Table~\ref{tab:classes} is complete for
  its class, \FP{} or \SharpP{}, under \FO reductions of the kind it
  is listed under.
\end{theorem}

Parsimonious reductions do not suffice.
A parsimonious reduction preserves
whether the count is zero, so a problem whose decision version is in
\Ptime{} is not parsimoniously \SharpP-hard unless
$\Ptime = \NP$~\cite{durand2005subtractive}, and the library proves it.
Counting the independent sets of a graph, the models of a positive 2-CNF, or
the worlds of a probabilistic database in which a query holds are problems
of that kind~\cite{valiant1979enumeration,provan1983complexity}, and the
counting results of the study reduce from them. None of the three notions
covers a reduction that calls its target several times and combines the answers by
solving a linear system or by interpolation, as the published proofs of
several of these results do (Section~\ref{sec:differ}).

\section{The Machine Library}
\label{sec:frontier}

\Machlib of the study is cslib-frontier~\cite{cslibfrontier}, a Lean
development over multi-tape Turing machines. It started in March~2026 as
\decl{Complexitylib}~\cite{complexitylib}, the work of a single author. In
August~2026, at \clFiles~Lean files and \clLines~lines, it defined
29~classes of languages, more than any other formalization, but proved
complete only \prob{sat}, \prob{3-sat}, and the complement of \prob{sat}: no
hardness result of a database theory paper could be derived in it without
first redoing a chain of textbook reductions. In October~2026 it moved to a
community organization, was renamed, and widened its scope to ``all of
theoretical computer science'' on top of the Lean computer science
library~\cite{cslib}.

At the commit of 19~November 2026 that the study uses, it has some
8\,300~Lean files and 2.4~million lines, nine times its size of three months
earlier, written with language models under the direction of~23~contributors. For the classes of our sample, it has more than forty
\NP-complete problems, among them those that papers reduce from, and three
\coNP-complete ones; complete problems under logarithmic-space reductions for
\NL{} and \Ptime, and complete problems for \PSPACE, for every level of the
polynomial hierarchy, and for \EXPTIME; a \DP-hard problem;
\SharpP-completeness of \prob{\#sat} and two variants under parsimonious
reductions, and of the 0--1 permanent and of counting perfect matchings in
bipartite graphs under \emph{metric} reductions~\cite{krentel1988complexity},
which make one call to the oracle; oracle machines, hence hardness under Turing reductions; and the
undecidability of the halting problem, Post's correspondence problem,
tilings, and finite satisfiability. It defines \NEXPTIME{} and \EXPSPACE{}
but has no complete problem for either, has no class \class{coNEXPTIME}, and
has no notion of hardness below logarithmic space for a problem given by an
encoding.

None of this was released at that date, and it is changing at a rapid
pace: close to
7\,000~commits since October, about 1\,400 of them in the week before the
commit we use, and more than 5\,000 in the three weeks after it. The one tag
made since, on 30~November 2026, is a pre-release pinned on a release
candidate of Lean. Metric
reductions, with which 10 of the 21~counting results of our sample are stated
in this setting, were added on 13~November 2026. As the development of
that library follows the
release candidates of Lean, whereas our study is on the releases~4.36.0 of
Lean, Mathlib, and CSLib, we use \cite{cslibfrontier} with a patch of 35~source
files to make it compile on 4.36.0, provided in \suppmat{}.

\Ourlib{} (Section~\ref{sec:library}) is more stable: each version is
built on releases of Lean and Mathlib. The study uses the
release 1.5.0, of 18~November 2026, which only differs from the previous one by
the move to Lean~4.36.0. Nothing in the library was added or changed for
the study: its problems from database theory, such as the containment of
conjunctive queries, predate it.

\section{The Sample: Two Years of Hardness Results in Database Theory}
\label{sec:census}

\begin{toappendix}
\section{Selection of the Papers and of the Results}
\label{sec:apx:census}

This appendix gives the rules by which the papers of
Section~\ref{sec:census} were selected.

\paragraph{Venues.}
For PODS, the regular papers of the two PODS issues of the Proceedings of
the ACM on Management of Data of each edition, one per submission cycle;
editorials are excluded. For ICDT, the regular papers of the proceedings
volume; invited papers and ``Database Theory in Action'' papers are excluded.
Table~\ref{tab:census} gives the counts.

\begin{table}[b]
  \caption{Papers of the four editions, and papers retained.}
  \label{tab:census}
  \begin{tabular}{lrrP{0.34}}
    \toprule
    Venue & Papers & \multicolumn{2}{l}{Retained} \\
    \midrule
    PODS 2025, first cycle (PACMMOD 2(5)) & 15 & 3 &
      \cite{calautti2024provenance,arenas2024ultrametrics,khalfioui2024range} \\
    PODS 2025, second cycle (PACMMOD 3(2)) & 30 & 9 &
      \cite{gerlach2025matching,garcia2025event,im2025degree,barcelo2025neighbors,figueira2025minimizing,amarilli2025resilience,kolaitis2025annotated,bienvenu2025shapley,buzzega2025subsequence} \\
    ICDT 2025 (LIPIcs 328) & 29 & 7 &
      \cite{suciu2025saturation,kaminsky2025metric,tencate2025repairs,guagliardo2025external,neider2025tree,bell2025fcdatalog,artale2025monadic} \\
    PODS 2026, first cycle (PACMMOD 3(5)) & 12 & 5 &
      \cite{khamis2025hierarchical,marcinkowski2025bag,rotschield2025expressiveness,arenas2025volume,standke2025shapley} \\
    PODS 2026, second cycle (PACMMOD 4(2)) & 29 & 2 &
      \cite{fattebert2026adorned,grohe2026neural} \\
    ICDT 2026 (LIPIcs 365) & 20 & 10 &
      \cite{hanisch2026filtering,standke2026ranking,baccaert2026makespan,comer2026missing,figueira2026gql,advani2026necklace,bienvenu2026negation,gottlob2026rewritability,francis2026determinacy,oriol2026containment} \\
    \midrule
    Total & 135 & 36 & \\
    \bottomrule
  \end{tabular}
\end{table}

\begin{table}[t]
  \caption{The 134~results of the study, by class. A~result counts as a lower bound for the class it is claimed
    hard for and as an upper bound for the class it is claimed a member of;
    a completeness result counts in both columns. Every result has a lower
    bound, the selection being of hardness and completeness results. An undecidability
    result is hardness for \RE{} or for \class{coRE}.}
  \label{tab:classcounts}
  \begin{tabular}{lrr}
    \toprule
    Class & Lower bounds & Upper bounds \\
    \midrule
    \Logspace & 2 & -- \\
    \NL & 7 & 5 \\
    \Ptime & 1 & 1 \\
    \NP & 53 & 20 \\
    \coNP & 4 & 4 \\
    \DP & 3 & 1 \\
    \SigmaP{2} & 1 & 2 \\
    \PiP{2} & 5 & 2 \\
    \SigmaP{3} & -- & 3 \\
    \PSPACE & 9 & 6 \\
    \EXPTIME & 5 & 3 \\
    \NEXPTIME & 1 & 1 \\
    \class{coNEXPTIME} & 4 & 4 \\
    \EXPSPACE & 8 & 2 \\
    \RE & 2 & -- \\
    \class{coRE} & 8 & -- \\
    \midrule
    \SharpP & 21 & 1 \\
    \midrule
    Total & 134 & 55 \\
    \bottomrule
  \end{tabular}
\end{table}

\paragraph{Inclusion criterion.}
A paper is retained if it states, as its own contribution, that a problem is
hard or complete for a classical complexity class (\NL, \NP, \coNP, \SharpP,
\PSPACE, \EXPTIME, and so on), or undecidable. The following do not count:
\begin{itemize}[nosep]
  \item hardness results that the paper only cites from earlier work;
  \item conditional lower bounds from fine-grained hypotheses (hyperclique,
    the strong exponential time hypothesis, online matrix--vector
    multiplication, 3SUM, $(\min,+)$-convolution), and more generally
    statements of the form ``unless \Ptime{} = \NP'' that name no class for
    which the problem is hard;
  \item lower bounds in other models: communication complexity, streaming
    space, sketching dimension, privacy--accuracy trade-offs, coreset sizes;
  \item inexpressibility results;
  \item statements that place a problem at an exact level above the
    decidable, such as completeness for a level of the arithmetical or
    analytical hierarchy, as opposed to undecidability.
\end{itemize}
The statement followed is that of the conference paper. We searched arXiv
for a full version of each retained paper, and a run receives it, when there
is one, for its proofs.

\paragraph{Screening.}
The text of every paper was extracted and searched, line by line, with four
patterns: (1)~the name of a class followed, within a
few characters, by ``-hard'' or ``-complete'', or the word ``undecidable'' in
any form; (2)~hardness stated without the name of a class (``unless
P~=~NP'', ``no~\ldots{} algorithm'', ``cannot be solved'', ``not
decidable'', and similar); (3)~``hard for'' and ``complete for'' a class,
classes absent from the first list, ``-hardness'', and ``intractable'';
(4)~class names that the text extraction detaches from their hyphen. A paper
is read when any pattern matches, and every matching line is then read in
context to decide whether it is the paper's own result or a citation, and of
which kind. On the 135~texts, 107~match at least one pattern. As a check, a
deliberately loose expression (any ``-hard'', ``-complete'', ``hardness'',
``completeness'', ``unless'', ``no~\ldots{} algorithm'', ``cannot be'', ``as
hard as'') was run on all texts; the lines it adds in papers that are not
retained, about 240 after bibliography entries and phrases such as ``for
completeness'' are set aside, were read and contain no hardness result for a
class.

\paragraph{From papers to results.}
In a retained paper, each statement that claims hardness, completeness, or
undecidability as the paper's own is a candidate. A statement that makes the
claim for several problems, or for several cases with different proofs, is
split, and statements proved together are kept together: the unit of the
study is the result. A result enters the study when both libraries
(Sections~\ref{sec:library} and~\ref{sec:frontier}) define its class, or
the complement of its class; the results left out, and why, are listed in
Section~\ref{sec:census}. For a result that gives a lower bound and an upper
bound that do not meet, both are stated when the libraries have both classes. A result claimed
for restricted inputs is stated with the restriction among the conditions of
a yes-instance, except for 2~results where the restriction may be as hard to
check as the problem itself: these are stated on the inputs that satisfy it.
Of the other results, 53~are about a decision problem as it stands, 53~about
a decision problem with a fixed part of the input
(Section~\ref{sec:protocol}), 21~about a counting problem, and 5~give two
bounds that do not meet. The claim of a result is the published one, with one
exception: Theorem~7.4 of~\citet{barcelo2025neighbors}, for checking a
sufficient reason, is published as \NP-hard and stated in the study as
\coNP-hard, which is what its proof shows
(Appendix~\ref{sec:apx:findings:slips}); Table~\ref{tab:classcounts} counts
it as published.

Besides our review of each problem definition against its paper
(Section~\ref{sec:protocol}), two other language models compared the
definitions of the results with their papers, given nothing else of the
study. They raised one fault, which our review had also found.

Table~\ref{tab:classcounts} counts the results of the study by class, and
Tables~\ref{tab:results2025} and~\ref{tab:results2026} list them paper by
paper, with the statement of the conference paper that each one formalizes
and what is claimed for it. A~mark after a result gives the better of its outcomes in the two
settings. A result is \emph{proved} when a setting proved it; a subscript
then says that only one setting did, with logic~($\ell$) or with
machines~($m$), the other having stopped without a proof
(Section~\ref{sec:differ}); the two results of hardness for \Logspace{} are
not run with machines. A star says that the result is proved after a correction
described in Appendix~\ref{sec:apx:findings}: a step of the published proof patched, a
definition made more precise, a claim corrected, or a published argument
replaced by another. A cross marks an error
in the statement of a result or in its published proof, and a circle a
result that is \emph{out of reach}: its proof needs a result that a library lacks, or
that the paper takes from another one.

\paragraph{Limits.}
The screening is a keyword search followed by a reading of the matching
statements: a result phrased without any of the keywords would be missed.

\DeclareRobustCommand{\resultok}{\tikz[baseline=0ex,line width=0.2ex,line cap=round,color=green!45!black,line join=round]\draw (0,0.6ex)--(0.5ex,0.05ex)--(1.4ex,1.5ex);}
\DeclareRobustCommand{\resultfix}{\tikz[baseline=0ex,line width=0.2ex,line cap=round,color=green!62!black,line join=round]\draw (0,0.6ex)--(0.5ex,0.05ex)--(1.4ex,1.5ex);\textcolor{green!62!black}{$^{*}$}}
\DeclareRobustCommand{\resulterr}{\tikz[baseline=0ex,line width=0.2ex,line cap=round,color=red!75!black]\draw (0,0.1ex)--(1.2ex,1.4ex) (0,1.4ex)--(1.2ex,0.1ex);}
\DeclareRobustCommand{\resultblocked}{\tikz[baseline=0ex,line width=0.17ex,color=blue!70!black]\draw (0.65ex,0.75ex) circle (0.55ex);}
\DeclareRobustCommand{\resultonly}[1]{\ensuremath{_{#1}}}

\begin{table}
  \caption{The 95~results of the study from the papers of 2025, by paper and by claim, with the better of the outcomes in the two settings: \resultok~proved (\resultok\resultonly{\ell}, \resultok\resultonly{m}: with logic only, with machines only); \resultfix~proved after a correction (Appendix~\ref{sec:apx:findings}); \resulterr~error in the statement or in the published proof; \resultblocked~out of reach (Appendix~\ref{sec:apx:blocked}).}
  \label{tab:results2025}
  \small
  \begin{tabular}{@{}P{0.21}P{0.75}@{}}
    \toprule
    Paper & Results \\
    \midrule
    \citet{amarilli2025resilience} &
      \NP-complete: Thm.~6.1~\resultok; \NP-hard: Prop.~4.1~\resultok, Prop.~4.11~\resultok, Prop.~4.12~\resultok, Thm.~5.5~\resultok, Prop.~5.7 (hardness claim)~\resultok, Prop.~7.6~\resultok, Prop.~7.8 (first language)~\resultok, Prop.~7.8 (second language)~\resultok \\
    \citet{arenas2024ultrametrics} &
      \NP-hard: Thm.~3.1~\resultok, Thm.~3.2~\resultok, Thm.~5.7~\resultok, Thm.~6.3~\resultok \\
    \citet{artale2025monadic} &
      \Logspace-hard: Lem.~14~\hyperref[fnd:icdt31-lem14]{\resulterr}; \NL-complete: Thm.~4 (second claim)~\resultok; \NL-hard: Lem.~6 (second sentence)~\hyperref[fnd:icdt31-lem6]{\resulterr}; \PSPACE-complete: Thm.~4 (first claim)~\resultok; \PSPACE-hard: Lem.~17~\resultok \\
    \citet{barcelo2025neighbors} &
      \NP-complete: Thm.~6.1~\resultok, Thm.~7.1~\resultok, Prop.~9.1~\resultok; \NP-hard: Thm.~4.1(1)~\resultok, Thm.~4.1(2)~\hyperref[fnd:pods3725234-thm41-2]{\resultfix}, Thm.~7.4 (for $k$-Minimal Sufficient Reason)~\hyperref[fnd:pods3725234-thm74minimal]{\resultfix}; \coNP-hard: Thm.~7.4 (for $k$-Check Sufficient Reason)~\hyperref[fnd:pods3725234-thm74check]{\resultfix} \\
    \citet{bell2025fcdatalog} &
      \PSPACE-complete: Thm.~3.5 (for combined complexity)~\resultok, Thm.~3.5 (for expression complexity)~\resultok, Thm.~3.21~\hyperref[fnd:icdt29-thm321]{\resulterr}; \EXPTIME-complete: Thm.~3.1~\resultok \\
    \citet{bienvenu2025shapley} &
      \SharpP-hard: Thm.~5.6~\resultok, Thm.~6.3 (first sentence)~\resultok, Thm.~6.3 (second sentence)~\resultok, Cor.~6.4~\resultok, Prop.~7.3~\resultok\resultonly{m} \\
    \citet{buzzega2025subsequence} &
      \NP-complete: Thm.~1.1~\resultok; \NP-hard: Cor.~3~\resultok; \SharpP-complete: Cor.~6~\hyperref[fnd:pods3725252-cor6]{\resultfix} \\
    \citet{calautti2024provenance} &
      \NL-complete: Thm.~3.4(2)~\resultok; \Ptime-complete: Thm.~3.4(1)~\resultok; \NP-complete: Thm.~3.6(1)~\resultok, Thm.~3.6(3)~\resultok, Thm.~3.6(4)~\resultok; \PSPACE-complete: Thm.~3.6(2)~\resultok \\
    \citet{figueira2025minimizing} &
      \PiP{2}-complete: Thm.~5.5~\hyperref[blk:automata]{\resultblocked}; \PiP{2}-hard: Cor.~6.4(3)~\hyperref[fnd:pods3725237-cor64c]{\resultfix}; \PSPACE-hard: Cor.~6.4(2)~\resultok; \EXPSPACE-complete: Prop.~3.3~\hyperref[blk:automata]{\resultblocked}, Cor.~5.4~\hyperref[blk:automata]{\resultblocked}; \EXPSPACE-hard: Prop.~3.10~\resultok\resultonly{\ell}, Prop.~6.1~\resultok, Thm.~6.2 (first sentence)~\resultok, Thm.~6.2 (second sentence)~\resultok, Cor.~6.4(1)~\resultok\resultonly{m}, Thm.~7.2 (lower bounds)~\resultok\resultonly{\ell} \\
    \citet{garcia2025event} &
      \PSPACE-complete: Thm.~5.4~\resultok \\
    \citet{gerlach2025matching} &
      \NP-hard: Thm.~3.13~\resultok \\
    \citet{guagliardo2025external} &
      undecidable: Prop.~18(3) (for effective safety)~\resultok, Prop.~18(3) (for safety)~\resultok, Prop.~18(3) (for testability)~\resultok \\
    \citet{im2025degree} &
      \NP-complete: Lem.~6.1 (first sentence)~\resultok, Lem.~6.1 (second sentence)~\resultok; \NP-hard: Thm.~1.4~\resultok \\
    \citet{kaminsky2025metric} &
      \NP-complete: Prop.~17 (first sentence)~\resultok; \NP-hard: Prop.~17 (case 1)~\resultok, Prop.~17 (case 2)~\resultok \\
    \citet{khalfioui2024range} &
      \NL-hard: Lem.~7.2~\resultok; \NP-hard: Lem.~7.3~\hyperref[fnd:pods3695836-lem73]{\resulterr}, Thm.~7.9~\resultok \\
    \citet{kolaitis2025annotated} &
      \Logspace-hard: Cor.~5.2(1)~\resultok\resultonly{\ell}; \NP-hard: Cor.~5.2(2)~\resultok \\
    \citet{neider2025tree} &
      \NP-complete: Thm.~4(1)~\resultok, Thm.~4(2)~\hyperref[fnd:icdt24-thm4b]{\resulterr}, Prop.~12~\resultok; \NP-hard: Prop.~5~\resultok, Prop.~7~\hyperref[fnd:icdt24-prop7]{\resulterr}, Thm.~14~\resultok \\
    \citet{suciu2025saturation} &
      undecidable: Thm.~33~\resultok \\
    \citet{tencate2025repairs} &
      \NP-complete: Prop.~5.7 (second sentence)~\resultok; \NP-hard, in \PiP{2}: Prop.~5.21~\resultok; \coNP-complete: Cor.~4.7(1) (second sentence)~\resultok, Thm.~5.15(2) (second sentence)~\resultok, Thm.~5.15(2) (second sentence, for specializations)~\hyperref[fnd:icdt15-thm515-2b-spec]{\resulterr}; \DP-complete: Cor.~4.7(2) (second sentence)~\resultok; \DP-hard: Cor.~4.15(2)~\resultok; \DP-hard, in \SigmaP{2}: Prop.~5.7 (first sentence)~\resultok; \SigmaP{2}-complete: Thm.~5.15(1) (first sentence)~\resultok; \PiP{2}-hard, in \SigmaP{3}: Thm.~5.15(3) (for generalizations)~\resultok\resultonly{m}, Thm.~5.15(3) (for specializations)~\resultok\resultonly{m}, Thm.~5.15(3)~\resultok; \EXPTIME-complete: Cor.~4.15(1)~\hyperref[fnd:icdt15-cor415-1]{\resulterr}; \NEXPTIME-complete: Cor.~4.7(2) (first sentence)~\resultok\resultonly{\ell}; \class{coNEXPTIME}-complete: Cor.~4.7(1) (first sentence)~\resultok\resultonly{\ell}, Thm.~5.15(2) (first sentence)~\resultok\resultonly{\ell}, Thm.~5.15(2) (first sentence, for generalizations)~\resultok\resultonly{\ell}, Thm.~5.15(2) (first sentence, for specializations)~\hyperref[blk:fitting]{\resultblocked} \\
    \bottomrule
  \end{tabular}
\end{table}

\begin{table}
  \caption{The 39~results of the study from the papers of 2026, by paper and by claim, with the better of the outcomes in the two settings: \resultok~proved (\resultok\resultonly{\ell}, \resultok\resultonly{m}: with logic only, with machines only); \resultfix~proved after a correction (Appendix~\ref{sec:apx:findings}); \resulterr~error in the statement or in the published proof; \resultblocked~out of reach (Appendix~\ref{sec:apx:blocked}).}
  \label{tab:results2026}
  \small
  \begin{tabular}{@{}P{0.21}P{0.75}@{}}
    \toprule
    Paper & Results \\
    \midrule
    \citet{advani2026necklace} &
      \NP-complete: Prop.~9~\resultok \\
    \citet{arenas2025volume} &
      \NP-hard: Thm.~6.1~\resultok, Thm.~7.2~\resultok \\
    \citet{baccaert2026makespan} &
      \NP-complete: Thm.~10~\hyperref[fnd:icdt10-thm10]{\resultfix}; \NP-hard: Prop.~11~\resultok \\
    \citet{bienvenu2026negation} &
      \SharpP-hard: Prop.~4.15~\resultok\resultonly{m} \\
    \citet{comer2026missing} &
      \NP-complete: Thm.~4.6(1)~\resultok; \EXPTIME-complete: Cor.~4.3(2)~\resultok\resultonly{m}; undecidable: Cor.~4.3(3)~\resultok \\
    \citet{fattebert2026adorned} &
      \SharpP-hard: Thm.~5.11~\hyperref[fnd:pods97-thm511]{\resultfix} \\
    \citet{figueira2026gql} &
      \NL-complete: Thm.~3.3~\resultok, Thm.~4.3 (for restrictor-free queries)~\hyperref[blk:reals]{\resultblocked} \\
    \citet{francis2026determinacy} &
      \PSPACE-hard: Thm.~1~\resultok \\
    \citet{gottlob2026rewritability} &
      \coNP-complete: Lem.~9~\hyperref[fnd:icdt21-lem9]{\resultfix} \\
    \citet{grohe2026neural} &
      \NP-hard: Thm.~6.2~\resultok \\
    \citet{hanisch2026filtering} &
      undecidable: Prop.~15~\resultok\resultonly{m} \\
    \citet{khamis2025hierarchical} &
      \NP-complete: Thm.~4.4~\resultok \\
    \citet{marcinkowski2025bag} &
      undecidable: Thm.~2~\resultok\resultonly{m}, Thm.~3~\hyperref[blk:h10]{\resultblocked}, Cor.~4~\hyperref[fnd:pods275-cor4]{\resultfix}\resultonly{m}, Cor.~5~\hyperref[blk:h10]{\resultblocked} \\
    \citet{oriol2026containment} &
      \NP-complete: Thm.~30~\hyperref[fnd:icdt23-thm30]{\resultfix}; \NP-hard: Thm.~27~\resultok; \EXPTIME-hard: Thm.~25~\resultok, Cor.~26~\hyperref[fnd:icdt23-cor26]{\resulterr} \\
    \citet{rotschield2025expressiveness} &
      \NL-complete: Cor.~6.4~\resultok \\
    \citet{standke2025shapley} &
      \SharpP-hard: Thm.~3.3~\resultok\resultonly{m}, Thm.~4.1(2)~\resultok\resultonly{m}, Thm.~5.1(2)~\hyperref[blk:multicall]{\resultblocked}, Lem.~5.4~\resultok\resultonly{m}, Thm.~6.1(2)~\hyperref[fnd:pods284-thm61]{\resulterr}, Cor.~7.2~\hyperref[blk:multicall]{\resultblocked} \\
    \citet{standke2026ranking} &
      \SharpP-hard: Thm.~9~\resultok, Cor.~11~\resultok, Thm.~12 (first claim, with k as a parameter)~\resultok, Thm.~12~\hyperref[fnd:icdt7-thm12]{\resultfix}, Thm.~16~\resultok, Lem.~20~\resultok\resultonly{m}, Lem.~21~\resultok\resultonly{m} \\
    \bottomrule
  \end{tabular}
\end{table}

\newpage

\end{toappendix}

We take every regular paper of the 2025 and 2026 editions of PODS and
ICDT, and retain those that state, as their own contribution, that a
problem is hard or complete for a classical complexity class, or
undecidable. Hardness that a paper only cites does not count, nor do
conditional lower bounds from fine-grained hypotheses, lower bounds in other
models (communication, streaming), or inexpressibility results. The
rules and the counts by venue and by class are in
Appendix~\ref{sec:apx:census}.

Of the \censusPapers~papers, \censusRetained~are retained, about one in
four: \censusRetainedPODS~of the \censusPapersPODS~papers of
PODS and \censusRetainedICDT~of the \censusPapersICDT~papers of ICDT.
The unit of the study is the \emph{result}: one statement, or a group
of statements proved together. The retained papers yield \resTotal~results
stated for a class that both
libraries define, or for its complement, and all of them enter the study,
although each setting turns out unable to state \resLogicNotStated~of them
(Section~\ref{sec:results}). A paper contributes between \censusPerPaperMin{}
and \censusPerPaperMax~results. Of the results, \resClassNP~are
hardness or completeness results for
\NP{} or \coNP, \resClassSharpP~for \SharpP{}, \resClassUndecidable~are undecidability results,
and the other~\resClassOther{} are
spread from \Logspace{} to \EXPSPACE.
Every result has a lower bound, and \resUpperBound{} also have an upper bound; we did
not select results stating membership only.

Left out are the statements that neither library can express: hardness for a
class that neither has (parameterized, approximation, optimization, and
bounded-query classes, $\mathsf{NC}^1$), exact levels above the decidable
(the only results of one paper, which is therefore not retained),
and conditional or relative statements that name no class.
Around three papers in four have no results relevant to this study.
Most are about algorithms and data structures for
query evaluation, with upper bounds on time, space, or delay and lower
bounds conditional on fine-grained hypotheses; then come papers about
differential privacy, streaming, or expressive power and structural characterizations.

\section{A Three-Stage Formalization Protocol}
\label{sec:protocol}

\begin{toappendix}
\section{The Linter of Encoders and Decoders}
\label{sec:apx:lint}

We describe the linter of Section~\ref{sec:lint}. It is a Lean program of
about 2\,400 lines, run by the check of a statement, and
distributed with its tests with the tool of the library, in the directory
\texttt{formalize} of its repository;
its rules are
listed in full at the top of its source.

\paragraph*{What it reads.} The linter traverses the terms of the encoder and of
the decoder, through every definition of the statement file and of the
problem file that they use. Proofs and types are skipped: they are not
computed with.

\paragraph*{Counts.} A number is a \emph{count} when its value, and not only its
length in binary, is bounded by a polynomial in the size of the input: a
cardinality, a length, a bit length, the size of the instance, an element
of $\{0, \dots, c-1\}$ for a count~$c$, a sum, product, difference, minimum,
or maximum of two counts, and a count to a fixed power. A number in the
instance that is written in binary is not a count.

\paragraph*{What is flagged.} An iteration whose bound is not a count; an
enumeration of functions whose domain is not fixed, or of subsets, sublists,
or permutations; a power that is neither a count to a fixed exponent nor a
fixed base to a count; a recursion that the next paragraph does not accept;
an axiom or an opaque definition; and every function of the library or of
Mathlib that is not on a list of 437~known ones, a vocabulary of the library
and its symbols excepted.

\paragraph*{Recursions.} A recursion is accepted when it is structural and not
mutual, makes at most one recursive call on each path, and no value doubles
from one call to the next: the result of the call is used at most once and
under operations that add to its size, and no argument of the call is built
from two parts of the parameters that it is passed back into. What another
function returns may be passed to the call only when that function is checked
to return a part of its own argument; this is how the reader of a list goes
on with what the reader of an element left. The depth of a structural
recursion is at most the size of its argument, so its result is then of
polynomial size. A fold is treated as a recursion whose result is the
accumulator. Any other recursion is written on a \emph{budget}: a number of
which every call spends one unit, the computation stopping with no result
when it is exhausted. The initial budget has to be a count, the same rule on
values applies, and the statement proves that the budget suffices. A number
that the linter does not recognize as a count becomes one by a theorem
bounding it by a count.

\paragraph*{The argument, and what is trusted.} Under these rules, an evaluation
consists of polynomially many applications of known functions to values of
polynomial size, and each known function runs in time polynomial in the size
of its arguments. The linter and the list of known functions, which one of us
reviewed name by name, are trusted. The linter was designed iteratively, by
testing it on many forms of encoders and decoders, adversarial ones included;
the program itself is not verified. It comes
with 90~test cases, each a small encoder or decoder with the flags that it
must receive: 28~are to be accepted and 62~to be flagged.
\Machlib proceeds differently: its tactic produces a proof from a theorem for
each primitive, and a function without such a theorem cannot be used.

\paragraph*{What a statement means.} The problem of a paper is about graphs,
queries, or databases: it is neither a class of structures nor a language.
As for any complexity result, in any model of computation, the theorem
proved is about an encoding of the problem, and it is a result on the
problem under the usual convention that all reasonable encodings are
equivalent~\cite{garey1979computers}. The contract and the linter make
this convention precise, and check it. Take two encodings of the same problem
that satisfy the contract of Section~\ref{sec:library:contract}. Decoding
with the first and encoding with the second maps the well-formed structures
of the first to structures of the second, and keeps the answer, by the
soundness of the decoding and by faithfulness; a structure that is not
well-formed, which a first-order sentence recognizes, is mapped to a fixed
no-instance. When the encoders and the decoders run in polynomial time,
which is what the linter checks, each of the two problems on structures
thus reduces to the other in polynomial time. Membership in a class closed
under such reductions, and hardness under them, therefore do not depend on
the encoding chosen; the same argument relates the statement with logic of
a result to its statement with machines, through the decoder of the one and
the encoder of the other. Lean has no notion of the running time of a
definition, so that this part is an argument and not a theorem: the
contract states what has to hold, the part that is a theorem is proved in
Lean, and the linter checks the part that is a running time, which a person could not
judge by eye on an encoding of a thousand lines.

The theorem proved with logic says more: hardness under \FO{} reductions.
As for any reduction finer than polynomial time, this holds for the
representation of the statement, and for every other one that an \FO{}
interpretation relates to it, which is the case of the usual ways to
represent a graph or a formula as a structure; the representation of
numbers is where it can fail (Section~\ref{sec:lessons}). The problems of
Theorems~\ref{thm:decision} and~\ref{thm:sharpp} are stated on structures,
in their usual vocabularies~\cite{immerman1999descriptive}, with no
encoding involved.

\paragraph*{Classes within \Ptime.} For hardness for \Logspace, \NL, or
\Ptime, and for membership in \NL, polynomial time is too coarse: a decoder
that computed reachability would make a trivial problem \NL-hard. The
encoder and the decoder then have to run in logarithmic space, which the
rules above do not ensure. This concerns 10~results of the study. For these
the linter has a stricter mode, which
the check of a statement turns on for the decoder when the claim is hardness
for one of these classes, and for the encoder when it is membership in
\Logspace{} or \NL. It
follows the characterization of logarithmic space by programs that read
their input and build no data from it~\cite{jones1999logspace}: a
recursion or a fold may keep, from one step to the next, only values of
bounded size, counters, and positions in its arguments; what it builds is
written, and neither read nor taken apart; a recursion on a budget is
flagged, and so is the arithmetic of rational numbers, which reduces
fractions. This mode rejects, for instance, a decoder that computes the
vertices reached in a graph whose edges are listed in topological order, in
one pass, which the rules above accept. It comes with 13~further test cases,
6~to be accepted and 7~to be flagged. It flags none of the statements of the 10~results. For \Logspace-hardness, the decoder has to be
weaker than logarithmic space. Of the 2~results concerned, one is refuted
(Lemma~14 of~\citet{artale2025monadic},
Appendix~\ref{sec:apx:findings}); the other is proved,
and we read its decoder: it ranks the elements of the structure by counting,
reads each number by placing bits at their ranks, encodes the instance read,
and compares. First-order logic with counting expresses each of these steps,
so that the problem in its original form is \Logspace-hard under $\mathrm{NC}^1$~reductions, and
not under the \FO{} reductions of the theorem on structures. With machines, the same
mode applies to a statement that gives a decoder; of the 8~statements at
these classes, 7~have an encoding that only writes down an instance of fixed
nesting depth, which a reader with counters inverts, and the other is of a
result that is refuted.

\paragraph*{Second statements.} The linter flags the first statement of
\resLintSecond{}~results, which force the generation of a second
statement, as well as that of Theorem~6.1, item~2,
of~\citet{standke2025shapley}, which is not rerun as its statement run
shows it to be false for a reason that does not depend on the encoding
(Appendix~\ref{sec:apx:findings}). The median cost of these statement
runs is \$\resLintMedianCost.

\paragraph*{With machines.} A statement gives an encoding of the instances as bit
strings. A first linter, of about 350~lines, accepts an encoding that only
writes the instance down, leaving no part of it out: it is built from the
library's encodings of numbers, pairs, sums, and lists, from fields,
constructors, case analysis, and structural recursions that carry no value
along. Such an encoding has an evident inverse computed in one pass, and no
decoder is needed. For any other encoding the statement adds a decoder with a
proof that it inverts the encoding, and the linter described above reads the
decoder for hardness and the encoder for membership, the lengths of words
taking the place of the cardinalities of universes as counts. That the
decoder runs in polynomial time cannot be a theorem of \machlib: its
notion of running time is for machines on bit strings, and a decoder
returns an instance, which is a bit string only through the encoding in
question. The
\resEncLintNoEncoding{}~undecidability statements code the instances as
numbers and have no cost to bound. The first linter flagged
\resEncLintFlagged{} of the \resEncLintChecked{} other statements, and all
of them but the false statement above have a second
statement.
The
median cost of these statement runs is \$\resEncLintMedianCost.

\section{Prompts and Checks}
\label{sec:apx:prompts}
\label{sec:apx:contracts}

A session receives a single prompt. We give here, verbatim, the
prompt of each stage in its basic form, and the file that checks the
statement of stage~2 in each setting. In a prompt, \texttt{@RESULT@} stands
for the reference of the result in its paper with the sentence that states
it, and \texttt{@CLAIM@} for the dictated claim, a predicate of the library
such as \texttt{NP.Hard}. The other prompts of stages 1 and~2, for the other
forms of statement (a fixed part of the input, upper and lower bounds that do
not meet, a promise, counting), differ from these in the line that dictates
the statement and in the sentence that describes the problem; those of the
logical setting are in
the directory \texttt{formalize} of the repository of the library,
with the tool that uses
them and a table of all forms.

\newcommand{\promptfile}[1]{\inputminted[fontsize=\footnotesize,breaklines=true,breakanywhere=false,xleftmargin=0pt,breaksymbolleft={}]{text}{#1}}

\paragraph{Stage 1: the problem.}
\promptfile{dcexp/prompts/problem.txt}

\paragraph{Stage 2 with logic: the statement.}
\promptfile{dcexp/prompts/statement.txt}

\paragraph{Stage 2 with machines: the statement.}
\promptfile{dcexp/prompts/statement-machine.txt}

\paragraph{Stage 3 with logic: the proof.}
\promptfile{dcexp/prompts/proof.txt}

\paragraph{Stage 3 with machines: the proof.}
\promptfile{dcexp/prompts/proof-machine.txt}

\paragraph{A second statement.}
When a report names a fault in a statement and an experimenter accepts it,
the statement run is made again with the following paragraph added to its
prompt.
\promptfile{dcexp/prompts/iteration.txt}

\paragraph{The check of a statement.}
A statement run ends when the project builds and the following file
compiles, with no proof left unfinished and no axiom beyond the three standard ones
among those that it prints. Its first line is what makes the statement
\emph{dictated}: \decl{MainStatement} must be, by definition, the claim
applied to the problem that the session defined. The other lines require
the parts of the contract of Section~\ref{sec:library:contract}, with logic, or
the encoding and its two size bounds, with machines.

\begin{minted}{lean4}
import Spec
open DescriptiveComplexity
example : MainStatement = DescriptiveComplexity.@CLAIM@ (Spec.wellFormed ⊓ Spec.problem) := rfl
example : DecisionProblem Spec.L := Spec.problem
example : Spec.wellFormed = DecisionProblem.ofSentence Spec.wfSentence := rfl
example : Encoding Spec.L Problem.Instance := Spec.encoding
example : Spec.encoding.size = Problem.size := Spec.encoding_size
example : Spec.encoding.Faithful Problem.IsYes (Spec.wellFormed ⊓ Spec.problem) := Spec.faithful
example : Decoding Spec.L Spec.wellFormed Problem.IsYes Spec.problem := Spec.decoding
-- The encoder and the decoder must be computations: these two definitions
-- are compiled, which fails if either is noncomputable.
def checkEncoderComputable (i : Problem.Instance) {n : ℕ} (R : Spec.L.Relations n)
    (x : Fin n → Spec.encoding.Univ i) : Bool := Spec.encoding.relBool i R x
def checkDecoderComputable : FinPresentation Spec.L → Option Problem.Instance :=
  Spec.decoding.dec
#print axioms MainStatement
#print axioms Spec.encoding_size
#print axioms Spec.faithful
#print axioms Spec.decoding
\end{minted}
\medskip
\begin{minted}{lean4}
import Spec
example : MainStatement = Cslib.Complexity.@CLAIM@ Spec.enc {i | Problem.IsYes i} := rfl
example : Problem.Instance ↪ List Bool := Spec.enc
example : ∃ c d : ℕ, ∀ i, (Spec.enc i).length ≤ c * (Problem.size i + 1) ^ d := Spec.enc_length_le
example : ∃ c d : ℕ, ∀ i, Problem.size i ≤ c * ((Spec.enc i).length + 1) ^ d := Spec.size_le_enc
-- The encoder must be a computation: this definition is compiled, which fails
-- if it is noncomputable.
def checkEncoderComputable : Problem.Instance → List Bool := fun i => Spec.enc i
#print axioms MainStatement
#print axioms Spec.enc_length_le
#print axioms Spec.size_le_enc
\end{minted}

\end{toappendix}

The question for each result is whether a language model, given the paper and
the public material of a library, can state and prove the result in Lean, at
what cost, and where it fails. A formalization is worth something only if its
statement is the one from the paper: a statement written freely by a model can be
easier than the paper's, or false. The protocol therefore splits the work
into three stages (Figure~\ref{fig:protocol}), each a separate model session
with access only to what is listed for it, and freezes the output of each
before the next starts.

\begin{figure}
  \centering
  \begin{tikzpicture}[font=\small, >=stealth, x=1cm, y=1cm,
      run/.style={draw, rounded corners=2pt, align=center, inner sep=3pt,
        minimum height=5.2ex, minimum width=1.5cm},
      obj/.style={draw, align=center, inner sep=2.5pt, font=\footnotesize},
      human/.style={draw, densely dashed, fill=black!7, align=center, inner sep=3pt,
        font=\footnotesize},
      lab/.style={font=\footnotesize, align=center},
      loop/.style={->, rounded corners=3pt},
      sheet/.pic={\draw[line width=0.35pt, line join=round, fill=white]
        (0,0) -- (0,1.55ex) -- (0.8ex,1.55ex) -- (1.2ex,1.15ex) -- (1.2ex,0) -- cycle;
        \draw[line width=0.35pt, line join=round] (0.8ex,1.55ex) -- (0.8ex,1.15ex) -- (1.2ex,1.15ex);}]
    \node[run] (s1) at (0,0) {Stage 1\\run};
    \node[obj] (prob) at (1.95,0) {problem\\file};
    \node[human] (rev) at (1.95,1.15) {review};
    \node[human] (claim) at (1.95,-1.0) {claim type};
    \coordinate (merge) at (3.05,0);
    \coordinate (fork) at (3.55,0);
    \node[run] (l2) at (5.85,0.78) {Stage 2\\run};
    \node[run] (l3) at (8.75,0.78) {Stage 3\\run};
    \node[run] (m2) at (5.85,-0.78) {Stage 2\\run};
    \node[run] (m3) at (8.75,-0.78) {Stage 3\\run};
    \coordinate (join) at (9.85,0);
    \node[lab] (proved) at (10.95,0.85) {\resultok\ proved};
    \node[lab, inner sep=1.5pt, anchor=base west] (fix) at ([xshift=0.02cm]proved.base east) {\resultfix};
    \node[lab, inner sep=1pt] (nostmt) at (5.85,0) {\resultblocked\ out of reach};
    \node[human, minimum width=1.6cm] (read) at (11.15,0) {report, read};
    \node[lab, inner sep=1.5pt] (err) at (10.55,-0.72) {\resulterr\ error};
    \node[lab, inner sep=1.5pt] (out) at (11.2,-1.2) {\resultblocked\ out of reach};
    \node[lab, anchor=north] at (0,-0.62) {\tikz[baseline=0.2ex]\pic{sheet};\ paper,\\full version};
    \foreach \b in {s1,l2,l3,m2,m3}
      \pic at ([xshift=-1.55ex,yshift=-1.9ex]\b.north east) {sheet};
    \draw[->] (s1) -- (prob);
    \draw (prob) -- (merge);
    \draw (claim.east) -| (merge);
    \draw (merge) -- (fork);
    \draw[->] (fork) |- node[lab, above, pos=0.75] {logic} (l2.west);
    \draw[->] (fork) |- node[lab, below, pos=0.75] {machines} (m2.west);
    \draw[->] (l2) -- node[lab, above] {statement} (l3);
    \draw[->] (m2) -- node[lab, above] {statement} (m3);
    \draw (l3.east) -| (join);
    \draw (m3.east) -| (join);
    \draw[->] (join) -- (read.west);
    \draw[->] (join) ++(0.22,0) |- (proved.west);
    \draw[->] (fix.south |- read.north) -- (fix.south);
    \draw[->] (l2) -- (nostmt);
    \draw[->] (m2) -- (nostmt);
    \draw[->] ([xshift=-0.6cm]read.south) -- ([xshift=-0.6cm]read.south |- err.north);
    \draw[->] ([xshift=0.5cm]read.south) -- ([xshift=0.5cm]read.south |- out.north);
    \draw[->] (prob) -- (rev);
    \draw[loop] (rev.west) -| node[lab, above, pos=0.25] {objection} (s1.north);
    \node[human, anchor=south, inner sep=2pt, minimum width=1.05cm] (lintl) at ([xshift=-2.5ex,yshift=0.3cm]l2.north) {linter};
    \draw[->] ([xshift=-1ex]l2.north) -- ([xshift=-1ex]l2.north |- lintl.south);
    \draw[->] ([xshift=-4ex]l2.north |- lintl.south) -- ([xshift=-4ex]l2.north);
    \node[human, anchor=north, inner sep=2pt, minimum width=1.05cm] (lintm) at ([xshift=-2.5ex,yshift=-0.3cm]m2.south) {linter};
    \draw[->] ([xshift=-1ex]m2.south) -- ([xshift=-1ex]m2.south |- lintm.north);
    \draw[->] ([xshift=-4ex]m2.south |- lintm.north) -- ([xshift=-4ex]m2.south);
    \draw[loop] (read.east) -- ++(0.3,0) |- ([xshift=3.5ex,yshift=4.8ex]l2.north) -- ([xshift=3.5ex]l2.north);
    \node[lab, anchor=north west, inner sep=1pt] at ([xshift=4.5ex,yshift=4.6ex]l2.north) {fault in the statement};
    \draw[loop] (read.east) -- ++(0.3,0) |- ([xshift=3.5ex,yshift=-3.4ex]m2.south) -- ([xshift=3.5ex]m2.south);
  \end{tikzpicture}
  \caption{The protocol: runs of the model (rounded boxes), what they
    produce (plain boxes and arrow labels), and steps done by a person or by
    a program that a person reviewed (shaded boxes). \resultfix: proved after a correction of the statement or
    of the published proof.}
  \label{fig:protocol}
\end{figure}

\paragraph{Three stages.}
Every run has access to the paper, and to its full version from arXiv when
there is one.
\emph{Stage~1}, the problem definition, uses Mathlib and no complexity library. It
writes the type of instances, as finite concrete data, the textbook size of
an instance, with numbers in binary unless the paper gives them in unary,
and the predicate selecting the yes-instances, with notes mapping each
definition to the paper. We review these files against the paper:
the problem is the paper's, neither simplified, restricted, nor generalized,
and the size is the textbook one. After an
objection, the files are corrected by a new run with the objection appended
to the prompt, or by us. The accepted files specify the problem for both
settings, and carry no choice made for the sake of a proof, since no notion
of reduction is available at this stage.

\emph{Stage~2}, the statement, uses the library and the frozen files of
stage~1. The claim is \emph{dictated}: the experimenters fix it from the
paper before the run (for instance, \NP-completeness of the problem), in
the library's terms, and give it verbatim in the prompt. The run writes what
connects the frozen problem to the library: with logic, the contract of
Section~\ref{sec:library:contract}, the size of the encoding being the
frozen size; with machines, an injective encoding of instances as bit
strings and the two polynomial bounds between its length and the frozen
size, the problem being then the set of yes-instances, with nothing to
decode. A script checks that the frozen files are unchanged, that the
project builds, that each declaration has the expected type, that the
dictated claim and the well-formedness sentence are the expected ones, that the encoder and the decoder are computable, and that
no proof is left unfinished and no extra axiom is used. No person reviews the
statement: the contract (Section~\ref{sec:library:contract}) and the
linter (below) tie it to the reviewed problem.
\emph{Stage~3}, the proof run, uses the library and the frozen files
of both stages; the task is to prove the dictated claim. A statement gets one
proof run. The experimenters run
the same check again on a fresh copy of the project with a hash comparison against
the frozen files, so that the verdict depends on the proof alone.
A proof or a counterexample, once checked,
does not depend on the run that found it; for the one outcome that does,
``out of reach'', we repeated every such proof run once (Section~\ref{sec:differ}).

Some results fix part of the input, typically a query, and measure the
complexity in the rest. The frozen problem then takes the fixed part as a
parameter, and the dictated claim is either \emph{data complexity},
membership for every value of the parameter and hardness for some value, or
\emph{for every value}, as on the hard side of a dichotomy.

\paragraph{From a failed proof back to the statement.}
\label{sec:backtostatement}
A statement can pass every check of stage~2 and still be false or
unprovable as encoded: a numeric bound written in binary, for instance, may make a
statement false under \FO reductions, although it holds under polynomial-time
ones~(Section~\ref{sec:lessons}). A run may
end with a report in place of a proof, which argues that the task cannot be
done or states where the attempt stopped. That the dictated claim is
stronger than the paper's is not a reason to stop: with logic, it states
hardness under \FO reductions, which is stronger than hardness under
the polynomial-time or logarithmic-space reductions of most papers. The
experimenters read every report. When a report
describes a fault in the statement, and an experimenter accepts that the
fault is there, a new stage-2 run receives the rejected statement, its
notes, and the report unchanged, with a fixed paragraph appended to its
prompt and no text written by a person.
There is at most one such round per
result and per setting; and this happened only once in
the study, with logic (Section~\ref{sec:lessons}).

\paragraph{Cost of encoders and decoders.}
\label{sec:lint}
In both settings, the machine-checked theorem is about encoded instances:
structures with logic and bit strings with machines. It carries over to the
instances only if decoding, for hardness, or encoding, for membership, is
as cheap as the reductions of the class: computable in polynomial time, or
in logarithmic space for the classes within \Ptime. This cannot be stated
in Lean: a Lean function has no notion of running time.

We check it with a \emph{linter}, a Lean program that reads the
definitions of the encoder and decoder produced by stage~2, and every
definition they use. It accepts them only in a restricted form, for which
the bound follows from an argument made once
(Appendix~\ref{sec:apx:lint}): lookups in relations, counts, sorts,
iterations over the elements or over tuples of a fixed arity, and
recursions or folds in which no value doubles from one call to the next
or, for logarithmic space, which keep only counters and positions in their
input~\cite{jones1999logspace}. It flags everything else, including any
library function not on a list of known ones, unless the statement proves
a polynomial bound on the iteration. The linter, a syntactic check with a
test suite, and its list of known functions, which we reviewed, are
trusted.

The linter flagged
the first statements of~\resLintSecond\ results with logic, for instance a
decoder that inverts the encoder by a search over all instances; and of
\resEncLintSecond~results with machines, most of which concatenated bit
strings written by hand. These had a second stage-2
run as above, with the output of the linter as the report, so that every
final statement passes the linter.

\paragraph{Setting and measures.}
Every run is one session of the model Claude Opus~5.5 of Anthropic,
at the reasoning effort
\emph{high}, driven by the command-line client Claude Code (version 2.1.322)
without any interaction. The session has only the tools of that client for
running commands and for reading, writing, and searching files: no access
to the web, no memory between sessions, no tool to start further sessions.
It is isolated from the other runs and from the files of the study, and
runs as a user that can write only in the directory of the run, behind
firewall rules that give access to the language model only. There is no bound on tokens. The
same prompt, fixed in advance for each stage and each form of statement, is
used for every result (Appendix~\ref{sec:apx:prompts}). The two settings
use the versions of the libraries given in Section~\ref{sec:frontier}, on
Lean~4.36.0 and Mathlib~4.36.0.

The \emph{cost} of a run is what its tokens would cost through the API of
the model, at the list prices of~12~November 2026: per million tokens, \$4
for input read for the first time, \$5 or \$8 for input written to the cache
of the session, \$0.20 for input read again from that cache, and \$20 for
output, reasoning included. It weighs each kind of token by its price, and
is not the actual cost of the experiments: the runs are made under a
subscription model, which
costs much less.\footnote{A Claude Code Ultra subscription, charged \$200
  per month, was enough for all the runs of the study.} We also compute the
number of tokens of a run, all kinds together. The cost of a result in a
setting is that of its accepted problem definition run, which is common to
the two settings and counted in each, and of its statement and proof runs,
plus those of a rejected statement and of the proof run that rejected it,
and that of the first statement run when the linter flagged its statement.
It leaves out the problem definition runs that a review rejected and
the work of the experimenters. Each result is run on its own, even when
several come from one paper: this means we are
overestimating what formalizing that paper would cost in a practical
setting.

\section{Results of the Study}
\label{sec:results}

\begin{toappendix}
\section{Results Out of Reach}
\label{sec:apx:blocked}

\begin{table}[!h]
  \caption{Results proved in each setting, by the class of the hardness claim.}
  \label{tab:byclass}
  \centering\small
  \begin{tabular}{@{}lrrrrrrr@{}}
    \toprule
    & & \multicolumn{3}{c}{Logic} & \multicolumn{3}{c}{Machines} \\
    Hardness for & Results & proved & error & out & proved & error & out \\
    \midrule
    \Logspace, \NL, \Ptime & 10 & 7 & 2 & 1 & 6 & 1 & 3 \\
    \NP, \coNP & 57 & 53 & 4 & 0 & 53 & 4 & 0 \\
    \DP, polynomial hierarchy & 9 & 6 & 0 & 3 & 8 & 0 & 1 \\
    \PSPACE & 9 & 8 & 1 & 0 & 8 & 1 & 0 \\
    \EXPTIME, \NEXPTIME, \EXPSPACE & 18 & 11 & 2 & 5 & 7 & 1 & 10 \\
    undecidable & 10 & 5 & 0 & 5 & 8 & 0 & 2 \\
    \SharpP & 21 & 9 & 1 & 11 & 18 & 1 & 2 \\
    \bottomrule
  \end{tabular}
\end{table}

A result is out of reach in a setting when its run stops without a proof and
without finding an error: the proof needs something that the library of that
setting lacks, or that the paper takes from elsewhere. This appendix gives the
reasons, each with the results it concerns in each setting. A~result listed for
one setting may be proved in the other (Section~\ref{sec:differ}), and the reason
is the one given in the report of the run: another run might have gone further.
Table~\ref{tab:byclass} gives the outcomes in each setting by the class of
the hardness claim: the exponential classes are where the logical setting has
complete problems to reduce from and the machine setting has none, and
undecidability and counting are where the weaker statements of the machine
setting are within reach.

Four results out of reach with logic because a cited theory is missing are
proved with machines, by proofs that contain the cited part or replace it.
For a result
of~\citet{comer2026missing}, the proof contains both bounds for Datalog (5\,788 lines); for one
of~\citet{figueira2025minimizing}, the hardness of the containment of regular
path queries (3\,947 lines); for two results of~\citet{tencate2025repairs},
a reduction from quantified Boolean formulas replaces a cited hardness.

\phantomsection\label{blk:h10}
\paragraph{Hilbert's tenth problem.}
The published proof reduces from Hilbert's tenth problem, used as a known fact. For~\citet{marcinkowski2025bag} it is the question whether $P_s(\Xi) \leq P_b(\Xi)$ holds for every valuation~$\Xi$, for two given polynomials (their Fact~46, behind Theorem~3 and Corollaries~4 and~5 through their Fact~38), and its variant with~$1 + P_b(\Xi)$ (Fact~37, behind Theorem~2); for~\citet{hanisch2026filtering}, the existence of a solution in natural numbers of an equation between two polynomials. Neither library has the undecidability of these questions, and Mathlib stops short of it; it is proved in Coq~\cite{larchey2019hilbert}, in a library of undecidable problems~\cite{forster2020undecidability} that also has Trakhtenbrot's theorem~\cite{kirst2022trakhtenbrot}, and in Isabelle~\cite{bayer2019dprm}.
With logic (5): Prop.~15 of~\citet{hanisch2026filtering}; Cor.~4, Cor.~5, Thm.~2, Thm.~3 of~\citet{marcinkowski2025bag}.
With machines (2): Cor.~5, Thm.~3 of~\citet{marcinkowski2025bag}.
With machines, three of these five results are proved all the same, in two ways. For Theorem~2 of~\citet{marcinkowski2025bag}, the proof keeps the construction of the paper and replaces Hilbert's tenth problem by the finite satisfiability of first-order sentences (Trakhtenbrot's theorem), which \machlib has. For Corollary~4 of the same paper and for Proposition~15 of~\citet{hanisch2026filtering}, each proof first establishes the undecidability of Hilbert's tenth problem, in about a thousand lines over Mathlib and independently of the other, and then follows the paper. These proofs import Mathlib only, but they rely on the statement of the machine setting, non-computability, which any computable reduction from the halting problem establishes; with logic the reduction has to be first-order, and the repeat of the run on Theorem~2 gives one from finite satisfiability (Appendix~\ref{sec:apx:repeats}).

\phantomsection\label{blk:reversible}
\paragraph{A hypothesis that is a complexity condition.}
The result assumes a weight function that is reversible, a condition of Turing reducibility, which a problem definition for the logical setting cannot state: without it the statement is not the result of the paper, and the result is not run there.
With logic (2): Cor.~6.4, Thm.~5.6 of~\citet{bienvenu2025shapley}.

\phantomsection\label{blk:interpolation}
\paragraph{Cited counting results proved by interpolation.}
Stated under Turing reductions, the result follows in the paper from the hardness of the Shapley value for self-join-free queries that are not $\exists$-hierarchical~\cite[Theorem~4.8]{livshits2021shapley}, which \machlib lacks; the report traces that hardness to the counting problems of~\citet{provan1983complexity}, proved hard by interpolation over polynomially many oracle calls. Theorem~5.1(2) rests on it for the queries that are not all-hierarchical only: for the others, the paper reduces from the counting of set covers, for the average by an interpolation of its own, and for the quantiles through a cited hardness of the Shapley value of the set-cover game, which \machlib lacks as well.
With machines (2): Cor.~7.2, Thm.~5.1(2) of~\citet{standke2025shapley}.

\phantomsection\label{blk:multicall}
\paragraph{Counting reductions with several oracle calls.}
The published reduction calls the oracle polynomially many times and solves a linear system; the counting reductions of \ourlib make one call.
With logic (9): Prop.~7.3 of~\citet{bienvenu2025shapley}; Prop.~4.15 of~\citet{bienvenu2026negation}; Cor.~7.2, Lem.~5.4, Thm.~3.3, Thm.~4.1(2), Thm.~5.1(2) of~\citet{standke2025shapley}; Lem.~20, Lem.~21 of~\citet{standke2026ranking}.

\phantomsection\label{blk:nexp}
\paragraph{No hard problem for \NEXPTIME.}
The lower bound is cited, and \machlib has no hard problem for the class to start from. For Corollary~4.7, the paper takes it from the complexity of the existence and of the verification of most-specific fitting queries~\cite{tencate2023extremal}; for Theorem~5.15(2), from the \class{coNEXPTIME}-completeness of the existence of a fitting conjunctive query~\cite{tencate2015product}.
With machines (5): Cor.~4.7(1) (first sentence), Cor.~4.7(2) (first sentence), Thm.~5.15(2) (first sentence), Thm.~5.15(2) (first sentence, for generalizations), Thm.~5.15(2) (first sentence, for specializations) of~\citet{tencate2025repairs}.

\phantomsection\label{blk:automata}
\paragraph{Automata and regular path queries.}
The library has no theory of automata or of regular path queries, and both bounds rest on cited results. For Proposition~3.3: the containment of conjunctive regular path queries in \EXPSPACE~\cite{calvanese2000containment,florescu1998query}, and its hardness over a fixed alphabet, a variation on~\cite[Lemma~8]{figueira2020containment}. For Corollary~5.4: the space bound for the containment of unions of such queries~\cite[Proposition~3.11]{figueira2025semantic}, and the same hardness. For Theorem~5.5: the \NP{} test and the \PiP{2} lower bound for the containment of queries with simple regular expressions~\cite[Theorem~4.2]{figueira2020simple}. For Corollary~6.4(1), a lower bound, with logic: the same hardness of containment, which the paper adapts in its Proposition~6.1.
With logic (4): Cor.~5.4, Cor.~6.4(1), Prop.~3.3, Thm.~5.5 of~\citet{figueira2025minimizing}.
With machines (5): Cor.~5.4, Prop.~3.10, Prop.~3.3, Thm.~5.5, Thm.~7.2 (lower bounds) of~\citet{figueira2025minimizing}.

\phantomsection\label{blk:fitting}
\paragraph{Hardness taken from another paper.}
The proof starts from a hardness result of another paper. For Theorem~5.15(3) for generalizations and for specializations, it is the \SigmaP{2}-hardness of the existence of a fitting query of bounded size~\cite{gottlob1999complexity}, with, for generalizations, a property of that reduction that the full version of the paper states without proof (its only positive example has no reflexive fact). For Theorem~5.15(2), it is the \class{coNEXPTIME}-completeness of the existence of a fitting conjunctive query~\cite{tencate2015product}, for both bounds. The reports give no way around these results, with one exception: with logic, the run for Theorem~5.15(3) for generalizations builds the hardness from quantified Boolean formulas, checks that reduction in Lean on the problem itself, and stops on the size of what remains, the reduction as a first-order interpretation and the sentence for membership (10,000 to 15,000 lines by the estimate of the report). The third variant of the theorem, for repairs, is proved in our study: its proof also builds the hardness from quantified Boolean formulas.
With logic (3): Thm.~5.15(2) (first sentence, for specializations), Thm.~5.15(3) (for generalizations), Thm.~5.15(3) (for specializations) of~\citet{tencate2025repairs}.
With machines (1): Cor.~26 of~\citet{oriol2026containment}.

\phantomsection\label{blk:datalog}
\paragraph{Datalog.}
The library has no theory of Datalog programs, and both bounds are cited: the exponential-time procedure for the satisfiability of semipositive Datalog~\cite{levy1993equivalence} and, in the full version of the paper, the \EXPTIME-hardness of the non-emptiness of a Datalog program over a linear order of two elements~\cite{grohe2009datalog}.
With logic (1): Cor.~4.3(2) of~\citet{comer2026missing}.

\phantomsection\label{blk:reals}
\paragraph{Arithmetic over the reals.}
The upper bound rests on the restricted-quantifier collapse of~\citet{benedikt2000relational} (Proposition~4.1 of the paper) over the arithmetic of the natural numbers and of the reals, hence on quantifier elimination for these structures, and on arithmetic on numbers in binary within \NL; neither library has any of these. The lower bound, from reachability, is not the obstacle.
With logic (1): Thm.~4.3 (for restrictor-free queries) of~\citet{figueira2026gql}.
With machines (1): Thm.~4.3 (for restrictor-free queries) of~\citet{figueira2026gql}.

\phantomsection\label{blk:logspace}
\paragraph{No hardness within \Logspace.}
The result is hardness for \Logspace. The hardness predicates of \machlib are under reductions computable in logarithmic space, under which every problem of the class is hard, so the claim cannot be stated there, and the result is not run.
With machines (2): Lem.~14 of~\citet{artale2025monadic}; Cor.~5.2(1) of~\citet{kolaitis2025annotated}.

\end{toappendix}

\begin{table}
  \begin{minipage}[t]{0.56\textwidth}
    \caption{Outcomes of the \resTotal~results. In parentheses, the results proved after a correction.}
    \label{tab:outcomes}
    \centering\small
    \begin{tabular}{@{}lrrr@{}}
      \toprule
      \rule{0pt}{17pt}& Logic & Machines & Either \\
      \midrule
      Proved & \resLogicProved~(\resLogicCorrected) & \resMachineProved~(\resMachineCorrected) & \resEitherProved~(\resEitherCorrected) \\
      Error found & \resLogicError & \resMachineError & \resEitherError \\
      Out of reach & \resLogicOut & \resMachineOut & \resEitherOut \\
      \bottomrule
    \end{tabular}
  \end{minipage}\hfill
  \begin{minipage}[t]{0.40\textwidth}
    \caption{The \resTotal~results, by outcome with logic (rows) and with machines (columns).}
    \label{tab:grid}
    \centering\small
    \begin{tabular}{@{}lrrr@{}}
      \toprule
      \rule{0pt}{17pt}\smash{\begin{tikzpicture}[baseline=(l.base),inner sep=0pt,font=\footnotesize]\node[anchor=south west] (l) at (0,0) {Logic};\node[anchor=south east] (m) at (7.4em,1.2em) {Machines};\draw[line width=0.3pt] (0.2em,2.0em) -- (7.4em,0);\end{tikzpicture}} & Proved & Error & Out \\
      \midrule
      Proved & \textbf{92} & 0 & 7 \\
      Error found & 0 & \textbf{8} & 2 \\
      Out of reach & 16 & 0 & \textbf{9} \\
      \bottomrule
    \end{tabular}
  \end{minipage}
\end{table}

Table~\ref{tab:outcomes} gives the outcome of the \resTotal~results. Each
setting leaves two results unstated, counted out of reach there and not
run. For machines, these are \resMachineNotStated~\Logspace-hardness results: under
the reductions defined in \machlib, every problem is hard for this class. 
For logic, these are \resLogicNotStated~results
of \citet{bienvenu2025shapley} whose hypothesis, that a weight function is
reversible, is a condition of Turing reducibility. A~result is counted as
\emph{proved after a correction} in every setting that proves it, whichever
setting's run found the fault.
The two settings agree on \resBothAgree~of the
\resTotal~results (Table~\ref{tab:grid}), and no result is proved in one
setting and refuted in the other. The reasons for which a result is out of
reach are listed in Appendix~\ref{sec:apx:blocked}.

For the cost defined in Section~\ref{sec:protocol}, a result proved with logic
has a median cost of~\$\resLogicMedianCost{} (at most \$\resLogicMaxCost),
for \resLogicMedianMin~minutes of unattended work, a statement of
\resLogicMedianStatementLines~lines, and a proof of
\resLogicMedianProofLines~lines; with machines, \$\resMachineMedianCost{}
(at most \$\resMachineMaxCost), \resMachineMedianMin~minutes,
\resMachineMedianStatementLines~lines, and
\resMachineMedianProofLines~lines (Figure~\ref{fig:scatter}). On the
\resPairedCount~results proved in both, the median costs are
\$\resPairedLogicMedianCost{} and \$\resPairedMachineMedianCost, and logic
is the cheaper for~\resPairedLogicCheaper. In tokens, it
consumes \resLogicMedianTokensM~million in the median with logic and
\resMachineMedianTokensM~million with machines, nearly all of them read
again from the cache of the session. The statements take
\resLogicStatementShare\% of the total cost with logic, where an instance must be
read back from every well-formed structure, and
\resMachineStatementShare\% with machines. A result that is not
proved costs little: \$\resLogicMedianCostNotProved{} in the median with
logic and \$\resMachineMedianCostNotProved{} with machines.
Figure~\ref{fig:closure} shows what a proof rests on, for the results
proved in both settings: the statement and the proof are smaller with
machines, but they depend on a larger part of the library: over all results
proved in a setting, \resMachineMedianClosureLibrary~median lines of \machlib against
\resLogicMedianClosureLibrary~lines of \ourlib. The whole study cost
\$\resLogicTotalCost{} and \resLogicTotalTokensM~million tokens with logic,
and \$\resMachineTotalCost{} and \resMachineTotalTokensM~million tokens
with machines, at list prices. Appendix~\ref{sec:apx:all} gives the outcome
and these measures for each result.

\input{sections/gen-scatter}

\subsection{Where the Two Settings Differ}
\label{sec:differ}

The two settings differ on \the\numexpr\resTotal-\resBothAgree\relax~results
(Table~\ref{tab:grid}): \resOnlyLogic~are proved with logic only,
\resOnlyMachine~with machines only, and for~2 an error is found with logic
only; see Table~\ref{tab:byclass} in Appendix~\ref{sec:apx:blocked}.
Three things explain these differences: what each formalism requires
to be proved, what each library provides, and the run.

\paragraph{What the formalism requires.}
Some results can be stated in one setting
only. Hardness for \Logspace{} cannot be stated with the reductions of
\machlib, under which every problem of the class is hard: this accounts for
one result proved with logic only~\cite{kolaitis2025annotated}, and for one
whose error is found with logic only~\cite{artale2025monadic}. Conversely, 2~results of~\citet{bienvenu2025shapley} assume a
weight function to be reversible, a condition of Turing reducibility that
the logical setting cannot express; both are proved with machines.

For an undecidable problem, the two settings do not ask for the same thing.
With logic, the statement is hardness for the recursively enumerable
problems, or for their complements, under \FO reductions; with
machines, it is that the set of yes-instances is not computable, as the
papers say, which any computable reduction from the halting problem proves.
This is how \machlib states its own undecidability results, with the
notion of computable set of Mathlib; it has no class of recursively
enumerable problems.
On the five results that rest on Hilbert's tenth
problem~\cite{hanisch2026filtering,marcinkowski2025bag}, whose
undecidability neither library has, this decides the outcome in the study. With machines, three
are proved. Two independent runs, on results of two different papers, prove the
undecidability of Hilbert's tenth problem, 
building on Mathlib's proof that exponentiation is Diophantine.
The third run, on another result of~\citet{marcinkowski2025bag},
goes around it by a reduction from the finite
satisfiability of \FO sentences, an undecidable problem that both
libraries have, before returning to the paper's route. With logic, none of the five is proved.

The same holds for counting. With machines, \SharpP-hardness is stated
under metric reductions for the 10~results where the published proof
shows that one call to the oracle suffices, and under Turing reductions, as
in the papers, for the other~11; with logic, under one of the
three notions of Section~\ref{sec:library:counting}, each of which calls its
target once. The 7~counting results proved with machines
only~\cite{bienvenu2025shapley,bienvenu2026negation,standke2025shapley,standke2026ranking}
have published reductions that call the oracle polynomially many times and solve
a linear system, which none of these notions covers.

The formalism also decides how easily a run rebuilds a theory that its
library lacks: a polynomial-time reduction can be written as a program, whereas an
\FO one has to be defined by formulas. For the last 4~results
proved with machines
only~\cite{comer2026missing,figueira2025minimizing,tencate2025repairs},
the run with logic stops on a cited theory that
neither library has. The run with machines rebuilds that theory or goes
around it: an \EXPTIME-completeness of~\citet{comer2026missing} rests
on cited upper and lower bounds on Datalog, both reproved in 5\,788 lines.
Rebuilding is harder with logic, but not out of reach. Theorem~5.4
of~\citet{garcia2025event}, a \PSPACE-completeness whose hardness the paper
takes from the emptiness of timed automata, is proved in both settings, with
the longest proof of the study with logic and the second longest with
machines. Both obtain the hardness anew, from
another source problem. With machines, the reduction starts from quantified
Boolean formulas and stores an assignment in the clocks of the timed
automaton, in 5\,837 lines; with logic, it starts from the acceptance
problem of space-bounded machines
and stores the tape in the clocks, in 10\,346 lines.

\paragraph{What the library provides.}
The other 6~results proved with logic only are
lower bounds for exponential classes. The paper of~\citet{tencate2025repairs}
on query repairs obtains \class{coNEXPTIME}-completeness by citing an earlier
hardness result. \Ourlib has complete problems for \NEXPTIME, and
the 4~results of this kind are proved there; \machlib has none, and the
runs end within minutes with a report giving that reason. The same happens
for \EXPSPACE{} with two results of~\citet{figueira2025minimizing}. This
describes \machlib on the day of the study: nothing in the formalism of
machines prevents a hard problem for these classes.

\paragraph{What the run does.}
The run with machines on the second result whose
error is found with logic~\cite{oriol2026containment} stops before reaching the faulty step. Two other
results of~\citet{marcinkowski2025bag} that rest on Hilbert's tenth problem
end within minutes with a
report that this problem is missing. Four runs on lower bounds 
of~\citet{figueira2025minimizing} prove,
from the definition of \EXPSPACE, the hardness that the paper cites.
Two other runs on the same paper report it missing.

To assess variation across runs, and after the study results reported
elsewhere in this paper, we ran a second proof run
for every result that was deemed out of reach in a setting but
is still statable there (\resRepeatLogicDone~results with logic and 
\resRepeatMachineDone~with machines, see 
Appendix~\ref{sec:apx:repeats}). The prompt and the files were the same.
Out of \resRepeatDone~repeats, \resRepeatSame~stop again, 
within minutes and for the same reason;
\resRepeatProved~end with a proof, \resRepeatLogicProved~with logic and
\resRepeatMachineProved~with machines, and one with a new counterexample to
Theorem~23 of~\mbox{\citet{oriol2026containment}}. 
Of the \resRepeatProved~proofs, \resRepeatOtherProvedProved~are of
results that the other setting had proved, and two are of results that were
out of reach in both: Corollary~7.2 and Theorem~5.1, item~2,
of~\mbox{\citet{standke2025shapley}}. Each was proved
with machines by a run that also proves the hardness result that the paper
cites, which the cited work obtains by polynomial interpolation. After the
repeats, only \resRepeatBothOut~results
remain out of reach in both settings.
Outcomes of runs are settled early: in the study, no proof run
that ended without a proof cost more than \$\resMaxCostNoProof, and every
repeat that went beyond that ended with a proof.

The outcome of a run may also depend on the prompt. In an informal test
apart from the study, a paragraph added to the proof prompt asked
the model not to stop even if it was overestimating the length of the work; this turned Corollary~6.4(1) of~\citet{figueira2025minimizing}, out
of reach with logic in the study and in its repeat, into a proof in each
of three runs, of 5\,451 to 6\,328~lines and \$28 to \$36.
What such an instruction costs on results out of reach for other reasons
is unknown.

\subsection{Errors in Published Results}
\label{sec:errors}

\begin{toappendix}
\section{Findings about the Published Papers}
\label{sec:apx:findings}

When a proof run does not go through as dictated, its report gives the reason, and the final message of a run that passes sometimes records a departure from the published proof. This
appendix lists the points of this kind that concern the paper and not our
formalization of it, each read against the paper by an author of this study,
or corrected since by the authors of the paper themselves. They concern the
\resEitherError~results of the study whose claim or proof does not hold as
published and the \resEitherCorrected~that are proved after a correction, in
fifteen of the 36~papers, and one result that is out of reach, of a sixteenth. They are given in
four groups, in decreasing order of severity: claims or proofs that do not
stand, statements that are false as printed and whose intended statement is
clear, definitions
to make more precise, and slips in the proof with a known fix. The statement followed is that of the
conference paper; we say so when a full version differs. Where a
definition is unclear, we take the reading under which the result holds; a
statement that is explicit is kept as written. For each finding we
say what was checked in Lean and what was checked by hand.

\subsection{Claims or proofs that do not stand}

These are of four kinds, which the outcome of the result in our study tells
apart: the claim itself is false (outcome ``refuted''); the proof is wrong,
or rests on a statement that is false, and the result is open; the proof is
wrong, and the result is proved in our study by another argument; or a part
of the proof is only asserted or sketched, and the argument is still missing
after we looked for it. In the second and the last case the outcome is
``proof refuted, result open''.

\subsubsection{The claim is false}

\phantomsection\label{fnd:icdt15-thm515-2b-spec}
\paragraph{Theorem~5.15, item~2, of~\citet{tencate2025repairs}, for
  specializations.}
The conference paper states that the existence of a repair at bounded edit
distance is \coNP-complete for a bounded number of examples, and that this
also holds for specializations. For Boolean queries and one positive
example~$e$, a specialization of~$q$ exists if and only if $q$ accepts~$e$,
which is the evaluation of a conjunctive query given in the input, an
\NP-hard problem: \prob{3-colorability} reduces to it. The claim would
therefore give $\NP \subseteq \coNP$. The equivalence with query
evaluation and the correctness of the instance built from a graph are
verified in Lean; that the reduction is first-order is a sketch. The authors have corrected the
statement in the full version~\cite[Theorem~5.17]{tencate2025repairsfull}, which
gives only a \DP{} upper bound for specializations and says in a footnote
that the conference version had exchanged the cases of generalizations and
specializations.

\phantomsection\label{fnd:pods3695836-lem73}
\paragraph{Lemma~7.3 and Definition~7.1 of~\citet{khalfioui2024range}: the
  numbers~$m_i$.}
Lemma~7.3 claims that computing the greatest lower bound of the consistent
answers to a fixed aggregation query is \NP-hard for every aggregate
operator with a bounded descending chain. Definition~7.1 calls a descending
chain bounded if, for every~$i$, there exists a rational~$m_i$ satisfying an
inequality between values of the operator, with no condition on the
map~$i \mapsto m_i$. The proof, in the full
version~\cite{khalfioui2024rangefull}, reduces from \prob{simple max cut}
and writes in the database the number~$m_e$ for $e = 2|E|$, which depends
on the size of the graph. Take the operator that, on a multiset with
$z$~occurrences of~$0$, has the value~$2$ if some element is at
least~$2^{2^z}$, and the value $1/(1+z)$ otherwise. It is computable in
polynomial time and has a bounded descending chain, and every
admissible~$m_i$ is at least~$2^{2^i}$, and so has more than $2^i$~bits, which is verified in Lean: the database of the proof has
exponential size. For this operator the problem is in fact decidable in
polynomial time, so that the lemma fails unless $\Ptime = \NP$. The reason
is that a value of the input, written in binary on $n$~bits, is below
$2^{2^z}$ as soon as $z \geq \log_2 n$: either some repair has that many
answers with value~$0$, and the repair with the most such answers decides
the question, or every repair has fewer, and the polynomially many sets of
answers with value~$0$ can be tried one by one. This argument, taken from the report of the run with machines, was checked by hand and not in Lean. The lemma holds
once Definition~7.1 requires that $m_i$ be computable from~$i$ in
polynomial time, the rest of the published argument being sound
given~$m_e$; requiring a single~$m$ for all~$i$ would exclude the operators
the paper is about. The instances of the paper are not affected:
Lemma~7.4 gives $m_i = i + 2$ for the average and an explicit power of~$2$
for the product, so Corollary~7.5 stands. The gap comes from generalizing to
an abstract operator a proof that earlier work gives for the sum, where the
corresponding value is explicit.

\subsubsection{The proof is wrong and the result is open}

\phantomsection\label{fnd:icdt23-cor26}
\paragraph{Theorem~23 and Corollary~26 of~\citet{oriol2026containment}.}
Theorem~23, the main result of the paper, states that a query with safe
negation is in the class of queries satisfying the Homomorphism Theorem
(Definition~3) if and only if its version as a disjunctive embedded
dependency is uniformly one-bounded. Corollary~26 derives from it, and from
the \EXPTIME-hardness of uniform one-boundedness for full dependencies
(Theorem~25), that membership in the class is \EXPTIME-hard. The direction
``one-bounded implies in the class'' fails when the query has several negated
atoms. Take the rule $P(x,y) \wedge P(y,z) \rightarrow P(x,z)$, the
database~$\{P(A,B), P(B,C), P(C,D)\}$, and the entailed fact~$P(A,D)$, a
positive instance of the source problem of Theorem~25. The reduction produces
\[
  q_2() \;{:}{-}\; P(A,B) \wedge P(B,C) \wedge P(C,D) \wedge P(x,y) \wedge
  P(y,z) \wedge \neg P(x,z) \wedge \neg P(A,D),
\]
whose dependency version is one-bounded, by the paper's own argument for
Theorem~25. Yet the query
$q_1() \;{:}{-}\; P(A,B) \wedge P(B,C) \wedge P(C,D) \wedge \neg P(A,D)$,
which has no contradiction, is contained in~$q_2$ (take $x,y,z = A,C,D$ if
$P(A,C)$ holds, and $A,B,C$ otherwise), and there is no homomorphism
from~$q_2$ to~$q_1$: the atom $\neg P(x,z)$ must go to~$\neg P(A,D)$, which
forces $y = B$, and $P(B,D)$ is not in~$q_1$. So $q_2$ is not in the class.
The step of the proof of Theorem~23 that fails is ``since $\mathit{ded}(q_2)$
is one-bounded, we do not need to look for new homomorphisms triggering the
ded'': Definition~20 constrains minimal models only, whereas a branch of the
chase that is not minimal can create new triggers. It is verified in Lean that $q_2$ is
not in the class, that the fact is entailed, and that every model of the
dependency that contains the database contains the fact; containment, the
absence of a homomorphism, and one-boundedness were also checked by hand.
The reduction behind Corollary~26 is therefore not correct, and the corollary
itself is open. The case of a single negated atom (Corollary~24) and the
results that rest on it (Theorems~27, 29, and~30) are not concerned, and
Theorem~25 is proved in our study.

\phantomsection\label{fnd:icdt29-thm321}
\paragraph{Theorem~3.21 of~\citet{bell2025fcdatalog}, with Lemma~3.19 and
  Proposition~3.20.}
Lemma~3.19 states that a guarded OLLA FC-Datalog program is globally
deterministic if and only if, for every relation symbol, the profiles of
every two distinct rules are in conflict; Proposition~3.20 derives that
determinism of such programs is decidable in polynomial time. The ``only
if'' direction fails. Over the alphabet~$\{0\}$, take the two rules
$R(x,y) \leftarrow x \doteq y \cdot 0,\, R(y,y)$ and
$R(x,y) \leftarrow y \doteq x \cdot 0,\, R(y,y)$. Both are OLLA rules, and
the program is guarded. It is globally deterministic, since the two rules
would need $|x| = |y| + 1$ and $|y| = |x| + 1$. Yet the profile of the first
rule is~$0$ on~$x$ and~$\bot$ on~$y$, and that of the second is~$\bot$
on~$x$, so the profiles are not in conflict (Definition~3.18). The example
was checked by hand against the definitions, and it is verified in Lean
that the program is in the fragment as we formalized it. The run with machines
refutes the ``if'' direction as well, in Lean: over the
alphabet~$\{0,1\}$, the rules $R(x) \leftarrow R(y),\, x \doteq y \cdot 0$
and $R(x) \leftarrow R(y),\, x \doteq 1 \cdot y$ have profiles in conflict
on~$x$, and both apply to the word~$10$. This reads the condition of the
fragment that a variable is not in both a left and a right equation as
bearing on each rule, as it is printed. The polynomial decision
procedure of Proposition~3.20 is therefore not established; deciding
determinism amounts to a system of word equations, for which we know only an
argument in polynomial space. Theorem~3.21 states that the combined
complexity of deterministic OLLA FC-Datalog is \PSPACE-complete, and
membership in the fragment is part of its yes-instances. The conference paper gives no proof of it, and the full
version~\cite[Corollary~4.12]{bell2025fcdatalogfull} proves the lower bound
by observing that the program built in the proof of Lemma~3.15 is a
deterministic OLLA program. That program is not an OLLA program: its rules
have equations with several letters on the right, where the definition of
the fragment (Definition~3.14 of the conference paper) allows one. So the proof does not stand as written, and the result is open.

\phantomsection\label{fnd:icdt15-cor415-1}
\paragraph{Corollary~4.15, item~1, and Theorem~4.11
  of~\citet{tencate2025repairs}.}
The conference paper states that the existence of a specialization is
\EXPTIME-complete for conjunctive queries of any arity, the upper bound
coming from the characterization of specializations of Theorem~4.11. The
characterization fails for queries that are not Boolean. With
$q(x) \;{:}{-}\; R(x,x)$, the positive example~$(\{R(a,a), S(a)\}, a)$, and
the negative example~$(\{R(a,a), S(b)\}, a)$, the query $q \wedge q''$ for
$q''(x) \;{:}{-}\; S(x)$ is not a specialization, since
$p(x) \;{:}{-}\; R(x,x) \wedge R(x,y) \wedge S(y)$ fits the examples and lies
strictly between, which is verified in Lean. So the published proof gives no upper
bound for queries of arbitrary arity, and the result as published is open.
Here too the authors have corrected the full
version~\cite{tencate2025repairsfull}, which states the
characterization and the corollary for Boolean queries, says that the former
``was erroneously stated for CQs of unrestricted arity'', and gives this
counterexample (Example~4.13).

\subsubsection{The proof is wrong and the result is proved otherwise}

\phantomsection\label{fnd:pods3725234-thm74minimal}
\paragraph{Theorem~7.4 of~\citet{barcelo2025neighbors}, for minimal
  sufficient reasons.}
Beside the claim on checking a sufficient reason
(Appendix~\ref{sec:apx:findings:slips}), Theorem~7.4
states that deciding whether a set of components is a \emph{minimal}
sufficient reason is \NP-hard for every odd~$k \geq 3$, and its proof says
that this ``follows directly from the same reduction''. That reduction sends
the yes-instances of its source problem to the instances where the empty set
is not a sufficient reason; for the empty set minimality is automatic, so
that it shows the \coNP-hardness of the problem, which is what the full
version states~\cite[Corollary~5]{barcelo2025neighborsfull}. The statement
of the conference paper is correct nonetheless: \NP-hardness is proved in
our study in both settings, by reductions in which a set of one additional
component is always a sufficient reason, and is minimal exactly when the
graph is 3-colorable (with logic) or has a vertex cover of the given size
(with machines).

\phantomsection\label{fnd:pods3725234-thm41-2}
\paragraph{Theorem~4.1, item~2, of~\citet{barcelo2025neighbors}, for
  $k \geq 3$.}
The theorem states that finding a sufficient reason of size at most~$\ell$,
for a classification by $k$~nearest neighbors over $\{0,1\}$ with the Hamming
distance, is \NP-hard for every odd~$k$. The paper proves the case $k = 1$ by
a reduction from \prob{vertex cover}, and for $k \geq 3$ says that hardness
``follows directly from the proof of Theorem~7.4'', which holds for the
empty set of components, ``by setting the input threshold $\ell = 0$''. This
does not prove the claim, for two reasons. The problem is defined for an
integer $\ell > 0$, so that $\ell = 0$ is not an instance. And the reduction
of Theorem~7.4 sends the yes-instances of its source problem to the instances
where the empty set is \emph{not} a sufficient reason (see the finding on
that theorem above): with $\ell = 0$ it would reduce to the complement, and
give \coNP-hardness. The statement is correct: it is proved in our study, by
extending to every odd~$k$ the construction that the paper gives for
$k = 1$, each edge receiving $(k+1)/2$ copies with a separate coordinate.

\phantomsection\label{fnd:pods3725237-cor64c}
\paragraph{Lemma~E.17 and Corollary~6.4, item~3,
  of~\citet{figueira2025minimizing}: alternations.}
Item~3 of the corollary states that minimization of conjunctive regular path
queries, and of their unions, is \PiP{2}-hard over simple regular
expressions, which are concatenations of expressions~$a^+$ and of
alternations $a_1 + \cdots + a_m$ of letters. The paper derives it from
Lemma~6.3, which reduces containment in a class of queries to minimization
in that class given a \emph{strong canonization} of the pair of queries, from
the hardness of
containment~\cite[Theorem~4.2]{figueira2020simple}, and from Lemma~E.17 of
the full version, which states that strong canonization is computable in
polynomial time over simple regular expressions. The proof of that lemma
removes the atoms that another path makes redundant, says that each
remaining atom is refined into atoms labeled by~$a$ or by~$a^+$, and
argues by cases on these two labels and on the markers that the construction
adds. An alternation of two letters or more cannot be refined in that way
and has no case. On the queries $\gamma_1 = x \xrightarrow{a+b} y \wedge
x \xrightarrow{a+c} y$ and $\gamma_2 = u \xrightarrow{b} v$, no atom
of~$\gamma_1$ is redundant, and the construction adds a marker loop on~$x$
and on~$y$; $\gamma_1$~is not contained in~$\gamma_2$, yet the query that
the reduction of Lemma~6.3 outputs, with the bound of four atoms, is
equivalent to a union of three queries of four atoms each. Both facts are
checked in Lean; that the construction leaves~$\gamma_1$ as it is was
checked by hand. The statement of the corollary is correct: it is proved in
our study in both settings, by a reduction from quantified Boolean formulas
that produces queries in which no two atoms between the same variables share
a letter. The finding comes from a run with machines on Theorem~5.5 of the
same paper, which takes its hardness from the corollary; the two proofs of the corollary do not use the lemma in general, and their runs left no remark on it. Items~1 and~2 of the corollary rest on another lemma and are not
concerned.

\subsubsection{An argument is missing}

\phantomsection\label{fnd:icdt24-thm4b}
\paragraph{Theorem~4, item~2, of~\citet{neider2025tree}: membership in \NP.}
The theorem states that learning tree pattern transformations is
\NP-complete when the number of steps is fixed to~3 and the number of
transformations to~2. For the upper bound the paper, like its full
version~\cite{neider2024treefull}, says only that ``membership in NP is straightforward
for these cases''. For three steps the certificate, i.e., the two
transformations and the intermediate trees, is not obviously of polynomial
size: the head of a transformation is bounded by the intermediate tree in
which it is matched, and that tree by the heads, so a transformation that is
never applied last may have a large head that the other one consumes. By
hand, we could bound all sizes except when one transformation is never
applied last, the other is never applied to an input tree, and the place
where the second is applied relative to the first varies between the pairs
of examples; shortening the transformations then needs an argument that
neither the paper nor we have. We found no way of forcing large
transformations either. Nothing here is checked in Lean. (For one step, the other case of the theorem, a match is
injective and the bound is immediate; that case is proved in our study.)

\phantomsection\label{fnd:icdt24-prop7}
\paragraph{Proposition~7 of~\citet{neider2025tree}: the converse direction.}
Proposition~7 is the matching lower bound, by reduction from \prob{3sat}.
The direction from a satisfying assignment to two transformations is clear.
For the converse the full version~\cite{neider2024treefull} gives sketches,
several steps of which do not stand as written. Its observation~(2') argues
that a transformation with a small body or a small head ``can copy at most
three different labels'', which overlooks that a tree variable copies a
whole subtree. Its Claim~18, that the small transformation is a swap, needs
the large transformation to have a large body, and only its head is shown to
be large: a head may contain labels of the instance, which no body node
supplies. Its Claim~19, labeled ``a rough sketch'', and the final case
analysis consider only derivations that apply the large transformation
exactly once. The reports of the two runs sketch repairs of parts of this
argument: when the small transformation is a swap and one clause is
explained by a single application of the large one, all clauses are, and the
argument of the paper can be completed. Neither the reports nor our analysis
has an argument for the other cases or a solution for an unsatisfiable
formula. Nothing here is checked in Lean.

\subsection{Statements false as printed, with a clear intended statement}

The statement fails as printed, but not, as far as we know, as intended: it
fails on a degenerate case that its wording allows, or because a rule of a
construction is misprinted, and the paper itself shows what was meant. We do
not provide a Lean formalization of the intended statement: a run stops at
the refutation, and the study does not run a result again on a repaired
statement.

\phantomsection\label{fnd:pods284-thm61}
\paragraph{Theorem~6.1, item~2, of~\citet{standke2025shapley}: Boolean
  queries.}
Item~2 claims that, for every conjunctive query~$Q$ without self-joins that
is not sq-hierarchical, the Shapley value of~$\mathrm{Dup} \circ \tau \circ
Q$ is $\FP^{\SharpP}$-complete for some localized~$\tau$. For a Boolean query
the answer has at most one tuple, so the bag given to~$\mathrm{Dup}$ has at
most one element and $\mathrm{Dup} \circ \tau \circ Q$ is constantly~$0$,
whatever~$\tau$. A Boolean query that is not hierarchical, such
as~$Q() \;{:}{-}\; R(x) \wedge S(x,y) \wedge T(y)$, is not sq-hierarchical,
so the item covers it, and the value to compute is always~$0$. No definition
of the paper excludes Boolean queries. The proof relies on a theorem quoted
from earlier work (Theorem~3.1) whose statement has the exception ``unless
$A$ is a constant query'', which item~2 does not carry over; Lemma~E.1 of
the full version~\cite{standke2025shapleyfull} has the same omission. A natural repair is to require $Q$ to be
non-Boolean in both. It is verified in Lean that the count is~$0$ for every query of
arity~$0$ and that the query above is not sq-hierarchical.

\phantomsection\label{fnd:icdt31-lem6}
\paragraph{Lemma~6 of~\citet{artale2025monadic}: rule~(23) of the
  construction.}
The lemma builds, from a two-counter machine~$M$, a query whose evaluation is in \ACz{},
for data complexity,
if $M$ halts, and \NL-hard otherwise. The result of the study is the second
half. In the construction, the query looks for ``violations'' in the data,
among them transition violations, where two consecutive configurations do
not follow the transition of the machine. These are detected by rules~(23),
one for each counter and each transition
$\Theta(s_i, \alpha, \beta) = (s_j, \varepsilon_1, \varepsilon_2)$. As
printed, the rule for the first counter tests the sign~$\alpha$ of the first
counter, by the atom $\Diamond^{\alpha} U_1(X, Y)$, and not the sign~$\beta$
of the second, and symmetrically for the second counter. Since
$\varepsilon_1$ depends on~$\beta$ as well, a correct step of the
computation can match the rule of another transition and be taken for a
violation. A machine with $\Theta(s_0, \alpha, 0) = (s_0, +1, 0)$ and
$\Theta(s_0, \alpha, +) = (s_0, -1, 0)$ never halts, and yields the rule for
the first counter with both $\varepsilon_1 = +1$ and $\varepsilon_1 = -1$:
a violation is then detected after every step, and the query is
first-order rewritable. It is verified in Lean that this machine never halts, that the
answers to its query are given by a fixed first-order condition, and that
the paper's reduction from directed reachability fails on a graph with two
edges: the target is not reachable, yet the query holds on the database built from it.
The intended rules test both
counters, by $\Diamond^{\alpha} U_1(X, Y) \wedge \Diamond^{\beta} U_2(X, Y)$
as rule~(24) does. The omission of the intended atoms is carried over to the proof in the
extended version~\cite{artale2025monadicfull}, which applies rules~(23) only
in the direction of the upper bound, where either version will do; the one
place where the missing atoms would surface, that a correct computation in
the database of the reduction raises no violation, is left to the reader
there.

\phantomsection\label{fnd:icdt31-lem14}
\paragraph{Lemma~14 of~\citet{artale2025monadic}: relations of arity~0.}
The lemma states that a connected linear monadic query that is ``vertically
unbounded'' has a \Logspace-data-hard evaluation problem.
The paper allows relations of arity~0, and
calls a rule body connected when its Gaifman graph, whose nodes are the
variables, is connected, so that an atom without variables does not count.
The program with the rules $G(X) \leftarrow R(X, Y) \wedge P$ and
$G(X) \leftarrow R(X, Y) \wedge G(Y)$, for a nullary~$P$, is then connected,
linear, and monadic. It is vertically unbounded, since the atom~$P$
contributed at the end of an accepted word is missing from its prefixes,
and its answers are defined by a first-order formula, since every
derivation ends with the first rule: some $R(d, y)$ and $P$ at the same
moment. The negation of the statement as dictated is proved in Lean, which
includes that a first-order definable problem is not
\Logspace-hard for the reductions of the library. The proof fails where an atom~$P$ of an
expansion is mapped to the copy attached to the target node, with no
variable mapped there (Appendix~D of the extended
version~\cite{artale2025monadicfull}). The intended definition of
connectedness excludes nullary relations.
Example~19 of the paper points the same way: it is meant to
show that the techniques of the paper do not extend to disconnected
queries, and it gives the same non-regular language when the atom $A(Y)$
of its disconnected rule $D(X) \leftarrow A(Y) \wedge B(X)$, and the
atom~$A(X)$ of its goal rule, are replaced by a nullary~$A$, which makes
every rule connected in the sense of the paper; the example thus makes its
point only if nullary relations are excluded.

\subsection{Definitions to make more precise}

A definition leaves open a point on which a result depends. For these two
findings we say which reading our formalization takes and what the study
shows under it; we do not propose a repair of the paper.

\phantomsection\label{fnd:icdt13-thm43}
\paragraph{Theorem~4.3 of~\citet{figueira2026gql}: values of the real
  ordered field.}
The theorem claims \NL-completeness in data complexity of restrictor-free
GQL over three data types, among which the real ordered field, for which the
definable elements that a graph may hold are the real algebraic numbers. The
paper does not say how such values are given in the input. Its upper bound
rests on a result of~\citet{benedikt2000relational}, who state their bounds
for the real field under the assumption that databases store integers or,
equivalently, rationals as pairs of integers. With algebraic values coded as
an integer polynomial and the index of a real root, a proof run showed in
Lean that, for the query ``the graph has a node'', being a yes-instance is
equivalent to a nonzero integer polynomial having a real root, a problem
that is not known to be in~\NL, to the best of our knowledge; this uses our
convention that an ill-formed input is a no-instance. Our formalization
takes the values of a graph to be rationals, the constants of queries
remaining arbitrary definable elements; the theorem is then out of reach in
both settings, for the upper bound.

\phantomsection\label{fnd:icdt21-lem9}
\paragraph{Lemma~9 of~\citet{gottlob2026rewritability}: variables that occur
  in equalities only.}
A conditional conjunctive query with equality is defined as a first-order
query, and its semantics is then given through a homomorphism from the
relational atoms of its positive part. Some conditions apply that
homomorphism to variables that occur in equalities only, on which it is not
defined, and the paper does not say what values such variables take. The
point matters for Lemma~9, which states that satisfiability of these queries
is \coNP-complete. If such variables range over the active domain,
satisfiability is also \NP-hard (by a reduction from \prob{sat}, checked in
Lean), so the lemma fails unless $\NP = \coNP$; if they range over all
constants, the lemma holds, and it is proved in our study. Over a schema
with~$P$ alone, $\{x \mid \exists y\, (P(y) \wedge x = x \wedge \neg P(x))\}$
is unsatisfiable under the first reading and satisfiable under the second.
In the formulas that the first phase of the paper's algorithm builds, every
such variable is equated to a constant or to a variable of a relational
atom, so the two readings agree there. In the later phases a resolution step
removes atoms and, as the resolvent is defined, keeps the equalities of
their variables; the examples of the paper have no equalities, and treat
such a variable as absent from the formula. We did not determine whether the
other results depend on the reading. A
later paper by two of the authors~\cite{pieris2026rulebased} defines answers
under the active domain semantics and has no equalities in the positive part
of its formulas, so the point does not arise there. Our formalization lets
such variables range over all constants.

\subsection{Slips in the proof, with a known fix}
\label{sec:apx:findings:slips}

In these cases the fix is known, and the result is proved in Lean with it:
with a patched step, by another argument, or, in one case, for the claim
that the published proof establishes in place of the one stated.

\phantomsection\label{fnd:icdt10-thm10}
\paragraph{Lemma~13 of~\citet{baccaert2026makespan}: the bound $3|E| + 3$.}
The reduction from 2-Orientability to Schedulability that follows
Proposition~12 uses the makespan bound~$3|E| + 3$, and Lemma~13 states that
the longest path of an orientation has at most two edges if and only if the
longest path of the precedence graph has at most $3|E| + 3$ nodes. With the
paper's conventions an orientation whose longest path has two edges gives
$3|E| + 2$, and one with a path of three edges gives $3|E| + 3$. On the
complete graph with four vertices, which is not 3-colorable, every
orientation by a total order has a path of three edges and none of four, so
the bound~$3|E| + 3 = 21$ is met for every order. With $3|E| + 2$ the lemma
and the reduction hold, and Proposition~12 and Theorem~10 are as stated.

\phantomsection\label{fnd:icdt23-thm30}
\paragraph{Theorems~29 and~30 of~\citet{oriol2026containment}: trivial
  unfoldings.}
The proof sketches decide one-boundedness of a dependency~$t$ by checking
that there is a homomorphism from~$t$ to each of its unfoldings. They omit
the case of a trivial unfolding, whose head is already in its body and which
cannot witness that $t$ is not one-bounded. For
$t\colon A(x) \wedge P(x,y) \rightarrow P(y,x)$, unfolding~$P(x,y)$ gives
$A(x) \wedge A(y) \wedge P(y,x) \rightarrow P(y,x)$, to which there is no
homomorphism from~$t$, although $t$ is one-bounded. The patch is one clause
and does not change the complexity.

\phantomsection\label{fnd:icdt7-thm12}
\paragraph{Theorem~12 of~\citet{standke2026ranking}: the descending case.}
The full version~\cite{standke2026rankingfull} obtains the claim for the ranking by
descending maximum from the ascending case, by treating the descending
ranking as the ascending one reversed. Under the paper's tie-breaking, in
which the row of smaller index comes first in both directions, this fails
as soon as rows are tied, which the 0/1 matrix of Lemma~14 produces;
the bound~$n - k$ of the identity is also off by one. The descending case
can be proved directly, by placing the all-zero selected row first. The
conference paper states the theorem without this argument.

\phantomsection\label{fnd:pods97-thm511}
\paragraph{Theorem~5.11 of~\citet{fattebert2026adorned}: variables on no
  edge.}
The full version~\cite{fattebert2026adornedfull} presents the source problem through a
bipartite graph with an arbitrary set of edges, counts the satisfying
assignments of all the variables, and claims a bijection between adornments
and satisfying assignments. A~vertex on no edge is a free variable, which
doubles the number of assignments, while no adornment mentions it: for
$X_1 \vee Y_1$ over the variables $X_1$, $X_2$, and~$Y_1$, there are six
satisfying assignments and three adornments. It suffices to take the
variables to be those that occur in a clause, which the proof sketch of the
conference paper allows: it speaks of the ``variables in the formula''. The
theorem is proved in Lean in both settings, by reductions that differ from
that of the paper: with logic, from the number of independent sets of a
graph, with rules that also count the vertices on no edge; with machines,
from the number of satisfying assignments of a formula.

\phantomsection\label{fnd:pods3725252-cor6}
\paragraph{Lemma~6 of~\citet{buzzega2025subsequence}: strings that start
  with~1.}
Lemma~6 gives a bijection between the maximal independent sets of a
hypergraph and the maximal common subsequences, other
than~$(01)^{|V|-1}$, of a set of binary strings built from it, all
subsequences of~$(01)^{|V|}$; the \SharpP-completeness of
counting such subsequences (Corollary~6) follows. In the converse direction,
the proof says that a maximal common subsequence, having no factor~$11$,
``has to contain $|V|$ occurrences of~0, otherwise it would be a subsequence
of~$(01)^{|V|-1}$''. This does not hold for a string that starts with~1:
with $|V| = 2$, the string $101$ has one~0, is a subsequence of~$0101$, and
is not a subsequence of~$01$. It suffices to note first that a maximal common
subsequence~$X$ cannot start with~1: every string of the set starts with~0,
so that $0X$ would be a common subsequence too.

\phantomsection\label{fnd:pods275-cor4}
\paragraph{Fact~38 of~\citet{marcinkowski2025bag}: the two scaling
  factors.}
Fact~38 is the undecidable problem on pairs of polynomials $P_s$, $P_b$ from
which Theorem~3 and Corollary~4 are derived; it asks that
$\text{\textcent} \cdot \mathrm{Coef}(M, P_s) \leq \mathrm{Coef}(M, P_b)$ for
every monomial~$M$, for a constant \textcent{} with
$\sqrt{c} < \text{\textcent} < c$. Its proof (Appendix~D) starts from polynomials $P_{s1}$, $P_{b1}$ whose coefficients
satisfy this inequality with $\text{\textcent}/c$ in place of \textcent,
writes $c = c_N / c_D$, and sets $P_{b2} = c_D \cdot P_{b1}$ and
$P_{s2} = c_N \cdot P_{s1}$. This multiplies the ratio of the coefficients
by~$1/c$ and gives $\text{\textcent}/c^2$, where the proof
concludes~\textcent; likewise $P_{s1} \leq P_{b1}$ is then not equivalent to
$c \cdot P_{s2} \leq P_{b2}$, as the proof says. With the two factors
exchanged, $P_{s2} = c_D \cdot P_{s1}$ and $P_{b2} = c_N \cdot P_{b1}$, both
statements hold. The final message of the run with machines that proved Corollary~4 records it; its proof builds the instance directly for $c = 2$, with the
factor on~$P_b$. The arithmetic was checked by hand against the
paper. With logic the results of this paper are out of reach.

\phantomsection\label{fnd:pods3725234-thm74check}
\paragraph{Theorem~7.4 of~\citet{barcelo2025neighbors}, for checking a
  sufficient reason: \NP-hard for \coNP-hard.}
The conference paper states that checking whether a set of components is a
sufficient reason for a classification by $k$~nearest neighbors, over
$\{0,1\}$ with the Hamming distance, is \NP-hard for every odd~$k \geq 3$.
The problem is in \coNP: a set is not a sufficient reason when some
completion changes the classification. The proof maps the yes-instances of a
variant of \prob{vertex cover} to the instances where the empty set is
\emph{not} a sufficient reason, so that it shows the complement \NP-hard,
that is, the problem \coNP-hard. Under many-one reductions, the reading of
our study and the usual one for such a statement, \NP-hardness of a problem
in \coNP{} gives $\NP \subseteq \coNP$; this implication is verified in Lean for
our statement, with the membership in \coNP{} as a hypothesis. The claim is
therefore not known to be false, but it is not what the proof shows. The full
version~\cite[Theorem~7]{barcelo2025neighborsfull} states the result as
\coNP-completeness, and its proof of hardness opens by saying that it
shows the complement \NP-hard. In our study the claim was corrected to
\coNP-hardness, and the result is proved in that form. Under polynomial-time
Turing reductions the two claims are equivalent, so the theorem proved
implies the published one in that reading.

\phantomsection\label{fnd:pods3725234-thm74check-padding}
\paragraph{Theorem~7 of the full version~\cite{barcelo2025neighborsfull}
  of~\citet{barcelo2025neighbors}: a vertex cover of size~0.}
The full version~\cite[Theorem~7]{barcelo2025neighborsfull} proves the
theorem above by another reduction than the conference paper. It starts from
\prob{vertex cover}, for a graph with $n$~vertices and an integer
$q \geq 0$, and assumes $q \geq n/2$ ``without loss of generality'': if
$q < n/2$, one adds $n - 2q$ fresh vertices, each adjacent to every original
vertex, and asks for a cover of size at most~$n - q$. For $q = 0$ and a
graph with an edge this is not an equivalent instance: there is no cover of
size~0, and the $n$~original vertices cover the new graph. The case is
decided by looking for an edge, and the proof obtained with machines, which
follows this reduction, treats it apart; this was checked by hand against
the full version. The reduction of the conference paper excludes the case.

\end{toappendix}

When a run cannot follow the published proof, its report states where. When
a proof passes, the final message of the run sometimes states where it departs from
the published one. Read against the papers, these remarks account for the
two numbers of Table~\ref{tab:outcomes} about papers themselves.
For \resEitherError~results the claim or its proof does not hold
as published: for \resEitherRefuted~the claim is false as stated (in some cases
with a clear repair) and for \resEitherProofRefuted~the proof fails or
lacks an argument, and the result is open. Further,
\resEitherCorrected~more results are proved but require a correction, in
most cases to the proof. Together, this amounts to
\the\numexpr\resEitherError+\resEitherCorrected\relax{} of the
\resTotal~results, in fifteen of the 36~papers. These counts are lower
bounds: a proof that passes certifies the statement, not the published
proof, from which a run may depart without saying so. Most findings come with a
Lean counterexample or proof patch; all are described in Appendix~\ref{sec:apx:findings}.
We briefly discuss the three most serious ones.

\emph{A main theorem with a false direction.} Theorem~23
of~\citet{oriol2026containment} states that a query with safe negation
satisfies the Homomorphism Theorem if and only if its version as a
disjunctive dependency is uniformly one-bounded, and Corollary~26 derives
that membership in this class of queries is \EXPTIME-hard. The direction
``one-bounded implies in the class'' fails for queries with several negated
atoms. From the rule $P(x,y) \wedge P(y,z) \rightarrow P(x,z)$ and the
database~$\{P(A,B), P(B,C), P(C,D)\}$, the reduction of the paper yields a
query whose dependency is one-bounded, by the argument of the paper, and
which is not in the class, as verified in Lean. The hardness is open; the results of the paper for a single negated
atom are not concerned.

\emph{A decision procedure that rests on a false lemma.} Lemma~3.19
of~\citet{bell2025fcdatalog} characterizes the deterministic programs of a
fragment of FC-Datalog by a condition on every pair of rules, from which
membership in the fragment is decided in polynomial time. Over a one-letter
alphabet, the rules $R(x,y) \leftarrow x \doteq y \cdot 0,\, R(y,y)$ and
$R(x,y) \leftarrow y \doteq x \cdot 0,\, R(y,y)$ form a deterministic
program that violates the condition. The runs of both settings end on this
lemma. The \PSPACE-completeness stated for the fragment (Theorem~3.21) is
open as well. The full version proves its lower bound by a reduction, and
states that the program this reduction builds is in the fragment. It is not:
its equations compare a variable to a word of several letters, where the
fragment allows one at a time.

\emph{A lemma that is false unless $\Ptime = \NP$.} Lemma~7.3
of~\citet{khalfioui2024range} states that a consistent lower bound of an
aggregation query is \NP-hard to compute for every aggregate operator with
a bounded descending chain, a property that asserts the existence of
numbers~$m_i$ with no extra condition. The reduction writes~$m_i$ in
the database. For an operator whose $m_i$ need~$2^i$~bits, the reduction is not polynomial, and the problem is in polynomial
time, as we checked by hand. The lemma holds for $m_i$ computable in
polynomial time, as for the operators that the paper is about.

The other twenty findings, on eighteen of these results and on one that is
out of reach, are: two statements that their authors have since
corrected in a full
version~\cite{tencate2025repairs,tencate2025repairsfull}; two arguments still
missing~\cite{neider2025tree}; three statements that are wrong as written
but probably not
as intended \cite{artale2025monadic,standke2025shapley};
three proofs that are wrong although the
result holds by another
argument~\cite{barcelo2025neighbors,figueira2025minimizing}; two definitions to make more
precise~\cite{figueira2026gql,gottlob2026rewritability};
and eight slips
with a known fix, two of them on one result, such as a problem stated \NP-hard where the proof shows
\coNP-hardness~\cite{barcelo2025neighbors}, or a threshold that is one too
large in a reduction of~\citet{baccaert2026makespan}.

\subsection{Faithfulness of the Statements and Constraints of the Protocol}
\label{sec:lessons}

With logic, the way a statement encodes the input can make it false although the result holds.
This happened once, for Lemma~6.1 of~\citet{im2025degree}.
The first statement wrote the variables as binary numbers below a given~$n$.
The proof run showed that an instance with an unused number below~$n$ is a yes-instance,
so every no-instance must number its variables $0,\dots,n-1$ without gaps.
A reduction proving hardness would then have to output a set of elements exactly
as large as a number written in binary. The run argued, without a complete proof,
that no \FO{} reduction can do this, since \FO{} formulas cannot
compare a set's size with a binary number. Following the round of
Section~\ref{sec:backtostatement}, a new stage-2 run identified each
variable with an element of the structure, and the result is proved on that statement.
More often the proof avoids the obstacle within what
the claim allows. Theorem~6.1 of~\citet{arenas2025volume}
states hardness for some weighted assignment. Where the paper takes unit weights and
compares a count with the threshold~$4k$, the proof chooses weights under which the
threshold is the constant~1.

Every problem definition was reviewed against the paper, and seventeen were
corrected during the study, for faults of seven kinds: a condition that the
paper assumes of its inputs made part of the question~(2); a bound given in
binary where the paper compares with the value of an aggregate~(2); an
unspecified range of a variable, or representation of a real number,
settled so that the result fails~(2); a function of the input not required
to be computable, which could hide the hardness~(5); infinitely many
instances of the same size~(2); a definition following the full
version, not the conference paper~(2); and, for a problem that asks to
compute one of several admissible outputs, the question whether a given
value is admissible, which can be easier than computing one~(2). The results concerned were run again
on the corrected definitions. As a further check, we read the final message
of every proof that passed. A~review does not remove every ambiguity, since
a formal definition must settle what a paper leaves open; the errors
listed in
Section~\ref{sec:errors} do not rest on such choices, as we checked each
against the paper ourselves.

Every success in the logical setting is obtained through \FO{}
reductions, which strengthens most published results, stated with
polynomial-time or logarithmic-space reductions; only two in the sample
are already stated or proved with \FO{} reductions~\cite{kolaitis2025annotated,khalfioui2024range}.
For instance, bag-set maximization is \NP-complete under
\FO{} reductions for every non-hierarchical
query~\cite[Theorem~4.4]{khamis2025hierarchical}.

The protocol isolates each result so that costs and outcomes can be
attributed, and this makes the task harder than a formalization undertaken
for its own sake. First, results of the same paper are formalized
independently: each run rewrites the definitions that its neighbors also
need and cannot use a neighbor that is already proved,
although only \resAloneInPaper{} of the \resTotal{}
results are the only ones from their paper in the study.
Second, a run receives the
paper and its full version only: a result whose proof is deferred to another
paper is out of reach unless the run proves the cited statement itself,
whereas in practice that statement would be assumed, or taken from a
formalization of the other paper. Third, the same holds for classical
results that a library lacks, such as the undecidability of Hilbert's tenth
problem. Finally, there is no human help provided to the model run for a
proof, and a statement gets a single proof
run, aside from the separate repeat experiment reported in
Section~\ref{sec:differ}.
Under these stringent conditions only \resEitherOut~of the \resTotal~results are
out of reach in both settings, all of them for the second or the third
reason, and \resRepeatBothOut~after one
repeat. The costs we report are therefore upper bounds on what a result
costs, and the proportion of results obtained is a lower bound on what the
approach can reach. We do not claim that it cannot be done better,
by other protocols or with human guidance.
The Lean files of every result 
are in \suppmat{}.

\section{Related Work}
\label{sec:related}

\begin{toappendix}
\section{All Results}
\label{sec:apx:all}

Table~\ref{tab:all} gives, for each result and each setting, the outcome (with the marks of Tables~\ref{tab:results2025} and~\ref{tab:results2026}), the cost in dollars of the different runs (problem definition, statement, and proof; Section~\ref{sec:protocol}), the tokens that these runs consumed, in millions (read and written together), the number of lines of the statement file, and, for a result that is proved, the number of lines of the proof and of the part of the library that the proof depends on. A dagger$^{\dagger}$ on a result out of reach says that a repeat of its proof run, apart from the study, ended with a proof (Table~\ref{tab:repeats}). A double dagger$^{\ddagger}$ on a cost says that the statement had a second run, after the check of its encoder and decoder in the logical setting, of its encoding in the machine setting (Section~\ref{sec:protocol}): the cost and the tokens of both runs are included.

{\footnotesize\setlength{\tabcolsep}{3.5pt}
\DeclareRobustCommand{\resultfix}{\tikz[baseline=0ex,line width=0.2ex,line cap=round,color=green!62!black,line join=round]\draw (0,0.6ex)--(0.5ex,0.05ex)--(1.4ex,1.5ex);\makebox[0pt][l]{\textcolor{green!62!black}{$^{*}$}}}
\begin{longtable}{@{}p{0.25\textwidth}crrrrr@{\hspace{1.0em}}crrrrr@{}}
  \caption{The results of the study, in both settings.}\label{tab:all}\\
  \toprule
  & \multicolumn{6}{c}{Logic} & \multicolumn{6}{c}{Machines} \\
  Result & & \$ & Mtok\phantom{.0} & stat. & proof & lib. & & \$ & Mtok\phantom{.0} & stat. & proof & lib. \\
  \midrule
  \endfirsthead
  \toprule
  & \multicolumn{6}{c}{Logic} & \multicolumn{6}{c}{Machines} \\
  Result & & \$ & Mtok\phantom{.0} & stat. & proof & lib. & & \$ & Mtok\phantom{.0} & stat. & proof & lib. \\
  \midrule
  \endhead
  \bottomrule
  \endfoot
  \multicolumn{13}{@{}l}{\citet{advani2026necklace}} \\*
  \quad Prop.~9 & \resultok & 19.84 & 38\phantom{.0} & 1\,330 & 2\,647 & 5\,933 & \resultok & 9.43 & 16\phantom{.0} & 108 & 1\,527 & 10\,196 \\
  \multicolumn{13}{@{}l}{\citet{amarilli2025resilience}} \\*
  \quad Prop.~4.1 & \resultok & 8.11 & 12\phantom{.0} & 682 & 877 & 4\,836 & \resultok & 4.28 & 5.6 & 108 & 624 & 8\,967 \\
  \quad Prop.~4.11 & \resultok & 9.33 & 11\phantom{.0} & 545 & 1\,277 & 4\,827 & \resultok & 7.90 & 12\phantom{.0} & 126 & 1\,468 & 9\,246 \\
  \quad Prop.~4.12 & \resultok & 7.27 & 8.5 & 529 & 692 & 4\,827 & \resultok & 8.10 & 14\phantom{.0} & 149 & 846 & 9\,162 \\
  \quad Thm.~5.5 & \resultok & 12.84 & 19\phantom{.0} & 584 & 1\,621 & 4\,822 & \resultok & 13.23 & 25\phantom{.0} & 132 & 1\,648 & 9\,007 \\
  \quad Prop.~5.7 (hardness claim) & \resultok & 20.08 & 36\phantom{.0} & 844 & 2\,410 & 4\,817 & \resultok & 12.44 & 20\phantom{.0} & 143 & 2\,470 & 9\,049 \\
  \quad Thm.~6.1 & \resultok & 28.58 & 68\phantom{.0} & 600 & 3\,858 & 4\,903 & \resultok & 23.91 & 54\phantom{.0} & 141 & 3\,783 & 9\,382 \\
  \quad Prop.~7.6 & \resultok & 7.03 & 9.6 & 522 & 636 & 4\,817 & \resultok & 7.54\makebox[0pt][l]{$^{\ddagger}$} & 11\phantom{.0} & 171 & 870 & 8\,978 \\
  \quad Prop.~7.8 (first language) & \resultok & 6.84 & 8.6 & 522 & 732 & 4\,817 & \resultok & 6.42 & 9.3 & 159 & 997 & 8\,996 \\
  \quad Prop.~7.8 (second language) & \resultok & 7.56 & 9.5 & 460 & 840 & 4\,827 & \resultok & 7.30 & 12\phantom{.0} & 173 & 761 & 9\,383 \\
  \multicolumn{13}{@{}l}{\citet{arenas2024ultrametrics}} \\*
  \quad Thm.~3.1 & \resultok & 12.71 & 21\phantom{.0} & 715 & 1\,869 & 4\,821 & \resultok & 3.05 & 3.2 & 93 & 456 & 9\,013 \\
  \quad Thm.~3.2 & \resultok & 10.56 & 15\phantom{.0} & 633 & 1\,253 & 5\,481 & \resultok & 5.71 & 8.1 & 144 & 829 & 10\,366 \\
  \quad Thm.~5.7 & \resultok & 55.76 & 145\phantom{.0} & 594 & 6\,570 & 6\,058 & \resultok & 19.18 & 42\phantom{.0} & 80 & 2\,040 & 11\,498 \\
  \quad Thm.~6.3 & \resultok & 18.02 & 34\phantom{.0} & 522 & 2\,672 & 4\,187 & \resultok & 16.33 & 30\phantom{.0} & 72 & 2\,925 & 8\,835 \\
  \multicolumn{13}{@{}l}{\citet{arenas2025volume}} \\*
  \quad Thm.~6.1 & \resultok & 16.68 & 24\phantom{.0} & 1\,243 & 2\,426 & 5\,581 & \resultok & 7.65 & 11\phantom{.0} & 177 & 1\,160 & 10\,416 \\
  \quad Thm.~7.2 & \resultok & 17.33 & 30\phantom{.0} & 935 & 1\,974 & 7\,014 & \resultok & 4.06 & 4.1 & 197 & 468 & 9\,395 \\
  \multicolumn{13}{@{}l}{\citet{artale2025monadic}} \\*
  \quad Thm.~4 (first claim) & \resultok & 31.58\makebox[0pt][l]{$^{\ddagger}$} & 68\phantom{.0} & 1\,403 & 4\,085 & 12\,089 & \resultok & 19.92 & 41\phantom{.0} & 216 & 3\,715 & 14\,236 \\
  \quad Thm.~4 (second claim) & \resultok & 34.76\makebox[0pt][l]{$^{\ddagger}$} & 78\phantom{.0} & 1\,357 & 5\,146 & 5\,874 & \resultok & 44.12 & 130\phantom{.0} & 196 & 6\,555 & 25\,626 \\
  \quad Lem.~6 (second sentence) & \hyperref[fnd:icdt31-lem6]{\resulterr} & 12.03 & 16\phantom{.0} & 1\,507 &  &  & \hyperref[fnd:icdt31-lem6]{\resulterr} & 7.04\makebox[0pt][l]{$^{\ddagger}$} & 5.8 & 510 &  &  \\
  \quad Lem.~14 & \hyperref[fnd:icdt31-lem14]{\resulterr} & 12.36\makebox[0pt][l]{$^{\ddagger}$} & 15\phantom{.0} & 1\,191 &  &  & \hyperref[blk:logspace]{\resultblocked} &  &  &  &  &  \\
  \quad Lem.~17 & \resultok & 28.25\makebox[0pt][l]{$^{\ddagger}$} & 57\phantom{.0} & 937 & 4\,352 & 11\,023 & \resultok & 11.18 & 20\phantom{.0} & 185 & 1\,925 & 10\,067 \\
  \multicolumn{13}{@{}l}{\citet{baccaert2026makespan}} \\*
  \quad Thm.~10 & \hyperref[fnd:icdt10-thm10]{\resultfix} & 15.14 & 28\phantom{.0} & 1\,211 & 1\,447 & 4\,858 & \hyperref[fnd:icdt10-thm10]{\resultfix} & 6.44\makebox[0pt][l]{$^{\ddagger}$} & 8.5 & 172 & 1\,128 & 9\,439 \\
  \quad Prop.~11 & \resultok & 4.41 & 5.7 & 465 & 352 & 4\,758 & \resultok & 2.31 & 2.2 & 68 & 234 & 7\,991 \\
  \multicolumn{13}{@{}l}{\citet{barcelo2025neighbors}} \\*
  \quad Thm.~4.1(1) & \resultok & 14.03 & 24\phantom{.0} & 1\,263 & 1\,309 & 5\,009 & \resultok & 4.79 & 5.4 & 131 & 725 & 9\,979 \\
  \quad Thm.~4.1(2) & \hyperref[fnd:pods3725234-thm41-2]{\resultfix} & 12.79 & 22\phantom{.0} & 772 & 1\,169 & 4\,848 & \hyperref[fnd:pods3725234-thm41-2]{\resultfix} & 7.43 & 11\phantom{.0} & 117 & 1\,318 & 9\,148 \\
  \quad Thm.~6.1 & \resultok & 64.17 & 181\phantom{.0} & 1\,214 & 8\,143 & 8\,079 & \resultok & 10.60 & 17\phantom{.0} & 143 & 2\,129 & 11\,830 \\
  \quad Thm.~7.1 & \resultok & 12.96 & 20\phantom{.0} & 921 & 1\,461 & 4\,926 & \resultok & 9.16 & 16\phantom{.0} & 98 & 1\,422 & 9\,411 \\
  \quad Thm.~7.4 (for $k$-Check Sufficient Reason) & \hyperref[fnd:pods3725234-thm74check]{\resultfix} & 10.46 & 16\phantom{.0} & 976 & 1\,064 & 4\,907 & \hyperref[fnd:pods3725234-thm74check]{\resultfix} & 8.48 & 14\phantom{.0} & 114 & 1\,461 & 9\,161 \\
  \quad Thm.~7.4 (for $k$-Minimal Sufficient Reason) & \hyperref[fnd:pods3725234-thm74minimal]{\resultfix} & 14.21 & 24\phantom{.0} & 1\,141 & 1\,414 & 4\,777 & \hyperref[fnd:pods3725234-thm74minimal]{\resultfix} & 11.22 & 19\phantom{.0} & 100 & 1\,520 & 9\,158 \\
  \quad Prop.~9.1 & \resultok & 12.24 & 20\phantom{.0} & 782 & 1\,241 & 4\,856 & \resultok & 3.94 & 4.9 & 70 & 617 & 9\,781 \\
  \multicolumn{13}{@{}l}{\citet{bell2025fcdatalog}} \\*
  \quad Thm.~3.1 & \resultok & 56.63\makebox[0pt][l]{$^{\ddagger}$} & 149\phantom{.0} & 2\,132 & 7\,826 & 15\,244 & \resultok & 16.09 & 32\phantom{.0} & 248 & 3\,272 & 8\,469 \\
  \quad Thm.~3.5 (for combined complexity) & \resultok & 63.10\makebox[0pt][l]{$^{\ddagger}$} & 179\phantom{.0} & 1\,550 & 8\,281 & 4\,622 & \resultok & 16.33 & 35\phantom{.0} & 274 & 3\,102 & 14\,183 \\
  \quad Thm.~3.5 (for expression complexity) & \resultok & 46.81\makebox[0pt][l]{$^{\ddagger}$} & 112\phantom{.0} & 2\,342 & 6\,234 & 8\,076 & \resultok & 16.98 & 41\phantom{.0} & 231 & 2\,548 & 13\,486 \\
  \quad Thm.~3.21 & \hyperref[fnd:icdt29-thm321]{\resulterr} & 14.07\makebox[0pt][l]{$^{\ddagger}$} & 17\phantom{.0} & 1\,631 &  &  & \hyperref[fnd:icdt29-thm321]{\resulterr} & 7.38\makebox[0pt][l]{$^{\ddagger}$} & 6.6 & 570 &  &  \\
  \multicolumn{13}{@{}l}{\citet{bienvenu2025shapley}} \\*
  \quad Thm.~5.6 & \hyperref[blk:reversible]{\resultblocked} &  &  &  &  &  & \resultok & 23.00 & 48\phantom{.0} & 175 & 4\,228 & 20\,444 \\
  \quad Thm.~6.3 (first sentence) & \resultok & 16.03 & 27\phantom{.0} & 1\,464 & 1\,087 & 8\,953 & \resultok & 6.45 & 8.9 & 203 & 984 & 20\,405 \\
  \quad Thm.~6.3 (second sentence) & \resultok & 14.82 & 26\phantom{.0} & 1\,034 & 966 & 7\,306 & \resultok & 6.45 & 9.6 & 243 & 620 & 20\,550 \\
  \quad Cor.~6.4 & \hyperref[blk:reversible]{\resultblocked} &  &  &  &  &  & \resultok & 7.36 & 9.8 & 238 & 777 & 20\,294 \\
  \quad Prop.~7.3 & \hyperref[blk:multicall]{\resultblocked} & 10.47\makebox[0pt][l]{$^{\ddagger}$} & 14\phantom{.0} & 914 &  &  & \resultok & 12.01\makebox[0pt][l]{$^{\ddagger}$} & 21\phantom{.0} & 429 & 1\,556 & 17\,388 \\
  \multicolumn{13}{@{}l}{\citet{bienvenu2026negation}} \\*
  \quad Prop.~4.15 & \hyperref[blk:multicall]{\resultblocked} & 7.81 & 8.9 & 882 &  &  & \resultok & 16.92 & 39\phantom{.0} & 162 & 2\,368 & 17\,889 \\
  \multicolumn{13}{@{}l}{\citet{buzzega2025subsequence}} \\*
  \quad Thm.~1.1 & \resultok & 28.24\makebox[0pt][l]{$^{\ddagger}$} & 57\phantom{.0} & 1\,074 & 4\,721 & 4\,091 & \resultok & 7.29 & 11\phantom{.0} & 121 & 1\,122 & 11\,627 \\
  \quad Cor.~3 & \resultok & 15.23 & 24\phantom{.0} & 1\,122 & 1\,831 & 4\,087 & \resultok & 6.36 & 8.3 & 122 & 881 & 11\,494 \\
  \quad Cor.~6 & \hyperref[fnd:pods3725252-cor6]{\resultfix} & 18.04 & 30\phantom{.0} & 603 & 3\,054 & 6\,351 & \hyperref[fnd:pods3725252-cor6]{\resultfix} & 11.01 & 20\phantom{.0} & 55 & 1\,881 & 10\,054 \\
  \multicolumn{13}{@{}l}{\citet{calautti2024provenance}} \\*
  \quad Thm.~3.4(1) & \resultok & 18.50\makebox[0pt][l]{$^{\ddagger}$} & 33\phantom{.0} & 855 & 2\,179 & 5\,661 & \resultok & 14.24 & 28\phantom{.0} & 200 & 2\,326 & 17\,175 \\
  \quad Thm.~3.4(2) & \resultok & 20.16\makebox[0pt][l]{$^{\ddagger}$} & 33\phantom{.0} & 1\,283 & 2\,632 & 5\,903 & \resultok & 30.22 & 79\phantom{.0} & 204 & 4\,451 & 25\,271 \\
  \quad Thm.~3.6(1) & \resultok & 50.72\makebox[0pt][l]{$^{\ddagger}$} & 132\phantom{.0} & 1\,352 & 6\,351 & 6\,773 & \resultok & 17.40 & 39\phantom{.0} & 157 & 3\,007 & 10\,444 \\
  \quad Thm.~3.6(2) & \resultok & 53.68\makebox[0pt][l]{$^{\ddagger}$} & 136\phantom{.0} & 1\,775 & 7\,862 & 8\,577 & \resultok & 27.67 & 67\phantom{.0} & 172 & 4\,296 & 13\,815 \\
  \quad Thm.~3.6(3) & \resultok & 23.10\makebox[0pt][l]{$^{\ddagger}$} & 39\phantom{.0} & 1\,496 & 2\,485 & 7\,051 & \resultok & 11.93 & 22\phantom{.0} & 193 & 2\,155 & 10\,141 \\
  \quad Thm.~3.6(4) & \resultok & 40.34\makebox[0pt][l]{$^{\ddagger}$} & 91\phantom{.0} & 1\,156 & 5\,468 & 6\,670 & \resultok & 16.81 & 35\phantom{.0} & 187 & 2\,886 & 9\,936 \\
  \multicolumn{13}{@{}l}{\citet{comer2026missing}} \\*
  \quad Cor.~4.3(2) & \hyperref[blk:datalog]{\resultblocked} & 11.94\makebox[0pt][l]{$^{\ddagger}$} & 20\phantom{.0} & 1\,301 &  &  & \resultok & 32.96 & 83\phantom{.0} & 334 & 5\,788 & 11\,068 \\
  \quad Cor.~4.3(3) & \resultok & 25.40\makebox[0pt][l]{$^{\ddagger}$} & 44\phantom{.0} & 1\,947 & 3\,106 & 1\,995 & \resultok & 4.39 & 4.2 & 240 & 725 & 1\,052 \\
  \quad Thm.~4.6(1) & \resultok & 13.47\makebox[0pt][l]{$^{\ddagger}$} & 17\phantom{.0} & 1\,111 & 930 & 5\,100 & \resultok & 4.06 & 4.9 & 131 & 547 & 9\,268 \\
  \multicolumn{13}{@{}l}{\citet{fattebert2026adorned}} \\*
  \quad Thm.~5.11 & \hyperref[fnd:pods97-thm511]{\resultfix} & 15.85 & 26\phantom{.0} & 962 & 1\,718 & 6\,329 & \hyperref[fnd:pods97-thm511]{\resultfix} & 7.97 & 11\phantom{.0} & 175 & 1\,133 & 8\,243 \\
  \multicolumn{13}{@{}l}{\citet{figueira2025minimizing}} \\*
  \quad Prop.~3.3 & \hyperref[blk:automata]{\resultblocked} & 11.77\makebox[0pt][l]{$^{\ddagger}$} & 17\phantom{.0} & 1\,775 &  &  & \hyperref[blk:automata]{\resultblocked} & 5.96\makebox[0pt][l]{$^{\ddagger}$} & 4.8 & 468 &  &  \\
  \quad Prop.~3.10 & \resultok & 50.05 & 131\phantom{.0} & 929 & 6\,912 & 56\,074 & \hyperref[blk:automata]{\resultblocked}\makebox[0pt][l]{\hyperref[tab:repeats]{$^{\dagger}$}} & 3.31 & 2.9 & 217 &  &  \\
  \quad Cor.~5.4 & \hyperref[blk:automata]{\resultblocked} & 12.02\makebox[0pt][l]{$^{\ddagger}$} & 16\phantom{.0} & 2\,010 &  &  & \hyperref[blk:automata]{\resultblocked} & 2.76 & 2.0 & 293 &  &  \\
  \quad Thm.~5.5 & \hyperref[blk:automata]{\resultblocked} & 13.35\makebox[0pt][l]{$^{\ddagger}$} & 19\phantom{.0} & 1\,574 &  &  & \hyperref[blk:automata]{\resultblocked} & 5.44\makebox[0pt][l]{$^{\ddagger}$} & 5.1 & 566 &  &  \\
  \quad Prop.~6.1 & \resultok & 55.80 & 154\phantom{.0} & 1\,212 & 7\,820 & 57\,179 & \resultok & 31.75 & 90\phantom{.0} & 187 & 4\,543 & 6\,559 \\
  \quad Thm.~6.2 (first sentence) & \resultok & 46.52 & 113\phantom{.0} & 1\,543 & 6\,795 & 57\,158 & \resultok & 41.93 & 121\phantom{.0} & 184 & 5\,815 & 6\,965 \\
  \quad Thm.~6.2 (second sentence) & \resultok & 43.35 & 112\phantom{.0} & 904 & 6\,436 & 57\,144 & \resultok & 30.25 & 77\phantom{.0} & 174 & 4\,877 & 6\,568 \\
  \quad Cor.~6.4(1) & \hyperref[blk:automata]{\resultblocked} & 7.77\makebox[0pt][l]{$^{\ddagger}$} & 7.9 & 919 &  &  & \resultok & 31.24\makebox[0pt][l]{$^{\ddagger}$} & 74\phantom{.0} & 593 & 3\,947 & 5\,463 \\
  \quad Cor.~6.4(2) & \resultok & 29.66\makebox[0pt][l]{$^{\ddagger}$} & 56\phantom{.0} & 1\,896 & 3\,381 & 8\,293 & \resultok & 16.78\makebox[0pt][l]{$^{\ddagger}$} & 31\phantom{.0} & 474 & 2\,694 & 11\,525 \\
  \quad Cor.~6.4(3) & \hyperref[fnd:pods3725237-cor64c]{\resultfix} & 32.90 & 65\phantom{.0} & 2\,351 & 3\,965 & 5\,239 & \hyperref[fnd:pods3725237-cor64c]{\resultfix} & 14.99 & 28\phantom{.0} & 255 & 1\,891 & 9\,503 \\
  \quad Thm.~7.2 (lower bounds) & \resultok & 56.14 & 147\phantom{.0} & 1\,804 & 7\,572 & 57\,151 & \hyperref[blk:automata]{\resultblocked}\makebox[0pt][l]{\hyperref[tab:repeats]{$^{\dagger}$}} & 3.00 & 2.3 & 168 &  &  \\
  \multicolumn{13}{@{}l}{\citet{figueira2026gql}} \\*
  \quad Thm.~3.3 & \resultok & 23.22 & 47\phantom{.0} & 832 & 3\,651 & 7\,687 & \resultok & 31.43 & 80\phantom{.0} & 217 & 5\,177 & 25\,227 \\
  \quad Thm.~4.3 (for restrictor-free queries) & \hyperref[blk:reals]{\resultblocked} & 9.82 & 14\phantom{.0} & 820 &  &  & \hyperref[blk:reals]{\resultblocked} & 4.66 & 4.1 & 224 &  &  \\
  \multicolumn{13}{@{}l}{\citet{francis2026determinacy}} \\*
  \quad Thm.~1 & \resultok & 21.45 & 38\phantom{.0} & 1\,681 & 3\,008 & 8\,292 & \resultok & 19.42 & 44\phantom{.0} & 204 & 3\,007 & 12\,386 \\
  \multicolumn{13}{@{}l}{\citet{garcia2025event}} \\*
  \quad Thm.~5.4 & \resultok & 76.40\makebox[0pt][l]{$^{\ddagger}$} & 189\phantom{.0} & 3\,256 & 10\,346 & 12\,738 & \resultok & 45.83\makebox[0pt][l]{$^{\ddagger}$} & 131\phantom{.0} & 868 & 5\,837 & 14\,233 \\
  \multicolumn{13}{@{}l}{\citet{gerlach2025matching}} \\*
  \quad Thm.~3.13 & \resultok & 15.65 & 26\phantom{.0} & 1\,123 & 1\,698 & 4\,990 & \resultok & 10.19 & 18\phantom{.0} & 111 & 1\,618 & 8\,281 \\
  \multicolumn{13}{@{}l}{\citet{gottlob2026rewritability}} \\*
  \quad Lem.~9 & \hyperref[fnd:icdt21-lem9]{\resultfix} & 21.48 & 39\phantom{.0} & 1\,450 & 2\,798 & 5\,298 & \hyperref[fnd:icdt21-lem9]{\resultfix} & 8.20 & 12\phantom{.0} & 252 & 1\,335 & 8\,612 \\
  \multicolumn{13}{@{}l}{\citet{grohe2026neural}} \\*
  \quad Thm.~6.2 & \resultok & 15.82 & 29\phantom{.0} & 1\,151 & 1\,725 & 6\,245 & \resultok & 5.21 & 6.0 & 132 & 777 & 8\,740 \\
  \multicolumn{13}{@{}l}{\citet{guagliardo2025external}} \\*
  \quad Prop.~18(3) (for effective safety) & \resultok & 37.16\makebox[0pt][l]{$^{\ddagger}$} & 75\phantom{.0} & 2\,649 & 4\,797 & 19\,320 & \resultok & 4.46 & 3.4 & 164 & 813 & 1\,018 \\
  \quad Prop.~18(3) (for safety) & \resultok & 41.54\makebox[0pt][l]{$^{\ddagger}$} & 91\phantom{.0} & 2\,980 & 4\,143 & 2\,075 & \resultok & 4.18 & 3.8 & 210 & 628 & 1\,018 \\
  \quad Prop.~18(3) (for testability) & \resultok & 30.05\makebox[0pt][l]{$^{\ddagger}$} & 63\phantom{.0} & 2\,006 & 3\,600 & 2\,020 & \resultok & 5.85 & 6.7 & 141 & 962 & 1\,765 \\
  \multicolumn{13}{@{}l}{\citet{hanisch2026filtering}} \\*
  \quad Prop.~15 & \hyperref[blk:h10]{\resultblocked} & 10.91\makebox[0pt][l]{$^{\ddagger}$} & 14\phantom{.0} & 1\,788 &  &  & \resultok & 7.47 & 7.9 & 138 & 1\,211 & 0 \\
  \multicolumn{13}{@{}l}{\citet{im2025degree}} \\*
  \quad Thm.~1.4 & \resultok & 10.21 & 15\phantom{.0} & 765 & 1\,040 & 4\,381 & \resultok & 8.23\makebox[0pt][l]{$^{\ddagger}$} & 11\phantom{.0} & 322 & 774 & 11\,650 \\
  \quad Lem.~6.1 (first sentence) & \resultok & 19.74 & 19\phantom{.0} & 1\,132 & 954 & 5\,048 & \resultok & 5.77 & 8.6 & 175 & 823 & 9\,730 \\
  \quad Lem.~6.1 (second sentence) & \resultok & 17.59 & 29\phantom{.0} & 851 & 2\,679 & 4\,542 & \resultok & 7.97\makebox[0pt][l]{$^{\ddagger}$} & 13\phantom{.0} & 272 & 1\,074 & 9\,887 \\
  \multicolumn{13}{@{}l}{\citet{kaminsky2025metric}} \\*
  \quad Prop.~17 (first sentence) & \resultok & 29.07\makebox[0pt][l]{$^{\ddagger}$} & 58\phantom{.0} & 1\,712 & 3\,157 & 6\,684 & \resultok & 6.84 & 12\phantom{.0} & 187 & 908 & 13\,242 \\
  \quad Prop.~17 (case 1) & \resultok & 12.70 & 20\phantom{.0} & 1\,233 & 1\,317 & 5\,542 & \resultok & 4.26 & 5.3 & 166 & 502 & 12\,230 \\
  \quad Prop.~17 (case 2) & \resultok & 12.99 & 19\phantom{.0} & 1\,532 & 930 & 4\,118 & \resultok & 4.77 & 6.3 & 181 & 506 & 8\,105 \\
  \multicolumn{13}{@{}l}{\citet{khalfioui2024range}} \\*
  \quad Lem.~7.2 & \resultok & 13.92 & 22\phantom{.0} & 1\,299 & 1\,345 & 6\,037 & \resultok & 8.19 & 10\phantom{.0} & 161 & 1\,382 & 16\,536 \\
  \quad Lem.~7.3 & \hyperref[fnd:pods3695836-lem73]{\resulterr} & 7.87 & 9.3 & 787 &  &  & \hyperref[fnd:pods3695836-lem73]{\resulterr} & 3.48 & 2.4 & 213 &  &  \\
  \quad Thm.~7.9 & \resultok & 12.91 & 21\phantom{.0} & 1\,237 & 1\,162 & 6\,109 & \resultok & 5.34 & 7.3 & 160 & 677 & 12\,171 \\
  \multicolumn{13}{@{}l}{\citet{khamis2025hierarchical}} \\*
  \quad Thm.~4.4 & \resultok & 16.34 & 30\phantom{.0} & 1\,146 & 1\,468 & 4\,641 & \resultok & 11.87 & 22\phantom{.0} & 174 & 1\,958 & 9\,827 \\
  \multicolumn{13}{@{}l}{\citet{kolaitis2025annotated}} \\*
  \quad Cor.~5.2(1) & \resultok & 22.31\makebox[0pt][l]{$^{\ddagger}$} & 36\phantom{.0} & 1\,498 & 2\,574 & 1\,811 & \hyperref[blk:logspace]{\resultblocked} &  &  &  &  &  \\
  \quad Cor.~5.2(2) & \resultok & 22.23 & 38\phantom{.0} & 741 & 3\,194 & 4\,081 & \resultok & 8.79 & 10\phantom{.0} & 113 & 1\,304 & 8\,887 \\
  \multicolumn{13}{@{}l}{\citet{marcinkowski2025bag}} \\*
  \quad Thm.~2 & \hyperref[blk:h10]{\resultblocked}\makebox[0pt][l]{\hyperref[tab:repeats]{$^{\dagger}$}} & 10.77 & 19\phantom{.0} & 1\,386 &  &  & \resultok & 11.17 & 14\phantom{.0} & 112 & 2\,949 & 986 \\
  \quad Thm.~3 & \hyperref[blk:h10]{\resultblocked} & 7.82\makebox[0pt][l]{$^{\ddagger}$} & 10\phantom{.0} & 698 &  &  & \hyperref[blk:h10]{\resultblocked} & 2.51 & 1.5 & 118 &  &  \\
  \quad Cor.~4 & \hyperref[blk:h10]{\resultblocked} & 6.73 & 7.9 & 1\,027 &  &  & \hyperref[fnd:pods275-cor4]{\resultfix} & 16.12 & 31\phantom{.0} & 71 & 2\,609 & 0 \\
  \quad Cor.~5 & \hyperref[blk:h10]{\resultblocked} & 6.41 & 8.0 & 749 &  &  & \hyperref[blk:h10]{\resultblocked} & 3.05 & 1.9 & 115 &  &  \\
  \multicolumn{13}{@{}l}{\citet{neider2025tree}} \\*
  \quad Thm.~4(1) & \resultok & 27.53\makebox[0pt][l]{$^{\ddagger}$} & 48\phantom{.0} & 1\,721 & 3\,251 & 4\,863 & \resultok & 14.37\makebox[0pt][l]{$^{\ddagger}$} & 22\phantom{.0} & 548 & 1\,853 & 9\,644 \\
  \quad Thm.~4(2) & \hyperref[fnd:icdt24-thm4b]{\resulterr} & 14.52\makebox[0pt][l]{$^{\ddagger}$} & 16\phantom{.0} & 2\,175 &  &  & \hyperref[fnd:icdt24-thm4b]{\resulterr} & 6.91\makebox[0pt][l]{$^{\ddagger}$} & 5.6 & 440 &  &  \\
  \quad Prop.~5 & \resultok & 16.29\makebox[0pt][l]{$^{\ddagger}$} & 22\phantom{.0} & 1\,512 & 1\,627 & 4\,855 & \resultok & 7.77\makebox[0pt][l]{$^{\ddagger}$} & 9.3 & 289 & 1\,051 & 8\,950 \\
  \quad Prop.~7 & \hyperref[fnd:icdt24-prop7]{\resulterr} & 13.71\makebox[0pt][l]{$^{\ddagger}$} & 15\phantom{.0} & 1\,664 &  &  & \hyperref[fnd:icdt24-prop7]{\resulterr} & 8.79\makebox[0pt][l]{$^{\ddagger}$} & 3.7 & 376 &  &  \\
  \quad Prop.~12 & \resultok & 28.81\makebox[0pt][l]{$^{\ddagger}$} & 51\phantom{.0} & 1\,718 & 3\,944 & 4\,883 & \resultok & 18.00\makebox[0pt][l]{$^{\ddagger}$} & 35\phantom{.0} & 689 & 2\,430 & 11\,817 \\
  \quad Thm.~14 & \resultok & 22.16\makebox[0pt][l]{$^{\ddagger}$} & 37\phantom{.0} & 2\,115 & 1\,653 & 4\,814 & \resultok & 7.12\makebox[0pt][l]{$^{\ddagger}$} & 8.0 & 422 & 619 & 11\,211 \\
  \multicolumn{13}{@{}l}{\citet{oriol2026containment}} \\*
  \quad Thm.~25 & \resultok & 25.16\makebox[0pt][l]{$^{\ddagger}$} & 46\phantom{.0} & 1\,136 & 3\,588 & 14\,114 & \resultok & 14.61 & 28\phantom{.0} & 117 & 2\,484 & 6\,323 \\
  \quad Cor.~26 & \hyperref[fnd:icdt23-cor26]{\resulterr} & 7.54 & 9.6 & 889 &  &  & \hyperref[blk:fitting]{\resultblocked} & 4.08\makebox[0pt][l]{$^{\ddagger}$} & 2.9 & 378 &  &  \\
  \quad Thm.~27 & \resultok & 14.38 & 22\phantom{.0} & 1\,125 & 1\,318 & 4\,785 & \resultok & 5.30 & 6.4 & 157 & 735 & 8\,561 \\
  \quad Thm.~30 & \hyperref[fnd:icdt23-thm30]{\resultfix} & 29.60 & 66\phantom{.0} & 1\,116 & 3\,949 & 4\,812 & \hyperref[fnd:icdt23-thm30]{\resultfix} & 15.74 & 32\phantom{.0} & 184 & 2\,759 & 8\,755 \\
  \multicolumn{13}{@{}l}{\citet{rotschield2025expressiveness}} \\*
  \quad Cor.~6.4 & \resultok & 33.89 & 78\phantom{.0} & 807 & 4\,979 & 7\,829 & \resultok & 30.56 & 74\phantom{.0} & 166 & 5\,336 & 25\,751 \\
  \multicolumn{13}{@{}l}{\citet{standke2025shapley}} \\*
  \quad Thm.~3.3 & \hyperref[blk:multicall]{\resultblocked} & 11.86\makebox[0pt][l]{$^{\ddagger}$} & 14\phantom{.0} & 1\,100 &  &  & \resultok & 15.34 & 28\phantom{.0} & 151 & 1\,941 & 15\,428 \\
  \quad Thm.~4.1(2) & \hyperref[blk:multicall]{\resultblocked} & 8.32\makebox[0pt][l]{$^{\ddagger}$} & 7.8 & 674 &  &  & \resultok & 18.88 & 46\phantom{.0} & 196 & 2\,322 & 23\,659 \\
  \quad Thm.~5.1(2) & \hyperref[blk:multicall]{\resultblocked} & 10.72\makebox[0pt][l]{$^{\ddagger}$} & 14\phantom{.0} & 1\,006 &  &  & \hyperref[blk:interpolation]{\resultblocked}\makebox[0pt][l]{\hyperref[tab:repeats]{$^{\dagger}$}} & 5.48 & 6.0 & 181 &  &  \\
  \quad Lem.~5.4 & \hyperref[blk:multicall]{\resultblocked} & 6.47 & 5.8 & 750 &  &  & \resultok & 15.81 & 35\phantom{.0} & 175 & 2\,182 & 23\,645 \\
  \quad Thm.~6.1(2) & \hyperref[fnd:pods284-thm61]{\resulterr} & 8.91 & 13\phantom{.0} & 987 &  &  & \hyperref[fnd:pods284-thm61]{\resulterr} & 3.33 & 3.0 & 262 &  &  \\
  \quad Cor.~7.2 & \hyperref[blk:multicall]{\resultblocked} & 10.71\makebox[0pt][l]{$^{\ddagger}$} & 14\phantom{.0} & 1\,200 &  &  & \hyperref[blk:interpolation]{\resultblocked}\makebox[0pt][l]{\hyperref[tab:repeats]{$^{\dagger}$}} & 3.73 & 3.2 & 133 &  &  \\
  \multicolumn{13}{@{}l}{\citet{standke2026ranking}} \\*
  \quad Thm.~9 & \resultok & 12.02 & 20\phantom{.0} & 696 & 1\,434 & 7\,625 & \resultok & 5.50 & 8.0 & 114 & 871 & 17\,030 \\
  \quad Cor.~11 & \resultok & 16.24 & 26\phantom{.0} & 1\,135 & 2\,078 & 7\,599 & \resultok & 7.27 & 10\phantom{.0} & 161 & 1\,070 & 10\,588 \\
  \quad Thm.~12 & \hyperref[fnd:icdt7-thm12]{\resultfix} & 10.91 & 16\phantom{.0} & 1\,353 & 565 & 6\,396 & \hyperref[fnd:icdt7-thm12]{\resultfix} & 6.59 & 8.8 & 86 & 969 & 9\,751 \\
  \quad Thm.~12 (first claim, with k as a parameter) & \resultok & 11.28 & 19\phantom{.0} & 1\,136 & 603 & 6\,400 & \resultok & 9.74\makebox[0pt][l]{$^{\ddagger}$} & 16\phantom{.0} & 214 & 1\,043 & 9\,705 \\
  \quad Thm.~16 & \resultok & 19.44 & 31\phantom{.0} & 1\,273 & 2\,035 & 6\,393 & \resultok & 13.65 & 21\phantom{.0} & 85 & 2\,202 & 20\,322 \\
  \quad Lem.~20 & \hyperref[blk:multicall]{\resultblocked} & 6.68 & 7.7 & 932 &  &  & \resultok & 4.41 & 5.4 & 110 & 617 & 20\,564 \\
  \quad Lem.~21 & \hyperref[blk:multicall]{\resultblocked} & 6.80 & 5.8 & 634 &  &  & \resultok & 9.44 & 19\phantom{.0} & 118 & 870 & 15\,315 \\
  \multicolumn{13}{@{}l}{\citet{suciu2025saturation}} \\*
  \quad Thm.~33 & \resultok & 30.15\makebox[0pt][l]{$^{\ddagger}$} & 57\phantom{.0} & 2\,105 & 4\,190 & 19\,192 & \resultok & 5.66 & 5.0 & 192 & 1\,265 & 1\,274 \\
  \multicolumn{13}{@{}l}{\citet{tencate2025repairs}} \\*
  \quad Cor.~4.7(1) (first sentence) & \resultok & 34.56\makebox[0pt][l]{$^{\ddagger}$} & 74\phantom{.0} & 1\,445 & 5\,144 & 50\,132 & \hyperref[blk:nexp]{\resultblocked} & 2.74 & 1.9 & 205 &  &  \\
  \quad Cor.~4.7(1) (second sentence) & \resultok & 22.94 & 45\phantom{.0} & 712 & 4\,250 & 5\,025 & \resultok & 5.79 & 6.7 & 236 & 906 & 9\,567 \\
  \quad Cor.~4.7(2) (first sentence) & \resultok & 44.15 & 97\phantom{.0} & 2\,008 & 6\,728 & 48\,740 & \hyperref[blk:nexp]{\resultblocked} & 4.32\makebox[0pt][l]{$^{\ddagger}$} & 3.4 & 501 &  &  \\
  \quad Cor.~4.7(2) (second sentence) & \resultok & 35.52\makebox[0pt][l]{$^{\ddagger}$} & 79\phantom{.0} & 1\,609 & 4\,312 & 4\,330 & \resultok & 8.80 & 12\phantom{.0} & 238 & 1\,505 & 9\,279 \\
  \quad Cor.~4.15(1) & \hyperref[fnd:icdt15-cor415-1]{\resulterr} & 10.83\makebox[0pt][l]{$^{\ddagger}$} & 15\phantom{.0} & 1\,576 &  &  & \hyperref[fnd:icdt15-cor415-1]{\resulterr} & 3.43\makebox[0pt][l]{$^{\ddagger}$} & 2.4 & 214 &  &  \\
  \quad Cor.~4.15(2) & \resultok & 21.42\makebox[0pt][l]{$^{\ddagger}$} & 40\phantom{.0} & 1\,515 & 2\,236 & 4\,322 & \resultok & 3.34 & 2.9 & 166 & 239 & 8\,718 \\
  \quad Prop.~5.7 (first sentence) & \resultok & 22.78 & 40\phantom{.0} & 1\,503 & 2\,749 & 4\,732 & \resultok & 11.98 & 23\phantom{.0} & 183 & 1\,654 & 9\,780 \\
  \quad Prop.~5.7 (second sentence) & \resultok & 17.98 & 31\phantom{.0} & 1\,454 & 2\,048 & 4\,594 & \resultok & 4.93 & 5.7 & 152 & 822 & 9\,677 \\
  \quad Thm.~5.15(1) (first sentence) & \resultok & 40.65 & 90\phantom{.0} & 1\,913 & 4\,711 & 5\,311 & \resultok & 17.68 & 40\phantom{.0} & 187 & 3\,150 & 11\,132 \\
  \quad Thm.~5.15(2) (first sentence) & \resultok & 34.10 & 76\phantom{.0} & 1\,767 & 4\,441 & 48\,789 & \hyperref[blk:nexp]{\resultblocked} & 2.91 & 2.1 & 176 &  &  \\
  \quad Thm.~5.15(2) (first sentence, for generalizations) & \resultok & 41.76\makebox[0pt][l]{$^{\ddagger}$} & 99\phantom{.0} & 1\,489 & 5\,473 & 51\,265 & \hyperref[blk:nexp]{\resultblocked} & 2.59 & 1.9 & 188 &  &  \\
  \quad Thm.~5.15(2) (first sentence, for specializations) & \hyperref[blk:fitting]{\resultblocked} & 8.24 & 10\phantom{.0} & 1\,341 &  &  & \hyperref[blk:nexp]{\resultblocked} & 3.09 & 2.6 & 189 &  &  \\
  \quad Thm.~5.15(2) (second sentence) & \resultok & 33.92 & 80\phantom{.0} & 742 & 4\,705 & 5\,086 & \resultok & 9.50 & 14\phantom{.0} & 209 & 1\,561 & 9\,018 \\
  \quad Thm.~5.15(2) (second sentence, for specializations) & \hyperref[fnd:icdt15-thm515-2b-spec]{\resulterr} & 6.23 & 6.7 & 624 &  &  & \hyperref[fnd:icdt15-thm515-2b-spec]{\resulterr} & 3.00 & 2.2 & 209 &  &  \\
  \quad Thm.~5.15(3) & \resultok & 55.48 & 146\phantom{.0} & 762 & 8\,075 & 5\,492 & \resultok & 20.03 & 41\phantom{.0} & 208 & 3\,989 & 11\,056 \\
  \quad Thm.~5.15(3) (for generalizations) & \hyperref[blk:fitting]{\resultblocked}\makebox[0pt][l]{\hyperref[tab:repeats]{$^{\dagger}$}} & 18.56\makebox[0pt][l]{$^{\ddagger}$} & 26\phantom{.0} & 1\,784 &  &  & \resultok & 19.51 & 41\phantom{.0} & 168 & 3\,640 & 10\,677 \\
  \quad Thm.~5.15(3) (for specializations) & \hyperref[blk:fitting]{\resultblocked} & 8.39\makebox[0pt][l]{$^{\ddagger}$} & 11\phantom{.0} & 811 &  &  & \resultok & 20.29 & 43\phantom{.0} & 208 & 3\,572 & 10\,944 \\
  \quad Prop.~5.21 & \resultok & 19.92 & 35\phantom{.0} & 1\,509 & 2\,321 & 4\,972 & \resultok & 5.79 & 8.1 & 162 & 890 & 9\,395 \\
\end{longtable}}

\section{Repeats of the Proof Runs That Ended Out of Reach}
\label{sec:apx:repeats}

Table~\ref{tab:repeats} lists the repeats of Section~\ref{sec:differ}: for each result that was deemed out of reach in a setting but is still statable there, a second proof run on the same statement, with the same prompt and the same files as the first. They are apart from the study, and no figure of Section~\ref{sec:results} or of Table~\ref{tab:all} takes them into account. For the first proof run and for its repeat, the table gives the cost in dollars and the duration in minutes, and, for a repeat that ends with a proof, the number of lines of the proof. Two of these proofs are of results not proved in the study runs, in either setting: Corollary~7.2 and Theorem~5.1, item~2, of~\citet{standke2025shapley}, with machines. Each contains the hardness result that the paper cites and that the report of the first run gave as out of reach (Appendix~\ref{sec:apx:blocked}); the cited work obtains it by interpolation over polynomially many oracle calls.

{\footnotesize\setlength{\tabcolsep}{4pt}
\begin{longtable}{@{}p{0.36\textwidth}lrr@{\hspace{1.5em}}crrr@{}}
  \caption{Repeats of the proof runs of the results out of reach, by setting (\resultok~proved, \resulterr~error found in the published proof, \resultblocked~out of reach again).}\label{tab:repeats}\\
  \toprule
  & & \multicolumn{2}{c}{First run} & \multicolumn{4}{c}{Repeat} \\
  Result & Setting & \$ & min & & \$ & min & proof \\
  \midrule
  \endfirsthead
  \toprule
  & & \multicolumn{2}{c}{First run} & \multicolumn{4}{c}{Repeat} \\
  Result & Setting & \$ & min & & \$ & min & proof \\
  \midrule
  \endhead
  \bottomrule
  \endfoot
  \multicolumn{8}{@{}l}{\citet{bienvenu2025shapley}} \\*
  \quad Prop.~7.3 & logic & 2.46 & 11 & \resultblocked & 1.84 & 7 &  \\
  \multicolumn{8}{@{}l}{\citet{bienvenu2026negation}} \\*
  \quad Prop.~4.15 & logic & 2.50 & 10 & \resultblocked & 2.52 & 9 &  \\
  \multicolumn{8}{@{}l}{\citet{comer2026missing}} \\*
  \quad Cor.~4.3(2) & logic & 1.44 & 4 & \resultblocked & 2.54 & 9 &  \\
  \multicolumn{8}{@{}l}{\citet{figueira2025minimizing}} \\*
  \quad Prop.~3.3 & logic & 1.07 & 3 & \resultblocked & 1.24 & 4 &  \\
  \quad Prop.~3.3 & machines & 3.01 & 12 & \resultblocked & 2.25 & 7 &  \\
  \quad Prop.~3.10 & machines & 1.59 & 4 & \resultok & 34.26 & 83 & 5\,626 \\
  \quad Cor.~5.4 & logic & 1.39 & 3 & \resultblocked & 1.10 & 3 &  \\
  \quad Cor.~5.4 & machines & 1.06 & 3 & \resultblocked & 1.04 & 2 &  \\
  \quad Thm.~5.5 & logic & 1.71 & 5 & \resultblocked & 1.39 & 3 &  \\
  \quad Thm.~5.5 & machines & 1.94 & 5 & \resultblocked & 1.98 & 7 &  \\
  \quad Cor.~6.4(1) & logic & 1.52 & 4 & \resultblocked & 1.76 & 5 &  \\
  \quad Thm.~7.2 (lower bounds) & machines & 1.01 & 2 & \resultok & 28.43 & 75 & 5\,476 \\
  \multicolumn{8}{@{}l}{\citet{figueira2026gql}} \\*
  \quad Thm.~4.3 (for restrictor-free queries) & logic & 1.55 & 4 & \resultblocked & 1.16 & 3 &  \\
  \quad Thm.~4.3 (for restrictor-free queries) & machines & 1.35 & 3 & \resultblocked & 1.19 & 2 &  \\
  \multicolumn{8}{@{}l}{\citet{hanisch2026filtering}} \\*
  \quad Prop.~15 & logic & 1.58 & 4 & \resultblocked & 0.98 & 3 &  \\
  \multicolumn{8}{@{}l}{\citet{marcinkowski2025bag}} \\*
  \quad Thm.~2 & logic & 1.82 & 4 & \resultok & 44.22 & 104 & 6\,210 \\
  \quad Thm.~3 & logic & 1.10 & 2 & \resultblocked & 1.10 & 2 &  \\
  \quad Thm.~3 & machines & 1.48 & 5 & \resultblocked & 0.87 & 3 &  \\
  \quad Cor.~4 & logic & 1.20 & 2 & \resultblocked & 0.98 & 2 &  \\
  \quad Cor.~5 & logic & 1.03 & 2 & \resultblocked & 0.93 & 2 &  \\
  \quad Cor.~5 & machines & 2.01 & 8 & \resultblocked & 1.39 & 5 &  \\
  \multicolumn{8}{@{}l}{\citet{oriol2026containment}} \\*
  \quad Cor.~26 & machines & 1.53 & 4 & \resulterr & 1.46 & 5 &  \\
  \multicolumn{8}{@{}l}{\citet{standke2025shapley}} \\*
  \quad Thm.~3.3 & logic & 2.57 & 10 & \resultblocked & 2.71 & 10 &  \\
  \quad Thm.~4.1(2) & logic & 2.42 & 9 & \resultblocked & 1.99 & 6 &  \\
  \quad Thm.~5.1(2) & logic & 1.41 & 4 & \resultblocked & 1.19 & 2 &  \\
  \quad Thm.~5.1(2) & machines & 2.74 & 7 & \resultok & 41.48 & 89 & 5\,521 \\
  \quad Lem.~5.4 & logic & 2.06 & 8 & \resultblocked & 3.66 & 14 &  \\
  \quad Cor.~7.2 & logic & 1.82 & 4 & \resultblocked & 1.47 & 5 &  \\
  \quad Cor.~7.2 & machines & 1.56 & 5 & \resultok & 21.76 & 58 & 3\,170 \\
  \multicolumn{8}{@{}l}{\citet{standke2026ranking}} \\*
  \quad Lem.~20 & logic & 2.06 & 7 & \resultblocked & 2.05 & 7 &  \\
  \quad Lem.~21 & logic & 3.12 & 14 & \resultblocked & 2.55 & 10 &  \\
  \multicolumn{8}{@{}l}{\citet{tencate2025repairs}} \\*
  \quad Cor.~4.7(1) (first sentence) & machines & 1.22 & 4 & \resultblocked & 0.91 & 2 &  \\
  \quad Cor.~4.7(2) (first sentence) & machines & 1.19 & 2 & \resultblocked & 1.15 & 3 &  \\
  \quad Thm.~5.15(2) (first sentence) & machines & 1.09 & 4 & \resultblocked & 1.11 & 4 &  \\
  \quad Thm.~5.15(2) (first sentence, for generalizations) & machines & 0.96 & 3 & \resultblocked & 1.22 & 3 &  \\
  \quad Thm.~5.15(2) (first sentence, for specializations) & logic & 1.23 & 3 & \resultblocked & 2.14 & 6 &  \\
  \quad Thm.~5.15(2) (first sentence, for specializations) & machines & 1.09 & 4 & \resultblocked & 1.12 & 3 &  \\
  \quad Thm.~5.15(3) (for generalizations) & logic & 6.59 & 25 & \resultok & 58.16 & 156 & 10\,275 \\
  \quad Thm.~5.15(3) (for specializations) & logic & 1.72 & 4 & \resultblocked & 1.54 & 4 &  \\
\end{longtable}}

\end{toappendix}

Mathlib's \decl{Computability} part has polynomial-time computable
functions and the many-one reducibility of computability theory, and the
Lean computer science library~\cite{cslib} adds Turing machines with
predicates for time-bounded computation; neither defines a complexity class
or a completeness result. \citet{gaeher2021cooklevin} prove Cook--Levin in
Rocq over the call-by-value $\lambda$-calculus, and
\citet{balbach2023cooklevin} in Isabelle/HOL over multi-tape Turing machines.
A collaborative development in Isabelle/HOL~\cite{polyreductions} proves
polynomial-time reductions between 26 problems, Karp's~21~among them, but leaves the
Cook--Levin theorem admitted. \Machlib~\cite{cslibfrontier}
also proves results out of our reach, such as the time hierarchy
theorem, since machines carry a clock.
The preprint on \ourlib~\cite{senellart2026descriptive} compares these
developments in more detail.

The Lax Lean Archive~\cite{laxarchive} collects Lean submissions that build
on one another.
Beside twenty submissions drawn from \ourlib~\cite{senellart2026lax}, it
holds some twenty entries on computational complexity
over machine models, by six
authors~\cite{bonnet2026lax,itzhaki2026lax,torunczyk2026lax,bojanczyk2026lax,kuperberg2026lax,dreier2026lax},
none older than September~2026 and almost all obtained with a language
model: classes and their inclusions, the Cook--Levin theorem and the
hardness of a dozen problems, inapproximability and undecidability results,
and the theorems of Fagin and of Immerman and Vardi proved against machines.
Several formalize a result of a recent research paper, which our study does
for two years of two conferences, with a common protocol and an account of
the cost. Formalpedia~\cite{formalpedia} collects Lean statements,
including a few dozen completeness and hardness statements,
most of them open.

First-order reductions have also been verified automatically,
without a proof assistant: \citet{grange2024cookbook} show that whether
a reduction given by gadget replacements, a fragment of quantifier-free
interpretations, is correct can be decided automatically for natural
subclasses.

Where database theory has been mechanized, it is for the semantics of query
languages, the equivalence of queries, and the correctness of engines.
\citet{ricciotti2022sql} and \citet{benzaken2019sql} formalize in Rocq the
semantics of SQL with null values, the latter with grouping, aggregates, and
nested subqueries, and relate it to a bag algebra; \citet{chu2017hottsql}
prove query rewritings correct over a semantics by annotated relations;
\citet{benzaken2021provenance} formalize semiring provenance for the positive
relational algebra; Datalog evaluation is certified in Rocq and in
Lean~\cite{benzaken2017datalog,tantow2025datalog}, and the theory of the chase
for existential rules is formalized in Lean~\cite{gerlach2026chase}.
Whiel~\cite{comer2026whiel}
verifies imperative programs over relational algebra, with a language model
proposing loop invariants, a first-order prover checking them, and a Lean
certificate produced without the model. In all of these, what is proved is
a property of queries or of programs; hardness and completeness results
are, to our knowledge, absent.

Language models now produce Lean proofs faster than anyone can read them,
and the question becomes what a claim ``checked in Lean'' is
worth~\cite{buzzard2026checked}. The main condition is that the formal
statement is the intended one, which is a task for a human.
Our protocol meets it through the review in stage~1
and the claim fixed for stage~2, keeping the human participation limited.

\section{Conclusion}

Most hardness and completeness results of two years of database theory can
be machine-checked from their published text, in either setting:
\resLogicProved~of the \resTotal~results are proved with logic and
\resMachineProved~with machines, and \resEitherProved~with at least one. The two complement each other. As the libraries stand, machines cost less and can
state more of the claims. Logic gives a stronger theorem, and its library
has complete problems for classes where the machine library has none.
A run that ends out of reach does not settle the result: repeating
the \resRepeatDone~such runs gave \resRepeatProved~proofs, two of them of results out of reach in both settings.
Only \resRepeatBothOut~results are thus out of reach in both
settings after the repeats.
The study has two limits. It uses one model, one prompt per stage, and one proof run
per statement; and a statement is the paper's only as far as the reading of
its problem definition by a human can tell.

The results out of reach show what each library should gain next for the
database theory community. For \ourlib:
counting reductions that call their target several times (9~results use them, and 2~more
whose hypothesis is itself a computation with an oracle) and the undecidability of Hilbert's
tenth problem~(5). For \machlib: a hard problem for \NEXPTIME~(5).

The study suggests three extensions. The first, which we plan, is a counting reduction for \ourlib{} that
calls its target several times and combines the answers, which the counting
results above need. The second, once \machlib{} is stable, is a
bridge between the two libraries that transfers membership, hardness, and
completeness, so that a result proved in one setting carries over to the
other. The third concerns the protocol: the study treats each result
separately, whereas formalizing a paper as a whole would let proofs share
definitions and use earlier results.
A test apart from the study supports this, on a notoriously intricate proof:
that the finite determinacy of conjunctive queries is
undecidable~\cite{gogacz2016red}. Given the Lean proofs of the earlier
lemmas, a companion paper, and the instruction not to stop, the protocol
proved it with machines in 7\,758~lines~\cite{\suppkey}.

Beyond the two libraries, a base Lean library of database theory, with its query
languages and data models defined once, would remove many of the definitions
that had to be reviewed and give proofs the theory they rebuild or
lack, such as that of regular path queries (3~results out of reach).

The study also shows how authors can check their own results. From the
published text alone, a result is proved at a median cost of
\$\resLogicMedianCost{} and \resLogicMedianMin~minutes with logic,
\$\resMachineMedianCost{} and \resMachineMedianMin~minutes with machines,
and the runs found \resEitherError~claims or proofs that do not hold
and \resEitherCorrected~more that need a correction. At
this cost, a machine-checked proof is no longer a research project. It does not
replace the written proof, where the ideas are, but it is a check that
authors can run before submitting, and that conferences could encourage, as
they encourage full versions. For example, for STOC~2027, whose submissions are public, a
ledger~\cite{stoc2027ledger} reports Lean statements written by language
models for 1\,502 of the 1\,665~submissions, 462~with the main theorem
proved, as of 10~December 2026.
Our protocol for \ourlib{} is available as a standalone tool, in the
directory \texttt{formalize} of the library repository, \dcRepo.

\begin{acks}
  This work was funded in part by the French government under management
  of Agence Nationale de la Recherche (ANR) as part of the “France 2030”
  program, reference ANR-23-IACL-0008 (PR[AI]RIE-PSAI). It is also part of
  the program DesCartes and is supported by the National Research
  Foundation, Prime Minister's Office, Singapore under its Campus for
  Research Excellence and Technological Enterprise (CREATE) program. We are
  grateful to Dan Suciu who suggested FO reductions as the right tool to
  formalize reductions in Lean.
\end{acks}

\bibliographystyle{ACM-Reference-Format}
\bibliography{references}

\end{document}